\RequirePackage{fix-cm}
\documentclass{article}
\usepackage{iclr2027_conference,times}

\usepackage[T1]{fontenc}
\usepackage{amsmath,amssymb,amsthm,booktabs,graphicx,xcolor,colortbl,array}
\usepackage{microtype}
\usepackage{algorithm,algpseudocode}
\usepackage{titletoc}
\usepackage{hyperref}
\usepackage{url}
\makeatletter
\newcommand{\captionof}[1]{\def\@captype{#1}\caption}
\makeatother
\definecolor{linkblue}{HTML}{204F7C}
\definecolor{vbandblue}{HTML}{EAF3FA}
\hypersetup{colorlinks=true,linkcolor=linkblue,citecolor=linkblue,urlcolor=linkblue}
\newtheorem{theorem}{Theorem}
\newtheorem{proposition}[theorem]{Proposition}

\newcommand{\vb}{V-band}
\newcommand{\ind}{\mathbf{1}}
\newcommand{\E}{\mathbb{E}}
\newcommand{\R}{\mathbb{R}}
\iclrfinalcopy
\title{Watermarking Values, Not Tokens:\\
Distribution-Free Verification for\\
LLM Time-Series Forecasts}

\newcommand{\profile}[3]{\href{https://openreview.net/profile?id=\string~#1}{\textcolor{black}{#2}}\textsuperscript{#3}}
\author{%
\profile{Jiacheng_Lu3}{Jiacheng Lu}{1},
\profile{Tianyi_Ma11}{Tianyi Ma}{1},
\profile{Cheng_Hua1}{Cheng Hua}{1},
\profile{Yang_Hua2}{Yang Hua}{2},
\profile{Tao_Song2}{Tao Song}{1}%
\thanks{Tao Song, corresponding author
  (\href{mailto:songt333@sjtu.edu.cn}{\texttt{songt333@sjtu.edu.cn}}).}%
\hspace{0.4em},\\[1pt]
\bfseries\profile{Rui_Sun12}{Rui Sun}{3},
\profile{Beidi_Luan2}{Beidi Luan}{3},
\profile{Hui_Cai1}{Hui Cai}{3},
\profile{Qixuan_Yang1}{Qixuan Yang}{1},
\profile{Zhengze_Wu2}{Zhengze Wu}{1},\\[1pt]
\bfseries\profile{Jing_Li59}{Jing Li}{3},
\profile{Daxin_Jiang2}{Daxin Jiang}{3},
\profile{Zuo_Bai1}{Zuo Bai}{3,4}%
\thanks{Zuo Bai, corresponding author
  (\href{mailto:baizuo@stepfun.com}{\texttt{baizuo@stepfun.com}}).}%
\hspace{0.4em},
\profile{Haibing_Guan1}{Haibing Guan}{1}\\[4pt]
\normalfont\textsuperscript{1}\,Shanghai Jiao Tong University, China\quad
\textsuperscript{2}\,The Queen's University Belfast, United Kingdom\\
\normalfont\textsuperscript{3}\,StepFun (Shanghai Jieyue Xingchen Intelligent Technology Co., Ltd), China\enspace
\textsuperscript{4}\,FinStep, China%
}
\hypersetup{
  pdftitle={Watermarking Values, Not Tokens: Distribution-Free Verification for LLM Time-Series Forecasts},
  pdfauthor={Jiacheng Lu, Tianyi Ma, Cheng Hua, Yang Hua, Tao Song, Rui Sun, Beidi Luan, Hui Cai, Qixuan Yang, Zhengze Wu, Jing Li, Daxin Jiang, Zuo Bai, Haibing Guan},
  pdfsubject={ICLR 2027}
}
\begin{document}
\maketitle
\newcommand{\prosefill}{\parfillskip=0pt plus .20\textwidth\relax}
\prosefill
\AddToHook{cmd/@makecaption/before}{\prosefill}

\begin{abstract}
Language models can forecast a time series by sampling an ensemble of trajectories. Rounding the predictions or reordering the trajectories can erase a watermark tied to the original token sequence. An autoregressive model can also propagate a single watermark edit through the rest of a trajectory, distorting later predictions. We introduce \vb{}, a method for watermarking forecasts from frozen autoregressive language models. A secret key selects preferred numerical intervals at each step. Our value-feedback-free steering method biases digit sampling toward these intervals while conditioning later predictions on the unmarked history. A verifier ranks the owner's key against independent decoys using the released values and public metadata. We prove that the rank is invariant to row order and that the test controls false positives in finite samples under key exchangeability. We test \vb{} on 1,455 forecast units across five evaluation sets and study transfer across 26 checkpoints from six model families. On the 984-unit main set, 75.9\% of watermarked forecasts pass all nine tests of numerical reuse, compared with at most 0.4\% for the five token-based baselines. Watermarking increases the pooled continuous ranked probability score by 0.26\% relative to unmarked forecasts.
\end{abstract}

\section{Introduction}
A retailer downloads an ensemble of demand forecasts, rounds each prediction to the nearest unit, and sorts the trajectories by total demand. Sorting leaves the distribution of rounded forecasts unchanged, yet a watermark detector that relies on token positions may accept the table before sorting and reject it afterward. Forecasts also inform staffing and financial decisions \citep{aws2026forecast,nixtla2026timegpt}. Once a file circulates independently, the provider needs a way to trace its values to a particular release \citep{yuan2025waltz}. Server logs identify who requested the forecast, and ArcTrace can test a forecaster's ownership through queries on synthetic histories \citep{lu2026arctrace}. Neither tells the provider which release supplied the values in the retailer's table.

We study frozen autoregressive language models that generate forecasts one digit at a time \citep{gruver2023llmtime}. Their sampling interfaces let providers adjust digit probabilities without retraining \citep{huggingface2026tgi}. A watermark embedded this way must survive routine edits while preserving the uncertainty conveyed by the ensemble. These requirements can conflict. Steering a digit strongly enough to withstand rounding may change the value the model uses to predict the next step. A local edit can then affect the entire trajectory. We isolate these effects by transforming released forecasts and by varying whether the model sees the original or the edited value.

Earlier methods watermark numerical data by moving values into selected intervals \citep{he2024wgtd,ngo2024adaptive}. Our method, \vb{}, assigns a secret label to each interval at each forecast step and uses the model's conditional probabilities to favor digits that lead to preferred intervals. Within a value, each digit depends on the digits the user will see. Across values, the model always sees the original, unmarked trajectory. We call this sampling procedure \emph{value-feedback-free} (VFF) steering. To~our~knowledge, \vb{} is the first method to combine keyed intervals with feedback-free digit sampling for probabilistic forecasts from frozen autoregressive language models (Appendix~\ref{app:related}).

Given only the released values and public metadata, the verifier ranks the owner's key against independent decoys. We prove that reordering trajectories leaves the rank unchanged, derive a finite-sample bound on false positives, and bound the displacement of each prediction independently of the forecast horizon. Our analysis and experiments identify two conditions for reliable detection after reuse. The sampler must be able to reach intervals with different labels, and subsequent edits must preserve enough evidence of those labels for the verifier to distinguish the owner's key from the decoys.

\section{Reuse weakens detection and feedback propagates edits}
\label{sec:revisiting}
Let $X\in\R^{B\times H}$ be an ensemble of $B$ trajectories sampled from the same observed context. Each row represents one possible future, and column $h$ contains all predictions for forecast step $h$. Two distinct effects complicate watermarking. After release, routine edits to $X$ can weaken the evidence of its origin. During generation, embedding the watermark can alter later predictions in the same row.

\begin{figure}[t]
\centering
\includegraphics[width=\linewidth]{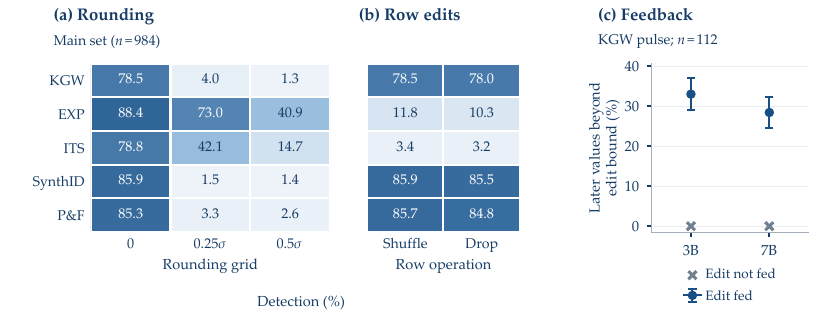}
\caption{\textbf{Numerical reuse and autoregressive feedback.}
(a, b) Detection after rounding, row shuffling, or removal of 30\% of rows on 984 forecast units. Detection requires rank $\le40$ among 4,096 keys. EXP and ITS use aligned detectors.
(c) Fraction of later values displaced by more than nine quanta after editing the first value's units digit, with and without feedback. Each model uses the same 112 windows. Error bars show 95\% bootstrap intervals over source series.}
\label{fig:revisit}
\end{figure}

\subsection{Rounding and row order affect token detectors differently}
\label{sec:alignment}
Rounding $12.999$ to $13.000$ changes four digits despite moving the value by only $0.001$. Reordering rows can have the opposite effect, preserving every digit while changing its position in the token sequence. We test these two sources of sensitivity on 984 forecast windows from 14 datasets using Qwen2.5-3B-Instruct \citep{yang2024qwen25}, $B=64$, and $H\in\{24,64,128\}$. We refer to each window and its associated ensemble of trajectories as one \emph{forecast unit}.

Rounding to a grid of half the unmarked ensemble's standard deviation at each step reduces detection from 78.5--85.9\% to 1.3--2.6\% for KGW \citep{kirchenbauer2023watermark}, SynthID-Text \citep{dathathri2024synthid}, and Permute-and-Flip \citep[PF,][]{zhao2024pf}. EXP and ITS \citep{kuditipudi2023robust} retain detection rates of 40.9\% and 14.7\%, respectively (Figure~\ref{fig:revisit}a). Shuffling rows leaves the decisions of KGW and SynthID-Text unchanged. For the aligned EXP and ITS detectors, detection falls to 11.8\% and 3.4\% after shuffling and to 10.3\% and 3.2\% after removing 30\% of the rows (Figure~\ref{fig:revisit}b). Across the five configurations, at most 0.4\% of units pass all nine tests in Section~\ref{sec:setup}. These results apply to the detector configurations in Appendix~\ref{app:baselines}. Table~\ref{tab:editdistance} reports the results of using edit distance to realign EXP and ITS after an edit.

\subsection{Feedback can amplify a single digit change}
\label{sec:feedback}\label{sec:distortion}
An autoregressive forecaster conditions each prediction on earlier sampled values \citep{gruver2023llmtime,ross2011reduction}. To isolate the effect of that dependence, we apply KGW with $\gamma=0.5$ and $\delta=2$ only to the units digit of the first forecast value. This can move the value by at most nine increments of the serializer, which we call \emph{quanta}. Two branches publish the same edited value. One feeds it back to the model, and the other feeds back the original value. Both use the same random draws and no further steering. We run this experiment on 112 windows from 14 datasets with the 3B and 7B Qwen2.5 models, 64 trajectories per window, and a 64-step horizon.

With feedback, 33.0\% of later predictions on the 3B model and 28.4\% on the 7B model move more than nine quanta from their unmarked values (Figure~\ref{fig:revisit}c). Average displacement over subsequent steps exceeds the initial displacement in 94.6\% and 88.4\% of windows, respectively. Feeding back the original value reproduces the unmarked continuation exactly. For this single edit, the difference in forecast scores between branches falls within sampling uncertainty (Appendix~\ref{app:feedback-pulse}). In a separate experiment on all 984 main-set units, we apply \vb{} to every eligible value at the default strength ($\lambda=5$). Feeding back the marked values nearly doubles interval widths late in the horizon. Relative to the unmarked forecasts, feedback raises the scale-normalized pooled continuous ranked probability score (CRPS) by 7.68\%, compared with 0.31\% under VFF (Section~\ref{sec:ablations}).

\section{The V-band watermark}
\label{sec:method}
\begin{figure}[t]
\centering
\includegraphics[width=\linewidth]{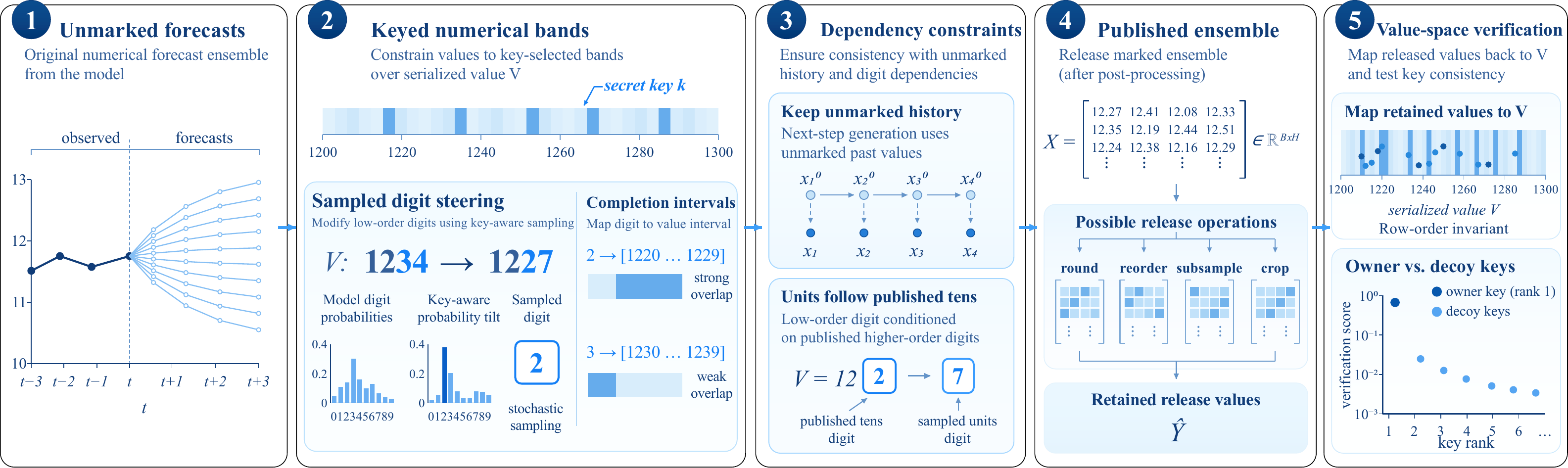}
\caption{\textbf{\vb{} steers the published value and preserves the original history.} The sender favors digits that place the released value in a preferred band. Here it publishes $1227$ but uses $1234$ to predict the next value. After the user edits the forecast, the verifier scores the retained values at their original forecast steps and compares the results under the owner's key and each decoy key.}
\label{fig:overview}
\end{figure}

As Figure~\ref{fig:overview} illustrates, the provider runs the frozen model and adjusts its digit probabilities before publishing an ensemble. The algorithm is public, and the provider keeps the owner key secret. Verification requires a candidate key, the released values, and public metadata comprising the scaling parameters, numerical precision, digit width, band width, a release identifier (nonce), and original forecast-step indices. The verifier needs no model access or copy of the unmarked ensemble. Our guarantees cover routine numerical reuse and exclude deliberate watermark removal.

\subsection{A keyed grid assigns labels to numerical bands}
The provider first generates an unmarked ensemble $X^0$, which we call the control. The observed context determines the scaling map $A(x)=(x-o)/s$ with $s>0$. We serialize $x$ as $V=\lfloor A(x)/q\rfloor$ with quantum $q=10^{-3}$ and set the declared width $n$ to the most frequent digit count in the control. The verifier applies the same map to each released value and scores only finite, nonnegative integers with exactly $n$ digits. Appendix~\ref{app:protocol} gives the scaling rule and exclusion rates.

Let $\sigma_h$ be the standard deviation of the scaled control values across rows at step $h$. We use the median of these deviations to set a single public band width for the entire horizon,
\begin{equation}
\Delta=\operatorname{clip}\!\left(\operatorname{round}\!\left(0.40\,\frac{\operatorname{median}_h\sigma_h}{q}\right),10,90\right).
\label{eq:bandwidth}
\end{equation}
For each key $k$ and step $h$, a pseudorandom phase $\varphi_k(h)\in\{0,\ldots,\Delta-1\}$ shifts the grid. A pseudorandom bit $C_k(h,b)$ labels band $b$ green (preferred) or red. The provider assigns a unique public nonce to each release and uses it in both functions. The resulting label for the integer $V$ is
\begin{equation}
c_k(h,V)=C_k\!\left(h,\left\lfloor\frac{V+\varphi_k(h)}{\Delta}\right\rfloor\right).
\label{eq:colour}
\end{equation}
Values in the same band at the same step contribute identical evidence regardless of row order. Cropping must preserve the original step indices so the verifier can recover the same grid and labels. Using one $\Delta$ keeps the metadata compact. At early steps, however, the unmarked ensemble may be so concentrated that its predictions occupy only a few bands.

\subsection{Value-feedback-free steering keeps edits local}
At decimal place $p=10^j$, let $P$ be the contribution of the higher digits, with all remaining positions set to zero. Choosing digit $d$ permits the completions $I_d=\{P+dp,\ldots,P+(d+1)p-1\}$. The sender computes the fraction $w_d$ of these completions that are green under the owner key (indexed by $0$). It then adjusts the model logit $\ell_d$ for each candidate digit according to
\begin{equation}
w_d=\frac{1}{p}\sum_{v\in I_d}c_0(h,v),\qquad
\widetilde\ell_d=\ell_d+\lambda_j(2w_d-1).
\label{eq:tilt}
\end{equation}
We set $\lambda_j=\lambda$ when $10^j\le\Delta$ and copy coarser digits unchanged. Since $10\le\Delta\le90$, only the tens and units digits are eligible. For a one-digit value, only the units digit is eligible. After tilting, we apply temperature $T=0.7$ and top-$p$ sampling with threshold $0.9$ over allowed tokens, then renormalize the surviving digit probabilities. We copy the original control digit if all candidate weights are equal or the remaining probability mass on digits is at most $10^{-9}$.

For example, suppose the band $[1223,1233)$ is green and its neighbors are red. With $P=1200$, seven of the ten completions of tens digit $2$ are green, compared with three for digit $3$. If the sender samples $2$, it recomputes the units distribution given the prefix $122$. Sampling $7$ then yields $1227$, while the control value $1234$ remains in the history for later steps (Appendix~\ref{app:worked-example}).

Formally, $Z_{r,h}$ comprises the observed context, the preceding unmarked values in row $r$, and the copied higher digits at step $h$. Let $p_\theta$ denote the model distribution and $\mathcal T_{h,j}$ the steering rule in Equation~\ref{eq:tilt} including the sampling and fallback rules. Under VFF, the published tens digit conditions the draw of the units digit within the same value, so the two sampling distributions are
\begin{align}
d^{\mathrm{pub}}_{r,h,1}&\sim\mathcal T_{h,1}\!\left[p_\theta(\cdot\mid Z_{r,h})\right],\\
d^{\mathrm{pub}}_{r,h,0}&\sim\mathcal T_{h,0}\!\left[p_\theta(\cdot\mid Z_{r,h},d^{\mathrm{pub}}_{r,h,1})\right].
\label{eq:vffconditional}
\end{align}
To implement this rule, the provider runs a second pass over the saved control ensemble. Teacher forcing supplies the tens logits for each row. A local forward pass then conditions the units logits on the published tens digit, masking the original tens digit and all later tokens. These updates share the attention cache and leave it unchanged for subsequent steps. Algorithm~\ref{alg:vff} summarizes the procedure, and Algorithm~\ref{alg:vff-cache} details the cache updates and \textsc{Steer} routine. For models whose caches do not support this masking operation, we use a digit-level feedback-free (FF) variant that samples the published digits directly within the generation loop (Section~\ref{sec:generalization}).

\subsection{Decoy keys calibrate the verification test}
\label{sec:rank}
The verifier counts the green values among the valid cells $\mathcal I$ for each key and ranks the owner against $K=4{,}095$ independent decoy keys. With ties counted against the owner, the scores and rank are
\begin{equation}
S_k=\sum_{(r,h)\in\mathcal I}c_k(h,V_{r,h}),\qquad
\rho=1+\sum_{k=1}^{K}\ind\{S_k\ge S_0\}.
\label{eq:rank}
\end{equation}
We declare a detection when $\rho\le40$, a nominal false-positive level of $40/4096\approx0.977\%$. A stricter threshold of $4$ gives $0.098\%$. To allow decimal unit conversions, the verifier can test all five factors $10^j$, $j\in\{-2,-1,0,1,2\}$, at threshold $8$ each. A union bound preserves the original level (Appendix~\ref{app:scale}). For more general positive affine transformations, the provider can publish two additional quantities per step, the median and the 10--90\% spread, to help recover the original scale (Appendix~\ref{app:rb-rescale}).

\begin{algorithm}[t]
\caption{V-band embedding and verification for the two-digit schedule ($n\ge2$)}
\label{alg:vff}
\footnotesize
\begin{algorithmic}[1]
\Require Model $p_\theta$, observed context, owner key $k_0$, fresh nonce, ensemble size $B$, horizon $H$, strength $\lambda$, independent decoy keys $k_1,\ldots,k_K$, and rank threshold $t$
\State Sample the unmarked ensemble $X^0$ and serialize it to $V^0$. Determine $n$ and $\Delta$ from this ensemble.
\State Set $V^{\rm pub}\gets V^0$ and compute the prefix sums $G_h(v)=\sum_{0\le u<v}c_0(h,u)$.
\State Teacher-force each control row once and save its logits and attention cache.
\For{each eligible cell $(r,h)$}
  \State Set $P=100\lfloor V^0_{r,h}/100\rfloor$ and read the tens logits $\ell_1$ given $X^0_{r,<h}$ and the higher digits.
  \State Draw $d_1$ using \Call{Steer}{$\ell_1,h,P,10,d^0_1$}.
  \State Compute the units logits $\ell_0$ given $d_1$, masking the original tens digit and all later tokens.
  \State Draw $d_0$ using \Call{Steer}{$\ell_0,h,P+10d_1,1,d^0_0$} and set $V^{\mathrm{pub}}_{r,h}=P+10d_1+d_0$.
\EndFor
\State Publish $X^{\mathrm{pub}}=A^{-1}(A(X^0)+q(V^{\mathrm{pub}}-V^0))$ and the public metadata.
\State For the retained values, compute the owner and decoy scores by Equation~\ref{eq:rank} and return $\rho\le t$.
\end{algorithmic}
\end{algorithm}

\section{Theoretical analysis}
\label{sec:theory}
We bound the false-positive rate, relate the evidence retained after an edit to its size relative to the band width, and bound forecast distortion. Appendix~\ref{app:proofs} gives the proofs.

\begin{theorem}[Finite-sample validity under the null]
\label{prop:size}
Suppose the evaluated key functions are independent and identically distributed in the ideal pseudorandom-function model. If a null release $X$ and its metadata are independent of these functions, then for any integer rank threshold $1\le t\le K+1$,
\begin{equation}
\Pr(\rho\le t\mid X,\text{metadata})\le\frac{t}{K+1}.
\label{eq:size}
\end{equation}
This bound allows arbitrary dependence both across trajectories and across forecast steps.
\end{theorem}
Conditional on the release, the scores are exchangeable across keys. Counting ties against the owner makes the test conservative. Row permutations preserve all scores, and key-independent selection of rows or steps preserves validity when the original step indices are available (Theorem~\ref{prop:invariance}). The bound averages over key functions. A provider using one secret key assigns a unique nonce to each release. Distinct nonces give independent functions in the ideal model. The implementation relies on the pseudorandomness of HMAC-SHA256. Across 1,024 sampled owner keys and 1,455 unmarked releases, the mean false-positive rate at $t=40$ was 0.95\% (Appendix~\ref{app:rb-keys}).

\paragraph{Label correlation vanishes at one band width.}
For $x=(h,V)$, let $\kappa(x,z)=\E_k[(2c_k(x)-1)(2c_k(z)-1)]$ measure the correlation between labels under a random key. When band labels are independent fair bits and the integer phase is uniform, the correlation takes the form
\begin{equation}
\kappa\big((h,V),\,(h',V')\big)=\ind\{h=h'\}\left(1-\frac{|V-V'|}{\Delta}\right)_+.
\label{eq:carrier-kernel}
\end{equation}
At a fixed step, label correlation falls linearly with displacement up to this cutoff. To quantify the effect on detection, consider a key-independent candidate distribution $\pi$ after temperature scaling, a single untruncated tilt $\pi_{k,a}(x)\propto\pi(x)e^{a(2c_k(x)-1)}$ with $a=\lambda/T$, and a release operation $Q(z\mid x)$ that maps the original candidate $x$ to $z$ independently of the key.

\begin{theorem}[Surviving evidence under local steering]
\label{prop:carrier}
Let $X,X'$ be independent draws from $\pi$ and $Z\sim Q(\cdot\mid X)$. Let $\mu_Q(a)$ denote the expected fraction of values labeled green under the owner key after tilting and release, minus $1/2$. The derivative of this excess at zero steering strength is
\begin{equation}
\mu_Q'(0)=\tfrac12\left\{\E\kappa(X,Z)-\E\kappa(X',Z)\right\}.
\label{eq:carrier-response}
\end{equation}
The absolute error in this first-order approximation satisfies $|\mu_Q(a)-a\mu_Q'(0)|\le a^2/2$.
\end{theorem}
The first term measures how much the transformed value resembles its source under the key. The second measures how much it resembles an independent alternative. A small displacement keeps the first term large. Spreading the model's probability over several bands keeps the second small. If a token detector assigns the transformed value an entirely new, independent key coordinate, both terms vanish.

Theorem~\ref{prop:carrier} describes weak steering. In the main-set sweep ($\lambda=3,\ldots,8$, or $a\approx4.3$--$11.4$), the set of reachable bands limits the gain from stronger steering. For example, if the higher digits are independent of the key, editing only the units digit yields expected green excess of at most $9/(4\Delta)$ for $\Delta\ge10$, regardless of strength (Theorem~\ref{prop:units-capacity}). Appendix~\ref{app:proofs} analyzes this saturation effect and the impact of nucleus truncation on both stages of digit sampling.

\begin{proposition}[Bounded distortion under VFF]
\label{prop:vff-distortion}
Under VFF, edits never enter the history for later steps. With the default schedule, $|V^{\mathrm{pub}}_{r,h}-V^0_{r,h}|\le 99$, so the displacement in the original units is at most $99sq$. For two ensembles with $B\ge2$ paired rows, the change in fair CRPS satisfies
\begin{equation}
\big|\mathrm{CRPS}_{\mathrm f}(X^{\mathrm{pub}},y)
-\mathrm{CRPS}_{\mathrm f}(X^0,y)\big|
\le
\frac{2}{BH}\sum_{r,h}
|x^{\mathrm{pub}}_{r,h}-x^0_{r,h}|.
\label{eq:vff-crps-main}
\end{equation}
\end{proposition}
The absolute change in fair CRPS is at most $198sq=0.198s$ for any horizon. For a path statistic that is $L$-Lipschitz in the sup norm, the analogous bound is $198Lsq$ (Proposition~\ref{prop:path}). The path maximum, minimum, and mean all have $L=1$. Even a small absolute change can yield a large percentage increase when the control score is near zero, so we report both pooled and per-unit changes.

\section{Experiments}
\label{sec:experiments}
\subsection{Experimental setup}
\label{sec:setup}
We use LLMTIME \citep{gruver2023llmtime} with Qwen2.5-3B-Instruct \citep{yang2024qwen25} to generate 64 trajectories for each of 984 forecast units. The 14 datasets include four ETT series \citep{zhou2021informer}, Electricity \citep{trindade2015electricity}, Exchange Rate \citep{lai2018lstnet}, Traffic \citep{caltranspems}, Weather \citep{mpijenaclimate}, and six M4 frequencies \citep{makridakis2020m4}. Four additional sets cover finance/M4, ETT, four long-sequence benchmarks (LSF4), and Monash/Darts \citep{godahewa2021monash,herzen2022darts}. These sets use 128 trajectories per unit and bring the total to 1,455 units. Each unit has $2H$ observations and a forecast horizon of $H\in\{24,64,128\}$ steps. Unless otherwise stated, we set the band width using Equation~\ref{eq:bandwidth} and fix the steering strength at $\lambda=5$.

We evaluate \vb{} and five token watermarks in the same numerical forecast format. The baselines are KGW \citep{kirchenbauer2023watermark}, EXP and ITS \citep{kuditipudi2023robust}, SynthID-Text \citep{dathathri2024synthid}, and Permute-and-Flip \citep{zhao2024pf}. For EXP and ITS, the aligned detectors pair each token in the released sequence with the key entry at the corresponding position. For each baseline, we take the best rank across its prespecified detector settings without a multiple-testing correction. Appendix~\ref{app:baselines} gives the detector settings and sample sizes for each baseline, along with results for DiPmark \citep{wu2024dipmark} and Unigram \citep{zhao2023unigram}. Appendix~\ref{app:comparators-restored} also evaluates edit-distance detectors and methods that edit forecast values directly.

To assess detection after reuse, we test the original ensemble (identity), sorted rows, shuffled rows, rounding at $0.25\sigma$ and $0.5\sigma$, Gaussian noise at $0.05\sigma$ and $0.1\sigma$, removal of 30\% of rows, and cropping of the last 30\% of the horizon. Here $\sigma$ is the stepwise standard deviation of the unmarked control, shared across methods. Each operation acts separately on the original release. We define \emph{joint survival} as the fraction of units for which all nine versions pass the rank test at $t=40$. We also report identity detection at $t=4$. Appendix~\ref{app:z-calibration} explains why treating cells as independent can invalidate a $z$-test.

To assess forecast quality, we compare each marked ensemble $X_i$ and its control $X_i^0$ against the observed future $y_i$ using fair CRPS \citep{ferro2014fair} averaged over forecast steps. Lower scores are better. Our primary measure is the percentage change in pooled CRPS,
\begin{equation}
U=100\left(\frac{\sum_i\operatorname{CRPS}(X_i,y_i)}{\sum_i\operatorname{CRPS}(X_i^0,y_i)}-1\right)\%,
\label{eq:utility}
\end{equation}
which gives more weight to units with larger control scores. We also report a scale-normalized version that divides both scores for unit $i$ by its context scale $s_i$ before pooling. We measure changes in coverage of the 10--90\% prediction interval in percentage points. Unless specified otherwise, 95\% intervals for forecast quality use 2,000 bootstrap draws clustered by source series (Appendix~\ref{app:protocol}).

\subsection{\vb{} improves joint survival at matched pooled CRPS}
\label{sec:mainresults}
\begin{table}[t]
\centering
\caption{\textbf{Detection and forecast quality on 984 units.} (a) $I_t$ denotes detection on the unmodified release at rank $\le t$. $Q_a$ and $G_a$ denote rounding and Gaussian noise at scale $a\sigma$. Joint requires all nine tests to pass. (b) The six method columns show identity detection. The last four columns report \vb{} at $\lambda=5$. All rates and changes are percentages except coverage, in percentage points. CRPS is the raw pooled change and Med.\ the median per-unit change.}
\label{tab:main}
\begingroup
\fontsize{8}{9.2}\selectfont
\newcommand{\mainresultrows}{%
\toprule
\multicolumn{12}{l}{\textbf{(a) Aggregate comparison on the 984-unit main set}}\\
\addlinespace[2pt]
Method & $I_{40}\!\uparrow$ & $I_4\!\uparrow$ & $Q_{.25}\!\uparrow$ & $Q_{.5}\!\uparrow$ & $G_{.1}\!\uparrow$ & Drop$\uparrow$ & Crop$\uparrow$ & Joint$\uparrow$ & CRPS$\downarrow$ & Med.$\downarrow$ & $\Delta$Cov.\\
\midrule
\rowcolor{vbandblue}
\textbf{\vb{} $\lambda=5$} & \textbf{99.6} & \textbf{98.8} & \textbf{94.6} & \textbf{76.1} & \textbf{94.1} & \textbf{99.5} & \textbf{99.1} & \textbf{75.9} & +0.26 & +0.39 & +0.22\\
\rowcolor{vbandblue}
\vb{} $\lambda=4$ & 98.6 & 97.2 & 91.8 & 72.3 & 90.7 & 98.4 & 98.4 & 72.0 & +0.27 & +0.28 & +0.21\\
\rowcolor{vbandblue}
\vb{} $\lambda=3$ & 94.4 & 90.7 & 81.6 & 61.4 & 81.7 & 94.4 & 94.2 & 60.8 & +0.19 & +0.17 & +0.14\\
\addlinespace[2pt]
KGW & 78.5 & 75.4 & 4.0 & 1.3 & 7.5 & 78.0 & 79.2 & 0.4 & +0.51 & +0.64 & -0.90\\
EXP & 88.4 & 87.1 & 73.0 & 40.9 & 72.3 & 10.3 & 88.6 & 0.2 & -0.55 & +0.00 & -0.13\\
ITS & 78.8 & 76.7 & 42.1 & 14.7 & 50.8 & 3.2 & 81.4 & 0.1 & +0.48 & +0.00 & +0.35\\
SynthID-Text & 85.9 & 83.5 & 1.5 & 1.4 & 1.5 & 85.5 & 85.5 & 0.0 & -0.97 & -0.53 & +2.09\\
PF & 85.3 & 83.2 & 3.3 & 2.6 & 1.9 & 84.8 & 85.6 & 0.2 & +0.36 & +0.48 & -2.62\\
\midrule
\multicolumn{12}{l}{\textbf{(b) Dataset-level comparison at rank threshold 40}}\\
\addlinespace[2pt]
Dataset & $n$ & KGW & EXP & ITS & SynthID & PF & \vb{} & Joint$\uparrow$ & CRPS$\downarrow$ & Med.$\downarrow$ & $\Delta$Cov.\\
\midrule
ETTh1 & 72 & 81.9 & \textbf{100.0} & 94.4 & \textbf{100.0} & \textbf{100.0} & \cellcolor{vbandblue}\textbf{100.0} & \cellcolor{vbandblue}79.2 & \cellcolor{vbandblue}-0.18 & \cellcolor{vbandblue}+0.33 & \cellcolor{vbandblue}+0.02\\
ETTh2 & 72 & 83.3 & 83.3 & 61.1 & 81.9 & 80.6 & \cellcolor{vbandblue}\textbf{98.6} & \cellcolor{vbandblue}79.2 & \cellcolor{vbandblue}+0.37 & \cellcolor{vbandblue}+0.52 & \cellcolor{vbandblue}+0.89\\
ETTm1 & 72 & 63.9 & 97.2 & 79.2 & 88.9 & 88.9 & \cellcolor{vbandblue}\textbf{100.0} & \cellcolor{vbandblue}87.5 & \cellcolor{vbandblue}-0.06 & \cellcolor{vbandblue}+0.23 & \cellcolor{vbandblue}-0.42\\
ETTm2 & 72 & 69.4 & 79.2 & 62.5 & 72.2 & 69.4 & \cellcolor{vbandblue}\textbf{98.6} & \cellcolor{vbandblue}81.9 & \cellcolor{vbandblue}+0.99 & \cellcolor{vbandblue}+0.90 & \cellcolor{vbandblue}-0.60\\
Electricity & 72 & 90.3 & 95.8 & 95.8 & 95.8 & 94.4 & \cellcolor{vbandblue}\textbf{100.0} & \cellcolor{vbandblue}66.7 & \cellcolor{vbandblue}-0.04 & \cellcolor{vbandblue}+0.35 & \cellcolor{vbandblue}+0.98\\
Exchange rate & 72 & 94.4 & \textbf{100.0} & 90.3 & \textbf{100.0} & 95.8 & \cellcolor{vbandblue}\textbf{100.0} & \cellcolor{vbandblue}91.7 & \cellcolor{vbandblue}+0.39 & \cellcolor{vbandblue}+0.48 & \cellcolor{vbandblue}+0.93\\
M4 daily & 72 & 83.3 & 94.4 & 90.3 & 93.1 & 94.4 & \cellcolor{vbandblue}\textbf{100.0} & \cellcolor{vbandblue}81.9 & \cellcolor{vbandblue}+0.40 & \cellcolor{vbandblue}+0.27 & \cellcolor{vbandblue}-0.41\\
M4 hourly & 72 & 94.4 & 93.1 & 87.5 & 91.7 & 91.7 & \cellcolor{vbandblue}\textbf{100.0} & \cellcolor{vbandblue}65.3 & \cellcolor{vbandblue}+0.17 & \cellcolor{vbandblue}+0.76 & \cellcolor{vbandblue}-0.29\\
M4 monthly & 72 & 69.4 & 87.5 & 72.2 & 80.6 & 80.6 & \cellcolor{vbandblue}\textbf{100.0} & \cellcolor{vbandblue}73.6 & \cellcolor{vbandblue}+0.19 & \cellcolor{vbandblue}+0.20 & \cellcolor{vbandblue}+0.12\\
M4 quarterly & 72 & 54.2 & 62.5 & 54.2 & 56.9 & 56.9 & \cellcolor{vbandblue}\textbf{98.6} & \cellcolor{vbandblue}76.4 & \cellcolor{vbandblue}+0.30 & \cellcolor{vbandblue}+0.23 & \cellcolor{vbandblue}-0.41\\
M4 weekly & 72 & 80.6 & 88.9 & 80.6 & 91.7 & 90.3 & \cellcolor{vbandblue}\textbf{100.0} & \cellcolor{vbandblue}84.7 & \cellcolor{vbandblue}+0.34 & \cellcolor{vbandblue}+0.04 & \cellcolor{vbandblue}+0.39\\
M4 yearly & 48 & 45.8 & 54.2 & 45.8 & 50.0 & 50.0 & \cellcolor{vbandblue}\textbf{100.0} & \cellcolor{vbandblue}72.9 & \cellcolor{vbandblue}+0.59 & \cellcolor{vbandblue}+0.70 & \cellcolor{vbandblue}+0.95\\
Traffic & 72 & 97.2 & \textbf{98.6} & 97.2 & \textbf{98.6} & \textbf{98.6} & \cellcolor{vbandblue}\textbf{98.6} & \cellcolor{vbandblue}45.8 & \cellcolor{vbandblue}+0.41 & \cellcolor{vbandblue}+0.46 & \cellcolor{vbandblue}+0.02\\
Weather & 72 & 79.2 & 91.7 & 80.6 & 88.9 & 90.3 & \cellcolor{vbandblue}\textbf{100.0} & \cellcolor{vbandblue}75.0 & \cellcolor{vbandblue}+0.45 & \cellcolor{vbandblue}+0.23 & \cellcolor{vbandblue}+1.37\\
\bottomrule
}
\setlength{\tabcolsep}{0pt}
\sbox0{\begin{tabular}{lrrrrrrrrrrr}\mainresultrows\end{tabular}}
\setlength{\tabcolsep}{\dimexpr(\linewidth-\wd0)/24\relax}
\begin{tabular}{lrrrrrrrrrrr}\mainresultrows\end{tabular}
\endgroup
\end{table}

\paragraph{Coarse rounding accounts for most missed detections.}
On the main set, the verifier detects \vb{} in 99.6\% of unmodified releases (95\% Wilson interval 99.0--99.8\%). Joint survival reaches 75.9\% for \vb{} and at most 0.4\% for the five token baselines (Table~\ref{tab:main}a). Reordering preserves the exact rank on all 984 units. Detection remains above 99\% after row removal or cropping but falls to 76.1\% after rounding at $0.5\sigma$. On Traffic, 62\% of units reach the 90-quantum cap on band width, while the median rounding grid spans 125 quanta. Joint survival falls to 45.8\% even though identity detection reaches 98.6\% (Table~\ref{tab:main}b). Raising the cap to 300 quanta and steering the hundreds digit at half strength when $\Delta>99$ raises survival on Traffic to 80.6\%, at a higher cost in CRPS (Appendix~\ref{app:rb-traffic}).

\paragraph{Small pooled changes can mask larger relative errors.}
Raw pooled CRPS rises by 0.26\% (95\% CI $[0.10,0.44]$\%), and coverage changes by $+0.22$ points ($[-0.09,+0.54]$). The scale-normalized pooled increase is 0.31\% ($[0.23,0.41]$\%), or 0.34\% when averaging equally across datasets. Across units, the median increase is 0.39\%, the 5\%-trimmed mean is 0.64\%, and the untrimmed mean is 7.41\%. Excluding 23 units with control CRPS below $10^{-3}$ reduces the mean to 2.55\% (Appendix~\ref{app:ablation-details}).

Of the 55 units with increases above 5\%, 49 belong to the most accurate third of unmarked forecasts, as measured by normalized CRPS. No absolute change exceeds $0.018s_i$. A predictor based only on the two ensembles identifies increases above 5\% with an area under the ROC curve of 0.82 (Appendix~\ref{app:rb-tails}). We also assess entire trajectories using energy and variogram scores, CRPS for path summaries, and Brier scores for extreme events. Across all five evaluation sets, none of the 95\% intervals for changes in these trajectory scores lies entirely above zero (Table~\ref{tab:rb-summary}c and Appendix~\ref{app:rb-traj}).

\begin{table}[t]
\centering
\caption{\textbf{Robustness and forecast quality on the main set.} Joint denotes survival across all nine tests at rank $\le40$. CRPS changes are scale-normalized pooled percentages. P95 is the 95th percentile of per-unit changes. Width summarizes 10--90\% interval widths via the geometric mean ratio (Table~\ref{tab:rb-editors}). Panel (c) and the horizon total in (d) use 983 of 984 units (Table~\ref{tab:rb-traj}). Values in brackets give the 95\% bootstrap intervals for the estimated changes in each score.}
\label{tab:rb-summary}
\fontsize{8}{9.4}\selectfont
\setlength{\tabcolsep}{3pt}
\begin{minipage}[t]{0.5\linewidth}\centering
\textbf{(a)} Matching forecast quality or joint survival\\[2pt]
\begin{tabular}{lrr}
\toprule
 & Joint (\%) at & CRPS (\%) for\\
 & +0.31\% CRPS & 75.9\% joint\\
\midrule
\vb{} ($\lambda=5$) & \textbf{75.9} & \textbf{+0.31}\\
WGTD (14 configs) & 44.1 & +1.03\\
Ngo et al.\ (8) & 52.4 & +0.76\\
Bounded noise (8) & 34.7 & +1.47\\
HTW (3) & 9.2 & +9.69\\
\bottomrule
\end{tabular}\\[5pt]
\textbf{(b)} Editing with the same bands and budget\\[2pt]
\begin{tabular}{lrrrr}
\toprule
Insertion & Joint & CRPS & P95 & Width\\
\midrule
\vb{} & 75.9 & \textbf{+0.31} & 5.9 & \textbf{$-$0.6}\\
Nearest-green editor & 58.0 & +0.35 & 4.5 & $-$14.1\\
\quad at equal survival & 75.9 & +0.50 & 6.1 & $-$17.0\\
\bottomrule
\end{tabular}
\end{minipage}\hfill
\begin{minipage}[t]{0.48\linewidth}\centering
\textbf{(c)} Changes in trajectory scores (\%, Brier absolute)\\[2pt]
\begin{tabular}{lr}
\toprule
Energy score & $-0.49$ [$-0.60$, $-0.40$]\\
Variogram score & $-19.5$ [$-20.9$, $-17.9$]\\
CRPS of horizon total & $-0.09$ [$-0.26$, +0.08]\\
CRPS of path maximum & $-3.4$ [$-4.1$, $-2.8$]\\
CRPS of path minimum & $-3.7$ [$-4.4$, $-3.0$]\\
Brier, maximum event & $-0.025$ [$-0.035$, $-0.015$]\\
\bottomrule
\end{tabular}\\[5pt]
\textbf{(d)} Effect of feedback at $\lambda=5$\\[2pt]
\begin{tabular}{lrr}
\toprule
 & VFF & Coupled\\
\midrule
CRPS (\%) & +0.31 & +7.68\\
CRPS of horizon total (\%) & $-0.09$ & +10.58\\
Interval-width ratio, last quarter & 1.00 & 1.97\\
\bottomrule
\end{tabular}
\end{minipage}
\end{table}

We next compare \vb{} with methods that edit the numerical forecasts after generation. WGTD \citep{he2024wgtd} reaches 89.7\% joint survival at a 2.26\% increase in raw pooled CRPS. Our adaptation of \citet{ngo2024adaptive} reaches 64.4\% at a 0.57\% increase. Bounded uniform noise yields 76.8\% at a 1.82\% increase. This comparison isolates the effect of a fixed perturbation budget on forecast quality. The~noise~baseline omits the encoder-guided optimization used by Waltz \citep{yuan2025waltz}. To compare methods at equal forecast cost, we allow each baseline family to use any tested configuration or a randomized mixture of two configurations. At the same scale-normalized pooled CRPS increase as \vb{} (0.31\%), the three baselines above and HTW \citep{vanschaik2024htw} achieve 9.2--52.4\% joint survival. Matching \vb{}'s 75.9\% survival requires increases of 0.76--9.69\% (Table~\ref{tab:rb-summary}a). All use the same nominal test level, with measured false-positive rates of 0.86--0.99\% for the tested baseline detectors. Appendix~\ref{app:rb-matched} reports paired intervals and results at other strengths.

\subsection{Detection transfers across datasets and model families}
\label{sec:generalization}
\begin{figure}[t]
\centering
\includegraphics[width=\linewidth]{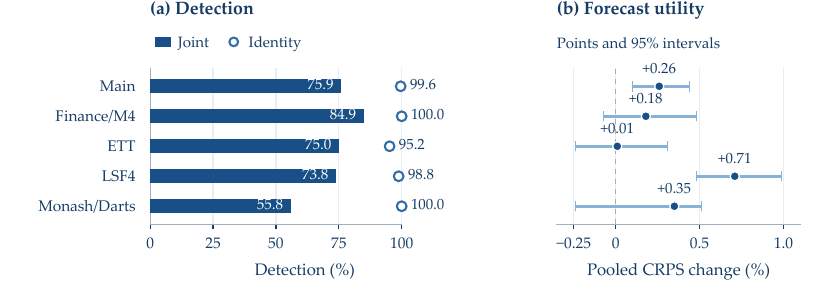}
\caption{\textbf{Results across five evaluation sets at $\lambda=5$.} (a) Detection on the unmodified release and joint survival across nine operations. (b) Raw pooled CRPS changes with 95\% bootstrap intervals over source series. The main set uses 64 trajectories per unit and the other sets use 128.}
\label{fig:sets}
\end{figure}

Across the four additional sets, identity detection ranges from 95.2\% to 100\%, joint survival from 55.8\% to 84.9\%, and raw pooled CRPS increases from 0.01\% to 0.71\% (Figure~\ref{fig:sets}). Monash/Darts illustrates why both detection measures matter. Every unmodified release passes the test, yet this set has the lowest joint survival. The additional sets contain twice as many trajectories per unit as the main set, which affects the amount of evidence available to the verifier (Theorem~\ref{prop:effective-evidence}).

Our transfer study covers 26 checkpoints (0.5B--32B parameters) from Qwen2.5 \citep{yang2024qwen25}, Qwen3 \citep{yang2025qwen3}, Qwen3.5 \citep{qwen2026qwen35}, Gemma~3 \citep{team2025gemma3}, Llama~3 \citep{grattafiori2024llama3,meta2024llama32}, and Mistral \citep{jiang2023mistral,mistral2024ministral,mistral2025small3}. We~test~all six model families on the same 199 finance/M4 units. Identity detection ranges from 99.0\% to 100\% and remains at least 96.5\% at rank $\le4$. Joint survival ranges from 57.3\% to 95.0\%, and raw pooled CRPS changes range from $-0.05$\% to $+0.80$\% (Figure~\ref{fig:models} and Table~\ref{tab:models-main}). Twenty-two checkpoints use VFF. The four Qwen3.5 models have hybrid caches and use independently sampled in-loop FF, so the paired bound in Proposition~\ref{prop:vff-distortion} does not apply to them.

We also test the default Qwen2.5-3B configuration on 1,488 additional units recorded after the model's release. On this Fresh-2026 set, identity detection is 99.5\%, joint survival is 70.5\%, and scale-normalized pooled CRPS rises by 0.25\% (Appendix~\ref{app:rb-fresh}). Appendix~\ref{app:rb-tsfm} adapts the sender to the value bins of Chronos-T5 and the quantiles of TimesFM while retaining the same verifier.

\subsection{Ablations isolate the effects of feedback and digit choice}
\label{sec:ablations}\label{sec:analysis}
\paragraph{Retaining the original history limits forecast distortion.}
On a 64-unit development set (dev-64) at $\lambda=1.5$, mean per-unit CRPS increases by 1.68\% with feedback, 0.38\% with FF, and 0.37\% with VFF. All paired intervals for the differences include zero (Appendix~\ref{app:revisit-audit}). FF and VFF use the same unmarked history across steps. Only VFF recomputes the units logits given the published tens digit. At $\lambda=5$ on the main set, the effect of feedback is clear. Scale-normalized pooled CRPS rises by 7.68\% with feedback and 0.31\% with VFF. For $H\ge64$, the median ratio of marked to unmarked interval widths in the last quarter is 1.97 with feedback and 1.00 with VFF (Table~\ref{tab:rb-summary}d).

\paragraph{Model guidance better preserves interval width at matched survival.}
An output-only editor moves each prediction to the nearest green value using the same bands, editable digits, verifier, and 99-quantum budget. It achieves 58.0\% joint survival. To match \vb{}'s 75.9\% survival, we randomly assign each unit one of two minimum distances from red values. The resulting editor increases scale-normalized pooled CRPS by 0.50\% and narrows prediction intervals by 17.0\%. The corresponding changes for \vb{} are 0.31\% and 0.6\%, even though it moves values farther on average (14.5 versus 12.1 quanta). At matched survival, \vb{} changes both CRPS and interval width less on all five sets (Table~\ref{tab:rb-summary}b and Appendix~\ref{app:rb-editors}).

\paragraph{Editing the tens digit improves survival.}
On dev-64 at $\lambda=3$, editing only the units digit gives 4.7\% joint survival. Editing both tens and units raises survival to 75.0\%. Editing all digits raises it to 89.1\% but increases median per-unit CRPS by 9.31\%. Using a keyed phase in place of a fixed grid raises detection after $0.5\sigma$ rounding from 67.2\% to 75.0\%, with identity detection unchanged at 96.9\% (Figure~\ref{fig:analysis}b). On the main set, increasing $\lambda$ from 3 to 5 raises joint survival from 60.8\% to 75.9\%. Increasing it further to 8 yields only 77.5\%. Raw pooled CRPS rises by 0.19--0.31\% across the sweep. We choose $\lambda=5$ because detection gains taper off beyond that point. A constraint on the 95th percentile of per-unit increases can favor weaker steering (Appendix~\ref{app:rb-constraint}).

\subsection{Larger displacements erase more watermark evidence}
\label{sec:effectiveness}
\begin{figure}[t]
\centering\includegraphics[width=\linewidth]{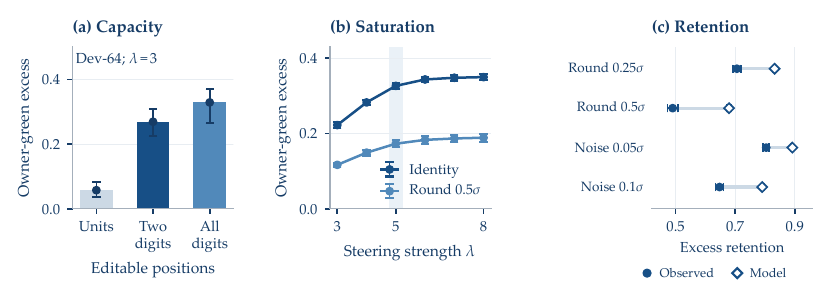}
\caption{\textbf{Watermark evidence before and after reuse.}
(a) Green excess by digit schedule on dev-64 at $\lambda=3$.
(b) Excess before and after rounding on the 984 main units. Shading marks $\lambda=5$.
(c) Observed and predicted mean retention on the 983 units with initial excess $\ge0.05$. Error bars indicate 95\% intervals for the mean retention under each perturbation.}
\label{fig:mechanism}
\end{figure}

Detection rates near 100\% can hide differences in watermark strength. We therefore measure \emph{green excess}, the fraction of scored values labeled green under the owner key minus $1/2$. We measure retention by dividing the excess after a transformation by the excess before it. On dev-64, editing only the units digit produces a mean excess of $0.057$. Such edits span at most nine quanta and often stay within a single band. Editing the tens digit as well makes more bands accessible and raises the excess to $0.269$. Editing all digits yields $0.329$ (Figure~\ref{fig:mechanism}a). Stronger steering also has diminishing returns. On the full main set of 984 units, mean green excess rises from $0.223$ to $0.327$ as $\lambda$ increases from 3 to 5, then reaches $0.350$ at $\lambda=8$ (Figure~\ref{fig:mechanism}b).

Equation~\ref{eq:retention} predicts retention from displacement relative to band width. It ranks the four perturbations correctly, with correlations of $0.69$--$0.78$ across units, but overestimates mean retention. For $0.5\sigma$ rounding, it predicts $0.679$ versus the observed $0.490$ (95\% CI $[0.473,0.507]$, Figure~\ref{fig:mechanism}c). Appendix~\ref{app:mechanism-diagnostics} compares the predicted and observed retention for all four perturbations.

\subsection{VFF adds 22--23\% to generation cost on 3B--7B models}
\label{sec:computational-cost}
\begin{samepage}
We measure computational cost relative to generating an unmarked ensemble of the same size. Including the second pass, VFF costs 1.22--1.23 times as much as unmarked generation. The corresponding ratios are 1.05--1.15 for token watermarks and 1.75--2.00 for in-loop FF. On one CPU core, verifying an unmodified $64\times128$ ensemble against 4,096 keys takes 5.1 seconds, including key-table construction. Testing all 53 variants takes 66.5 seconds. Appendix~\ref{app:efficiency} reports the verification time for each detector and the number of variants evaluated in each timing run.\par
\end{samepage}

\section{Conclusion}
\vb{} embeds evidence of a forecast's origin in its numerical values. By steering both tens and units digits, the sender can reach bands with different labels. By retaining the unmarked history, it prevents these edits from changing later predictions. The verifier needs only a key, the released values, and public metadata. Its decision is invariant to row order, but coarse rounding remains a challenge. When the rounding grid exceeds the band width, a release can lose much of its evidence even if the original watermark was easy to detect. Allowing the sender to edit a wider range of digits can recover some of that evidence at a measurable cost to forecast quality.
\label{sec:mainend}

\subsection*{AI use statement}
We used generative AI to organize the manuscript, draft and edit the English prose, and prepare figures. We also used it to help develop and check the theoretical derivations and pseudocode and to compare the claims in the text with the reported experimental results.

\subsection*{Reproducibility statement}
Sections~\ref{sec:method} and~\ref{sec:experiments} describe the watermark and the evaluation protocol. Appendices~\ref{app:protocol}--\ref{app:rebuttal} give dataset and model sources, proofs, implementation details, baseline configurations, and additional results. The supplementary code and data support reproduction of the figures and statistical analyses.

\subsubsection*{Acknowledgments}
This work was supported in part by the National Natural
Science Foundation of China (NO. 62472284), Shanghai
Key Laboratory of Scalable Computing and Systems, SJTU
Kunpeng \& Ascend Center of Excellence, and Shanghai
Jiao Tong University under “Bo Le” Grant AO120001/074. We also thank Dr.~Yiming Li of Nanyang Technological University  for his insightful instructions.

\clearpage
\begingroup
\urlstyle{same}
\AddToHook{cmd/thebibliography/after}{%
  \parfillskip=0pt plus .32\textwidth\relax
  \clubpenalty=10000\widowpenalty=10000}
\bibliography{references}

\begin{thebibliography}{73}
\providecommand{\natexlab}[1]{#1}
\providecommand{\url}[1]{\texttt{#1}}
\expandafter\ifx\csname urlstyle\endcsname\relax
  \providecommand{\doi}[1]{doi: #1}\else
  \providecommand{\doi}{doi: \begingroup \urlstyle{rm}\Url}\fi

\bibitem[{Amazon Web Services}(2026)]{aws2026forecast}
{Amazon Web Services}.
\newblock {What Is Amazon Forecast?}
\newblock Amazon Forecast Developer Guide, 2026.
\newblock URL \url{https://docs.aws.amazon.com/forecast/latest/dg/what-is-forecast.html}.
\newblock Accessed 2026-09-16.

\bibitem[Ansari et~al.(2024)Ansari, Stella, Turkmen, et~al.]{ansari2024chronos}
Abdul~Fatir Ansari, Lorenzo Stella, Caner Turkmen, et~al.
\newblock {Chronos: Learning the Language of Time Series}, 2024.
\newblock URL \url{https://arxiv.org/abs/2403.07815v3}.

\bibitem[{Binance}(n.d.)]{binancedata}
{Binance}.
\newblock {Binance Public Data}.
\newblock GitHub repository for historical spot and futures market data, n.d.
\newblock URL \url{https://github.com/binance/binance-public-data}.

\bibitem[{California Department of Transportation}(n.d.)]{caltranspems}
{California Department of Transportation}.
\newblock {Performance Measurement System (PeMS)}.
\newblock Traffic data service, n.d.
\newblock URL \url{https://pems.dot.ca.gov/}.

\bibitem[Chang et~al.(2023)Chang, Wang, Peng, and Chen]{chang2023llm4ts}
Ching Chang, Wei-Yao Wang, Wen-Chih Peng, and Tien-Fu Chen.
\newblock {LLM4TS: Aligning Pre-Trained LLMs as Data-Efficient Time-Series Forecasters}, 2023.
\newblock URL \url{https://arxiv.org/abs/2308.08469v6}.

\bibitem[Christ et~al.(2024)Christ, Gunn, and Zamir]{christ2024undetectable}
Miranda Christ, Sam Gunn, and Or~Zamir.
\newblock {Undetectable Watermarks for Language Models}.
\newblock In \emph{Conference on Learning Theory}, 2024.
\newblock URL \url{https://arxiv.org/abs/2306.09194v1}.

\bibitem[Das et~al.(2023)Das, Kong, Sen, and Zhou]{das2024timesfm}
Abhimanyu Das, Weihao Kong, Rajat Sen, and Yichen Zhou.
\newblock {A decoder-only foundation model for time-series forecasting}, 2023.
\newblock URL \url{https://arxiv.org/abs/2310.10688v4}.

\bibitem[Dathathri et~al.(2024)Dathathri, See, Ghaisas, et~al.]{dathathri2024synthid}
Sumanth Dathathri, Abigail See, Sumedh Ghaisas, et~al.
\newblock {Scalable watermarking for identifying large language model outputs}.
\newblock \emph{Nature}, 634:\penalty0 818--823, 2024.
\newblock \doi{10.1038/s41586-024-08025-4}.
\newblock URL \url{https://www.nature.com/articles/s41586-024-08025-4}.

\bibitem[Deng et~al.(2026{\natexlab{a}})Deng, Cai, Lu, Qian, Sun, Luan, Li, Jiang, and Bai]{deng2026search}
Kangcheng Deng, Hui Cai, Jiacheng Lu, Chester~Zhongshu Qian, Rui Sun, Beidi Luan, Jing Li, Daxin Jiang, and Zuo Bai.
\newblock {From Search to Research: Exploring Search Scaling in Autonomous Quantitative Factor Mining}, 2026{\natexlab{a}}.
\newblock URL \url{https://arxiv.org/abs/2609.35559}.

\bibitem[Deng et~al.(2026{\natexlab{b}})Deng, Yang, Cai, Lu, Li, Sun, Luan, Li, Jiang, and Bai]{deng2026autoalphabench}
Kangcheng Deng, Qixuan Yang, Hui Cai, Jiacheng Lu, Xianwei Li, Rui Sun, Beidi Luan, Jing Li, Daxin Jiang, and Zuo Bai.
\newblock {AutoAlphaBench: Can an Agent Find Alpha that Survives the Future?}, 2026{\natexlab{b}}.
\newblock URL \url{https://arxiv.org/abs/2611.37610}.

\bibitem[{Federal Reserve Bank of St. Louis}(n.d.)]{freddata}
{Federal Reserve Bank of St. Louis}.
\newblock {FRED: Federal Reserve Economic Data}.
\newblock Economic data service, n.d.
\newblock URL \url{https://fred.stlouisfed.org/}.

\bibitem[Ferro(2014)]{ferro2014fair}
C.~A.~T. Ferro.
\newblock {Fair scores for ensemble forecasts}.
\newblock \emph{Quarterly Journal of the Royal Meteorological Society}, 140:\penalty0 1917--1923, 2014.
\newblock \doi{10.1002/qj.2270}.
\newblock URL \url{https://doi.org/10.1002/qj.2270}.

\bibitem[{Gemma Team}(2025)]{team2025gemma3}
{Gemma Team}.
\newblock {Gemma 3 Technical Report}, 2025.
\newblock URL \url{https://arxiv.org/abs/2503.19786v1}.

\bibitem[Gloaguen et~al.(2024)Gloaguen, Jovanovi\'{c}, Staab, and Vechev]{gloaguen2024spoofing}
Thibaud Gloaguen, Nikola Jovanovi\'{c}, Robin Staab, and Martin Vechev.
\newblock {Discovering Spoofing Attempts on Language Model Watermarks}, 2024.
\newblock URL \url{https://arxiv.org/abs/2410.02693v2}.

\bibitem[Gneiting \& Raftery(2007)Gneiting and Raftery]{gneiting2007proper}
Tilmann Gneiting and Adrian~E Raftery.
\newblock {Strictly Proper Scoring Rules, Prediction, and Estimation}.
\newblock \emph{Journal of the American Statistical Association}, 102:\penalty0 359--378, 2007.
\newblock \doi{10.1198/016214506000001437}.
\newblock URL \url{https://doi.org/10.1198/016214506000001437}.

\bibitem[Gneiting et~al.(2007)Gneiting, Balabdaoui, and Raftery]{gneiting2007calibration}
Tilmann Gneiting, Fadoua Balabdaoui, and Adrian~E. Raftery.
\newblock {Probabilistic Forecasts, Calibration and Sharpness}.
\newblock \emph{Journal of the Royal Statistical Society Series B: Statistical Methodology}, 69:\penalty0 243--268, 2007.
\newblock \doi{10.1111/j.1467-9868.2007.00587.x}.
\newblock URL \url{https://doi.org/10.1111/j.1467-9868.2007.00587.x}.

\bibitem[Godahewa et~al.(2021)Godahewa, Bergmeir, Webb, Hyndman, and Montero-Manso]{godahewa2021monash}
Rakshitha Godahewa, Christoph Bergmeir, Geoffrey~I. Webb, Rob~J. Hyndman, and Pablo Montero-Manso.
\newblock {Monash Time Series Forecasting Archive}.
\newblock In \emph{Advances in Neural Information Processing Systems Datasets and Benchmarks Track}, 2021.
\newblock URL \url{https://arxiv.org/abs/2105.06643v1}.

\bibitem[Grattafiori et~al.(2024)Grattafiori, Dubey, Jauhri, et~al.]{grattafiori2024llama3}
Aaron Grattafiori, Abhimanyu Dubey, Abhinav Jauhri, et~al.
\newblock {The Llama 3 Herd of Models}, 2024.
\newblock URL \url{https://arxiv.org/abs/2407.21783v3}.

\bibitem[Gruver et~al.(2023)Gruver, Finzi, Qiu, and Wilson]{gruver2023llmtime}
Nate Gruver, Marc Finzi, Shikai Qiu, and Andrew~Gordon Wilson.
\newblock {Large Language Models Are Zero-Shot Time Series Forecasters}.
\newblock In \emph{Advances in Neural Information Processing Systems}, 2023.
\newblock URL \url{https://arxiv.org/abs/2310.07820v3}.

\bibitem[He et~al.(2024)He, Yu, Ren, Wu, and Cheng]{he2024wgtd}
Hengzhi He, Peiyu Yu, Junpeng Ren, Ying~Nian Wu, and Guang Cheng.
\newblock {Watermarking Generative Tabular Data}, 2024.
\newblock URL \url{https://arxiv.org/abs/2405.14018}.

\bibitem[Herzen et~al.(2022)Herzen, L\"{a}ssig, Piazzetta, et~al.]{herzen2022darts}
Julien Herzen, Francesco L\"{a}ssig, Samuele~Giuliano Piazzetta, et~al.
\newblock {Darts: User-Friendly Modern Machine Learning for Time Series}.
\newblock \emph{Journal of Machine Learning Research}, 23:\penalty0 1--6, 2022.
\newblock URL \url{https://arxiv.org/abs/2110.03224v3}.

\bibitem[Hu et~al.(2024)Hu, Chen, Wu, Wu, Zhang, and Huang]{hu2024unbiased}
Zhengmian Hu, Lichang Chen, Xidong Wu, Yihan Wu, Hongyang Zhang, and Heng Huang.
\newblock {Unbiased Watermark for Large Language Models}.
\newblock In \emph{International Conference on Learning Representations}, 2024.
\newblock URL \url{https://arxiv.org/abs/2310.10669v2}.

\bibitem[{Hugging Face}(2026)]{huggingface2026tgi}
{Hugging Face}.
\newblock {Text Generation Inference}.
\newblock Official software documentation, 2026.
\newblock URL \url{https://github.com/huggingface/text-generation-inference}.
\newblock Accessed 2026-09-16.

\bibitem[Jiang et~al.(2023)Jiang, Sablayrolles, Mensch, et~al.]{jiang2023mistral}
Albert~Q. Jiang, Alexandre Sablayrolles, Arthur Mensch, et~al.
\newblock {Mistral 7B}, 2023.
\newblock URL \url{https://arxiv.org/abs/2310.06825v1}.

\bibitem[Jin et~al.(2024)Jin, Wang, Ma, et~al.]{jin2024timellm}
Ming Jin, Shiyu Wang, Lintao Ma, et~al.
\newblock {Time-LLM: Time Series Forecasting by Reprogramming Large Language Models}.
\newblock In \emph{International Conference on Learning Representations}, 2024.
\newblock URL \url{https://arxiv.org/abs/2310.01728v2}.

\bibitem[Jovanovi\'{c} et~al.(2024)Jovanovi\'{c}, Staab, and Vechev]{jovanovic2024stealing}
Nikola Jovanovi\'{c}, Robin Staab, and Martin Vechev.
\newblock {Watermark Stealing in Large Language Models}.
\newblock In \emph{International Conference on Machine Learning}, 2024.
\newblock URL \url{https://arxiv.org/abs/2402.19361v2}.

\bibitem[Kim et~al.(2026)Kim, Shin, Choi, Park, and Lee]{kim2026lvqmark}
Dongbin Kim, Geonwoo Shin, Yujin Choi, Soyeon Park, and Jaewook Lee.
\newblock {A Locally Tokenized Generative Model for Robust Time-Series Watermarking}, 2026.
\newblock URL \url{https://arxiv.org/abs/2608.19727}.

\bibitem[Kirchenbauer et~al.(2023)Kirchenbauer, Geiping, Wen, Katz, Miers, and Goldstein]{kirchenbauer2023watermark}
John Kirchenbauer, Jonas Geiping, Yuxin Wen, Jonathan Katz, Ian Miers, and Tom Goldstein.
\newblock {A Watermark for Large Language Models}.
\newblock In \emph{Proceedings of the 40th International Conference on Machine Learning}, volume 202 of \emph{Proceedings of Machine Learning Research}, pp.\  17061--17084. PMLR, 2023.
\newblock URL \url{https://proceedings.mlr.press/v202/kirchenbauer23a.html}.

\bibitem[Kirchenbauer et~al.(2024)Kirchenbauer, Geiping, Wen, Shu, Saifullah, Kong, Fernando, Saha, Goldblum, and Goldstein]{kirchenbauer2023reliability}
John Kirchenbauer, Jonas Geiping, Yuxin Wen, Manli Shu, Khalid Saifullah, Kezhi Kong, Kasun Fernando, Aniruddha Saha, Micah Goldblum, and Tom Goldstein.
\newblock {On the Reliability of Watermarks for Large Language Models}.
\newblock In \emph{International Conference on Learning Representations}, 2024.
\newblock URL \url{https://arxiv.org/abs/2306.04634v4}.

\bibitem[Kuditipudi et~al.(2024)Kuditipudi, Thickstun, Hashimoto, and Liang]{kuditipudi2023robust}
Rohith Kuditipudi, John Thickstun, Tatsunori Hashimoto, and Percy Liang.
\newblock {Robust Distortion-free Watermarks for Language Models}.
\newblock \emph{Transactions on Machine Learning Research}, 2024.
\newblock URL \url{https://openreview.net/forum?id=FpaCL1M02C}.

\bibitem[Lai et~al.(2018)Lai, Chang, Yang, and Liu]{lai2018lstnet}
Guokun Lai, Wei-Cheng Chang, Yiming Yang, and Hanxiao Liu.
\newblock {Modeling Long- and Short-Term Temporal Patterns with Deep Neural Networks}.
\newblock In \emph{International ACM SIGIR Conference on Research and Development in Information Retrieval}, 2018.
\newblock URL \url{https://arxiv.org/abs/1703.07015v3}.

\bibitem[Lu et~al.(2026{\natexlab{a}})Lu, Li, Bai, Song, Li, Jiang, and Guan]{lu2026arctrace}
Jiacheng Lu, Yiming Li, Zuo Bai, Tao Song, Jing Li, Daxin Jiang, and Haibing Guan.
\newblock {ArcTrace: Black-Box Ownership Verification of LLM-Based Forecasting Models via Learned Numeric Preferences}.
\newblock Research Square preprint, 2026{\natexlab{a}}.
\newblock URL \url{https://doi.org/10.21203/rs.3.rs-11528359/v1}.

\bibitem[Lu et~al.(2026{\natexlab{b}})Lu, Li, Song, Wang, Qu, Guan, and Zhang]{lu2026bicot}
Jiacheng Lu, Yiming Li, Tao Song, Weijian Wang, Wenjie Qu, Haibing Guan, and Jiaheng Zhang.
\newblock {Echoes within the Reasoning: Stealthy and Effective Watermarking via Chain of Thought}.
\newblock In \emph{Proceedings of the 43rd International Conference on Machine Learning}, volume 306 of \emph{Proceedings of Machine Learning Research}, pp.\  81212--81235. PMLR, 2026{\natexlab{b}}.
\newblock URL \url{https://proceedings.mlr.press/v306/lu26q.html}.

\bibitem[Lu et~al.(2026{\natexlab{c}})Lu, Wang, Xiao, Hua, Song, Peng, Hua, and Guan]{lu2026m3tr}
Jiacheng Lu, Weijian Wang, Mingyuan Xiao, Yang Hua, Tao Song, Bo~Peng, Cheng Hua, and Haibing Guan.
\newblock {M$^3$TR: Temporal Retrieval Enhanced Multi-Modal Micro-video Popularity Prediction}.
\newblock In \emph{Proceedings of the 34th ACM International Conference on Multimedia}, pp.\  7129--7137. ACM, 2026{\natexlab{c}}.
\newblock \doi{10.1145/3767308.3834936}.
\newblock URL \url{https://doi.org/10.1145/3767308.3834936}.

\bibitem[Lu et~al.(2026{\natexlab{d}})Lu, Yang, Song, Jiang, Li, Bai, and Guan]{lu2026certclaim}
Jiacheng Lu, Qixuan Yang, Tao Song, Daxin Jiang, Jing Li, Zuo Bai, and Haibing Guan.
\newblock {CertClaim: Towards Certified Model-Claim Verification for Coding-Agent Services}, 2026{\natexlab{d}}.
\newblock URL \url{https://arxiv.org/abs/2611.01950}.

\bibitem[Makridakis et~al.(2020)Makridakis, Spiliotis, and Assimakopoulos]{makridakis2020m4}
Spyros Makridakis, Evangelos Spiliotis, and Vassilios Assimakopoulos.
\newblock {The M4 Competition: 100,000 time series and 61 forecasting methods}.
\newblock \emph{International Journal of Forecasting}, 36:\penalty0 54--74, 2020.
\newblock \doi{10.1016/j.ijforecast.2019.04.014}.
\newblock URL \url{https://doi.org/10.1016/j.ijforecast.2019.04.014}.

\bibitem[{Max Planck Institute for Biogeochemistry}(n.d.)]{mpijenaclimate}
{Max Planck Institute for Biogeochemistry}.
\newblock {Weather Station at the Max Planck Institute for Biogeochemistry, Jena}.
\newblock Jena climate data archive, n.d.
\newblock URL \url{https://www.bgc-jena.mpg.de/wetter/}.

\bibitem[{Meta}(2024)]{meta2024llama32}
{Meta}.
\newblock {Llama 3.2 Model Card}, 2024.
\newblock URL \url{https://github.com/meta-llama/llama-models/blob/main/models/llama3_2/MODEL_CARD.md}.

\bibitem[{Mistral AI}(2024)]{mistral2024ministral}
{Mistral AI}.
\newblock {Ministral-8B-Instruct-2410 Model Card}.
\newblock Hugging Face Model Hub, 2024.
\newblock URL \url{https://huggingface.co/mistralai/Ministral-8B-Instruct-2410}.

\bibitem[{Mistral AI}(2025)]{mistral2025small3}
{Mistral AI}.
\newblock {Mistral-Small-24B-Instruct-2501 Model Card}, 2025.
\newblock URL \url{https://huggingface.co/mistralai/Mistral-Small-24B-Instruct-2501}.

\bibitem[{National Energy System Operator}(2026)]{carbonintensity}
{National Energy System Operator}.
\newblock {Carbon Intensity API for Great Britain}, 2026.
\newblock URL \url{https://carbonintensity.org.uk/}.

\bibitem[Ngo et~al.(2026)Ngo, Ray, Seshadri, Scott, Obitayo, Kumar, Potluru, Pistoia, and Veloso]{ngo2024adaptive}
Dung~Daniel Ngo, Archan Ray, Akshay Seshadri, Daniel Scott, Saheed Obitayo, Niraj Kumar, Vamsi~K. Potluru, Marco Pistoia, and Manuela Veloso.
\newblock {Adaptive and Robust Watermark for Generative Tabular Data}.
\newblock In \emph{Proceedings of the 42nd Conference on Uncertainty in Artificial Intelligence}, volume 337 of \emph{Proceedings of Machine Learning Research}, pp.\  4796--4831. PMLR, 2026.
\newblock URL \url{https://proceedings.mlr.press/v337/ngo26a.html}.

\bibitem[Nie et~al.(2023)Nie, Nguyen, Sinthong, and Kalagnanam]{nie2023patchtst}
Yuqi Nie, Nam~H. Nguyen, Phanwadee Sinthong, and Jayant Kalagnanam.
\newblock {A Time Series is Worth 64 Words: Long-term Forecasting with Transformers}.
\newblock In \emph{International Conference on Learning Representations}, 2023.
\newblock URL \url{https://arxiv.org/abs/2211.14730v2}.

\bibitem[{Nixtla}(2026)]{nixtla2026timegpt}
{Nixtla}.
\newblock {TimeGPT: Forecasting API and Pretrained Time-Series Model}.
\newblock Official software documentation, 2026.
\newblock URL \url{https://github.com/Nixtla/nixtla}.
\newblock Accessed 2026-09-16.

\bibitem[{NOAA Center for Operational Oceanographic Products and Services}(2026)]{noaacoops}
{NOAA Center for Operational Oceanographic Products and Services}.
\newblock {CO-OPS Data Retrieval API: Water Levels and Meteorological Observations}, 2026.
\newblock URL \url{https://api.tidesandcurrents.noaa.gov/}.

\bibitem[{OpenAI}(2025)]{openai2025gptoss}
{OpenAI}.
\newblock {gpt-oss-120b \& gpt-oss-20b Model Card}, 2025.
\newblock URL \url{https://arxiv.org/abs/2508.10925}.

\bibitem[{Qwen} et~al.(2024){Qwen}, Yang, Yang, et~al.]{yang2024qwen25}
{Qwen}, An~Yang, Baosong Yang, et~al.
\newblock {Qwen2.5 Technical Report}, 2024.
\newblock URL \url{https://arxiv.org/abs/2412.15115v2}.

\bibitem[{Qwen Team}(2025)]{qwen2025instruct2507}
{Qwen Team}.
\newblock {Qwen3-4B-Instruct-2507 Model Card}.
\newblock Hugging Face Model Hub, 2025.
\newblock URL \url{https://huggingface.co/Qwen/Qwen3-4B-Instruct-2507}.

\bibitem[{Qwen Team}(2026)]{qwen2026qwen35}
{Qwen Team}.
\newblock {Qwen3.5: Towards Native Multimodal Agents}.
\newblock Qwen Blog, February 2026.
\newblock URL \url{https://qwen.ai/blog?id=qwen3.5}.

\bibitem[Rasul et~al.(2023)Rasul, Ashok, Williams, et~al.]{rasul2023lagllama}
Kashif Rasul, Arjun Ashok, Andrew~Robert Williams, et~al.
\newblock {Lag-Llama: Towards Foundation Models for Probabilistic Time Series Forecasting}, 2023.
\newblock URL \url{https://arxiv.org/abs/2310.08278v3}.

\bibitem[Ross et~al.(2011)Ross, Gordon, and Bagnell]{ross2011reduction}
St{\'e}phane Ross, Geoffrey Gordon, and Drew Bagnell.
\newblock {A Reduction of Imitation Learning and Structured Prediction to No-Regret Online Learning}.
\newblock In \emph{Proceedings of the Fourteenth International Conference on Artificial Intelligence and Statistics}, volume~15 of \emph{Proceedings of Machine Learning Research}, pp.\  627--635. PMLR, 2011.
\newblock URL \url{https://proceedings.mlr.press/v15/ross11a.html}.

\bibitem[Sadasivan et~al.(2023)Sadasivan, Kumar, Balasubramanian, Wang, and Feizi]{sadasivan2023detection}
Vinu~Sankar Sadasivan, Aounon Kumar, Sriram Balasubramanian, Wenxiao Wang, and Soheil Feizi.
\newblock {Can AI-Generated Text be Reliably Detected?}, 2023.
\newblock URL \url{https://arxiv.org/abs/2303.11156v4}.

\bibitem[Scheuerer \& Hamill(2015)Scheuerer and Hamill]{scheuerer2015variogram}
Michael Scheuerer and Thomas~M. Hamill.
\newblock {Variogram-Based Proper Scoring Rules for Probabilistic Forecasts of Multivariate Quantities}.
\newblock \emph{Monthly Weather Review}, 143\penalty0 (4):\penalty0 1321--1334, 2015.
\newblock \doi{10.1175/MWR-D-14-00269.1}.
\newblock URL \url{https://doi.org/10.1175/MWR-D-14-00269.1}.

\bibitem[Soi et~al.(2025)Soi, Zhu, Abiad, Shankar, Galjaard, Wang, and Chen]{soi2025timewak}
Zhi~Wen Soi, Chaoyi Zhu, Fouad Abiad, Aditya Shankar, Jeroen~M. Galjaard, Huijuan Wang, and Lydia~Y. Chen.
\newblock {TimeWak: Temporal Chained-Hashing Watermark for Time Series Data}.
\newblock In \emph{Advances in Neural Information Processing Systems}, volume~38, 2025.
\newblock URL \url{https://openreview.net/forum?id=akhhwQh6UV}.

\bibitem[Trindade(2015)]{trindade2015electricity}
Artur Trindade.
\newblock {ElectricityLoadDiagrams20112014}.
\newblock UCI Machine Learning Repository, 2015.
\newblock URL \url{https://doi.org/10.24432/C58C86}.

\bibitem[{Unit8}(n.d.)]{dartsdatasets}
{Unit8}.
\newblock {Darts Dataset Loaders and Source References}.
\newblock Dataset documentation, n.d.
\newblock URL \url{https://unit8co.github.io/darts/generated_api/darts.datasets.html}.

\bibitem[{U.S. Geological Survey}(2026)]{usgsnwis}
{U.S. Geological Survey}.
\newblock {National Water Information System: Instantaneous Values Web Service}, 2026.
\newblock URL \url{https://waterservices.usgs.gov/}.

\bibitem[van Schaik(2024)]{vanschaik2024htw}
N.~J.~I. van Schaik.
\newblock {Time's Up! Robust Watermarking in Large Language Models for Time Series Generation}.
\newblock Bachelor thesis, Delft University of Technology, 2024.
\newblock URL \url{https://resolver.tudelft.nl/uuid:dbbf9d34-08ba-43d6-8ec4-0240ec00a2b7}.

\bibitem[Wang et~al.(2026)Wang, Zhao, Lu, Sun, Luan, Shi, Li, Jiang, and Bai]{wang2026livesearch}
Sinuo Wang, Wentao Zhao, Jiacheng Lu, Rui Sun, Beidi Luan, Qiming Shi, Jing Li, Daxin Jiang, and Zuo Bai.
\newblock {LiveSearch: Questions as Executable Verifier Code for a Live Benchmark of Professional-Source Financial Search Agents}, 2026.
\newblock URL \url{https://arxiv.org/abs/2610.37166}.

\bibitem[Wu et~al.(2021)Wu, Xu, Wang, and Long]{wu2021autoformer}
Haixu Wu, Jiehui Xu, Jianmin Wang, and Mingsheng Long.
\newblock {Autoformer: Decomposition Transformers with Auto-Correlation for Long-Term Series Forecasting}, 2021.
\newblock URL \url{https://arxiv.org/abs/2106.13008v5}.

\bibitem[Wu et~al.(2024)Wu, Hu, Guo, Zhang, and Huang]{wu2024dipmark}
Yihan Wu, Zhengmian Hu, Junfeng Guo, Hongyang Zhang, and Heng Huang.
\newblock {A Resilient and Accessible Distribution-Preserving Watermark for Large Language Models}.
\newblock In \emph{International Conference on Machine Learning}, 2024.
\newblock URL \url{https://arxiv.org/abs/2310.07710v2}.

\bibitem[Xue \& Salim(2022)Xue and Salim]{xue2023promptcast}
Hao Xue and Flora~D. Salim.
\newblock {PromptCast: A New Prompt-based Learning Paradigm for Time Series Forecasting}, 2022.
\newblock URL \url{https://arxiv.org/abs/2210.08964v5}.

\bibitem[{Yahoo Finance}(n.d.)]{yahooapple}
{Yahoo Finance}.
\newblock {Apple Inc. (AAPL) Historical Data}.
\newblock Historical daily equity prices, n.d.
\newblock URL \url{https://finance.yahoo.com/quote/AAPL/history/}.

\bibitem[Yang et~al.(2025)Yang, Li, Yang, et~al.]{yang2025qwen3}
An~Yang, Anfeng Li, Baosong Yang, et~al.
\newblock {Qwen3 Technical Report}, 2025.
\newblock URL \url{https://arxiv.org/abs/2505.09388v1}.

\bibitem[Yuan et~al.(2025)Yuan, Yang, Xing, Chen, Hung, and Yin]{yuan2025waltz}
Wei Yuan, Chaoqun Yang, Yu~Xing, Tong Chen, Nguyen Quoc~Viet Hung, and Hongzhi Yin.
\newblock {Watermarking Large Language Model-based Time Series Forecasting}, 2025.
\newblock URL \url{https://arxiv.org/abs/2507.20762}.

\bibitem[Zhao et~al.(2023)Zhao, Ananth, Li, and Wang]{zhao2023unigram}
Xuandong Zhao, Prabhanjan Ananth, Lei Li, and Yu-Xiang Wang.
\newblock {Provable Robust Watermarking for AI-Generated Text}, 2023.
\newblock URL \url{https://arxiv.org/abs/2306.17439v2}.

\bibitem[Zhao et~al.(2025)Zhao, Li, and Wang]{zhao2024pf}
Xuandong Zhao, Lei Li, and Yu-Xiang Wang.
\newblock {Permute-and-Flip: An optimally stable and watermarkable decoder for LLMs}.
\newblock In \emph{International Conference on Learning Representations}, 2025.
\newblock URL \url{https://openreview.net/forum?id=YyVVicZ32M}.

\bibitem[Zheng et~al.(2024)Zheng, Xia, Pang, Liu, Ren, Chu, Cao, and Xiong]{zheng2024tabularmark}
Yihao Zheng, Haocheng Xia, Junyuan Pang, Jinfei Liu, Kui Ren, Lingyang Chu, Yang Cao, and Li~Xiong.
\newblock {TabularMark: Watermarking Tabular Datasets for Machine Learning}.
\newblock In \emph{Proceedings of the 2024 on ACM SIGSAC Conference on Computer and Communications Security}, pp.\  3570--3584, 2024.
\newblock \doi{10.1145/3658644.3690373}.
\newblock URL \url{https://doi.org/10.1145/3658644.3690373}.

\bibitem[Zhou et~al.(2021)Zhou, Zhang, Peng, Zhang, Li, Xiong, and Zhang]{zhou2021informer}
Haoyi Zhou, Shanghang Zhang, Jieqi Peng, Shuai Zhang, Jianxin Li, Hui Xiong, and Wancai Zhang.
\newblock {Informer: Beyond Efficient Transformer for Long Sequence Time-Series Forecasting}.
\newblock In \emph{AAAI Conference on Artificial Intelligence}, 2021.
\newblock URL \url{https://arxiv.org/abs/2012.07436v3}.

\bibitem[Zhou et~al.(2023)Zhou, Niu, Wang, Sun, and Jin]{zhou2023gpt4ts}
Tian Zhou, PeiSong Niu, Xue Wang, Liang Sun, and Rong Jin.
\newblock {One Fits All: Power General Time Series Analysis by Pretrained LM}.
\newblock In \emph{Advances in Neural Information Processing Systems}, 2023.
\newblock URL \url{https://arxiv.org/abs/2302.11939v6}.

\bibitem[Zhu et~al.(2025)Zhu, Tang, Galjaard, Chen, Birke, Bos, and Chen]{zhu2025tabwak}
Chaoyi Zhu, Jiayi Tang, Jeroen~M. Galjaard, Pin-Yu Chen, Robert Birke, Cornelis Bos, and Lydia~Y. Chen.
\newblock {TabWak: A Watermark for Tabular Diffusion Models}.
\newblock In \emph{International Conference on Learning Representations}, 2025.
\newblock URL \url{https://openreview.net/forum?id=71pur4y8gs}.

\bibitem[Zhu et~al.(2026)Zhu, Zhao, Sun, Luan, Lu, Wang, Li, Jiang, He, and Bai]{zhu2026ktdfin}
Taojie Zhu, Wentao Zhao, Rui Sun, Beidi Luan, Jiacheng Lu, Sinuo Wang, Jing Li, Daxin Jiang, Yonghong He, and Zuo Bai.
\newblock {From Knowing to Doing: A Memory-Controlled Benchmark for LLM Trading Agents on Stock Markets}, 2026.
\newblock URL \url{https://arxiv.org/abs/2605.28359}.

\bibitem[Zippenfenig(2023)]{openmeteo}
Patrick Zippenfenig.
\newblock {Open-Meteo.com Weather API}, 2023.
\newblock URL \url{https://open-meteo.com/}.

\end{thebibliography}
\bibliographystyle{iclr2027_conference}
\endgroup
\clearpage
\appendix
\subsection*{Contents of the appendix}
\renewcommand{\prosefill}{\parfillskip=0pt plus .215\textwidth\relax}
\prosefill
\startcontents[appendix]
\printcontents[appendix]{}{1}{\small\setcounter{tocdepth}{2}}
\section{Forecasting and evaluation protocol}
\label{app:protocol}

\subsection{Evaluation units and serialization}
Each forecast unit consists of $2H$ observations followed by $H$ future values. Of the 984 units in the main set, 336 have $H=24$, 336 have $H=64$, and 312 have $H=128$. Thirteen datasets contribute 24 units per horizon. M4 yearly contributes 24 units at each of the two shorter horizons. For the long multivariate series, we draw nonoverlapping windows of length $3H$ from the final 20\% of each series. For M4, we take the last $3H$ observations of each selected series. All values in a window must be finite, and the context must vary. We keep series and channels distinct when forming bootstrap clusters.

The four confirmation sets contain 471 units in total. For finance/M4, we target eight units per dataset and horizon. We order eligible candidates deterministically by hash and cycle through horizons 128, 64, and 24, skipping overlapping windows. Eight dataset groups contribute 24 units each, Apple contributes five, and TSMC contributes two, for a total of 199. ETT and LSF4 each contain 84 units. Monash/Darts contains 104 units from 25 datasets. We release 64 sampled trajectories per unit on the main set and 128 on each confirmation set.

For the LLM experiments, we use LLMTIME \citep{gruver2023llmtime} to serialize observations as base-10 digits and sample future digits from an open-weight language model (Appendix~\ref{app:models}). Appendix~\ref{app:rb-tsfm} describes the separate sampling procedures for Chronos-T5 and TimesFM. Given the context $z=(z_1,\ldots,z_{2H})$, LLMTIME scales each value $x$ using
\begin{equation}
 o=\min z-0.3(\max z-\min z),\qquad
 s=Q_{0.95}(z)-o,\qquad A(x)=\frac{x-o}{s},
\label{eq:appscaler}
\end{equation}
where we set $s=1$ if the computed scale is zero. The serializer uses a fixed quantum $q=10^{-3}$ in scaled units. For each unit, we set $n$ to the most frequent digit width in the unmarked control ensemble. At least half the emitted values must have this width.

The verifier applies the same fixed-point rule $V=\lfloor A(x)/q\rfloor$ to every released value. It retains only finite, nonnegative integers with exactly $n$ digits and counts every exclusion without imputing or repairing values. Across the nine operations, the mean fraction of cells excluded per unit is 9.7\% on the main set and 8.6--11.9\% on the confirmation sets. For unmodified releases, the means range from 8.4\% to 11.8\%. Gaussian noise at $0.1\sigma$ raises these rates by 0.4--1.2 percentage points. In some units, the exclusion rate approaches 50\%. The public metadata includes the affine map, $n$, $\Delta$, the nonce, and the original forecast-step indices. The verifier thus has access to $\Delta$ without needing the control ensemble used to compute it.

The main generator uses temperature 0.7 and top-$p$ sampling with $p=0.9$. We compute the population standard deviation across scaled control trajectories at each step and use the median across steps to set $\Delta$ in Equation~\ref{eq:bandwidth}. For a given model and unit, all methods use the same perturbation amplitudes derived from the control ensemble.

Before the larger evaluations, we compared digit schedules and band phases on a development set of 64 units (dev-64). We requested 128 trajectories per unit and used public-label development keys and 4,095 decoys. The ablation tables specify the steering strength and settings for each comparison.

\subsection{Dataset sources}
\label{app:dataset-sources}
Tables~\ref{tab:dataset-sources}--\ref{tab:darts-sources} list the sources for the five evaluation sets. The main set combines the ETT benchmark \citep{zhou2021informer}, four long-sequence forecasting datasets \citep{lai2018lstnet,wu2021autoformer}, and six sampling frequencies from the M4 competition \citep{makridakis2020m4}. The Monash/Darts set includes 17 datasets from the Monash archive \citep{godahewa2021monash} and eight examples from Darts \citep{herzen2022darts,dartsdatasets}.

\begin{table}[htbp]
\centering\small\setlength{\tabcolsep}{4pt}
\caption{Data sources for the main, ETT, LSF4, and finance/M4 sets. Appendix~\ref{app:protocol} describes how we select windows at each forecast horizon.}
\label{tab:dataset-sources}
\begin{tabular}{@{}>{\raggedright\arraybackslash}p{.28\linewidth}>{\raggedright\arraybackslash}p{.29\linewidth}>{\raggedright\arraybackslash}p{.37\linewidth}@{}}
\toprule
Datasets & Source or benchmark & Reference\\
\midrule
ETTh1, ETTh2, ETTm1,~ETTm2 & Electricity Transformer~Temperature & \citet{zhou2021informer}\\
Electricity & UCI ElectricityLoadDiagrams & \citet{trindade2015electricity}\\
Exchange Rate & LSTNet exchange-rate~benchmark & \citet{lai2018lstnet}\\
Traffic & Caltrans PeMS, benchmark~preprocessing & \citet{caltranspems,lai2018lstnet}\\
Weather & MPI-BGC Jena weather station & \citet{mpijenaclimate,wu2021autoformer}\\
M4 daily, hourly, monthly, quarterly, weekly, yearly & M4 competition training series & \citet{makridakis2020m4}\\
FRED foreign exchange and~interest~rates & Federal Reserve Bank~of~St.~Louis & \citet{freddata}\\
ETH hourly & Binance ETHUSDT market data & \citet{binancedata}\\
Apple daily & Yahoo Finance historical prices & \citet{yahooapple}\\
TSMC daily & LLMTIME memorization~dataset & \citet{gruver2023llmtime}\\
\bottomrule
\end{tabular}
\end{table}

The finance/M4 set draws on Apple, TSMC, ETHUSDT, three exchange rates (JPY/USD, USD/EUR, and USD/GBP), and four interest rate series (the federal funds rate, the US 2-year and 10-year yields, and the term spread). It also includes five M4 frequency groups from daily to yearly. We use the 2022 daily TSMC series distributed with LLMTIME.

\begin{table}[htbp]
\centering\small\setlength{\tabcolsep}{5pt}
\caption{The 17 Monash datasets in the 104-unit Monash/Darts set \citep{godahewa2021monash}. Counts indicate the number of units evaluated. The links lead to the Zenodo records for each dataset. When two links appear, they identify versions with and without missing values.}
\label{tab:monash-sources}
\begin{tabular}{@{}lrl@{}}
\toprule
Dataset & Units & Archive record\\
\midrule
Australian electricity demand & 9 & \href{https://doi.org/10.5281/zenodo.4659727}{4659727}\\
Bitcoin & 9 & \href{https://doi.org/10.5281/zenodo.5121965}{5121965} / \href{https://doi.org/10.5281/zenodo.5122101}{5122101} (variants)\\
CIF 2016 & 3 & \href{https://doi.org/10.5281/zenodo.4656042}{4656042}\\
COVID deaths & 6 & \href{https://doi.org/10.5281/zenodo.4656009}{4656009}\\
FRED-MD & 9 & \href{https://doi.org/10.5281/zenodo.4654833}{4654833}\\
Hospital & 3 & \href{https://doi.org/10.5281/zenodo.4656014}{4656014}\\
NN5 daily & 6 & \href{https://doi.org/10.5281/zenodo.4656110}{4656110} / \href{https://doi.org/10.5281/zenodo.4656117}{4656117} (variants)\\
NN5 weekly & 3 & \href{https://doi.org/10.5281/zenodo.4656125}{4656125}\\
Pedestrian counts & 9 & \href{https://doi.org/10.5281/zenodo.4656626}{4656626}\\
Saugeen river flow & 3 & \href{https://doi.org/10.5281/zenodo.4656058}{4656058}\\
Sunspot & 3 & \href{https://doi.org/10.5281/zenodo.4654773}{4654773} / \href{https://doi.org/10.5281/zenodo.4654722}{4654722} (variants)\\
Tourism monthly & 6 & \href{https://doi.org/10.5281/zenodo.4656096}{4656096}\\
Tourism quarterly & 3 & \href{https://doi.org/10.5281/zenodo.4656093}{4656093}\\
Traffic hourly & 9 & \href{https://doi.org/10.5281/zenodo.4656132}{4656132}\\
Traffic weekly & 3 & \href{https://doi.org/10.5281/zenodo.4656135}{4656135}\\
US births & 3 & \href{https://doi.org/10.5281/zenodo.4656049}{4656049}\\
Weather & 9 & \href{https://doi.org/10.5281/zenodo.4654822}{4654822}\\
\bottomrule
\end{tabular}
\end{table}

\begin{table}[htbp]
\centering\small\setlength{\tabcolsep}{5pt}
\caption{The eight Darts examples contribute one unit each. The loader names identify the series in the Darts documentation \citep{herzen2022darts,dartsdatasets}.}
\label{tab:darts-sources}
\begin{tabular}{@{}ll@{}}
\toprule
Darts loader & Series\\
\midrule
AirPassengersDataset & Monthly airline passengers, 1949--1960\\
AusBeerDataset & Quarterly Australian beer production\\
GasRateCO2Dataset & Gas rate and carbon dioxide measurements\\
HeartRateDataset & Instantaneous heart rate, 1,800 measurements\\
MonthlyMilkDataset & Monthly milk production, 1962--1975\\
SunspotsDataset & Monthly sunspot numbers, 1749--1983\\
WineDataset & Monthly Australian wine sales\\
WoolyDataset & Quarterly Australian woolen yarn production\\
\bottomrule
\end{tabular}
\end{table}

\subsection{Release operations and forecast quality}
Let $d_h$ be the standard deviation of the control ensemble at step $h$ in the original units, with a floor of $10^{-30}$. Rounding replaces $x_{r,h}$ with $a d_h\operatorname{round}(x_{r,h}/(a d_h))$ for $a\in\{0.25,0.5\}$. Gaussian noise adds independent $\mathcal N(0,(a d_h)^2)$ errors for $a\in\{0.05,0.1\}$. We sort whole trajectories lexicographically or shuffle them by a random permutation. Row removal retains $\operatorname{round}(0.7B)$ randomly selected trajectories. Horizon cropping retains the first $\operatorname{round}(0.7H)$ steps with their original indices. The unmodified release (identity) completes the nine registered operations.

We apply each operation separately to the original release. A unit contributes to joint survival only if the verifier detects the watermark in all nine versions. The protocol excludes sequences of operations and temporal subsampling that reindexes the retained steps.

We score the ensemble at each forecast step separately. Given $B$ predictions $x_1,\ldots,x_B$ and the observed outcome $y$ at that step, the fair continuous ranked probability score (CRPS) is
\begin{equation}
 \operatorname{CRPS}_{\mathrm f}(x,y)
 =\frac1B\sum_{r=1}^{B}|x_r-y|
 -\frac{1}{2B(B-1)}\sum_{r=1}^{B}\sum_{r'=1}^{B}|x_r-x_{r'}|.
\label{eq:faircrps}
\end{equation}
We average Equation~\ref{eq:faircrps} over the evaluated steps of each unit, then compare sums of unit scores in Equation~\ref{eq:utility}. Coverage is the fraction of observed outcomes that fall between the empirical 10th and 90th percentiles of the ensemble, with equal weight for each evaluated step. We construct confidence intervals from 2,000 bootstrap draws over clusters defined by dataset and source series. To evaluate forecast quality after a transformation, we score both the transformed ensemble and the unmarked control on the retained steps.

\subsection{Results by evaluation set and dataset}

Tables~\ref{tab:family-detection} and~\ref{tab:family-utility} summarize detection and forecast quality across the five evaluation sets. Monash/Darts shows the largest gap between detection on unmodified releases and joint survival. The verifier detects the watermark in every original release, yet only 55.8\% of units pass all nine tests.

\begin{table}[htbp]
\centering
\caption{Detection rates across five evaluation sets. $I_{40}$ and $I_4$ give the proportions of unmodified releases detected at the two rank thresholds. $Q_a$ and $G_a$ denote rounding and Gaussian noise at $a$ times the control standard deviation. The main set provides 64 trajectories per unit and the confirmation sets provide 128, which affects the amount of evidence available for verification (Theorem~\ref{prop:effective-evidence}).}
\label{tab:family-detection}
\small
\setlength{\tabcolsep}{3pt}
\begin{tabular}{lrrrrrrrrr}
\toprule
Set & $n$ & $I_{40}$ & $I_4$ & $Q_{.25}$ & $Q_{.5}$ & $G_{.1}$ & Drop & Crop & Joint\\
\midrule
Main & 984 & 0.996 & 0.988 & 0.946 & 0.761 & 0.941 & 0.995 & 0.991 & 0.759\\
Finance/M4 & 199 & 1.000 & 1.000 & 0.955 & 0.849 & 0.970 & 1.000 & 0.990 & 0.849\\
ETT & 84 & 0.952 & 0.917 & 0.893 & 0.762 & 0.881 & 0.952 & 0.940 & 0.750\\
LSF4 & 84 & 0.988 & 0.976 & 0.905 & 0.738 & 0.929 & 0.988 & 0.988 & 0.738\\
Monash/Darts & 104 & 1.000 & 0.990 & 0.865 & 0.567 & 0.827 & 0.990 & 0.990 & 0.558\\
\bottomrule
\end{tabular}
\end{table}

\begin{table}[htbp]
\centering
\caption{Changes in forecast quality relative to the unmarked control, with 95\% confidence intervals. Pooled CRPS changes are in percent and coverage changes are in percentage points.}
\label{tab:family-utility}
\small
\setlength{\tabcolsep}{3pt}
\begin{tabular}{lrr}
\toprule
Set & Pooled CRPS [95\% CI] & Coverage [95\% CI]\\
\midrule
Main & +0.26 [+0.10, +0.44] & +0.22 [-0.09, +0.54]\\
Finance/M4 & +0.18 [-0.07, +0.48] & +0.78 [-0.15, +1.48]\\
ETT & +0.01 [-0.24, +0.31] & +0.31 [-0.53, +1.14]\\
LSF4 & +0.71 [+0.48, +0.99] & -0.99 [-2.03, -0.13]\\
Monash/Darts & +0.35 [-0.24, +0.51] & -0.54 [-1.16, +0.15]\\
\bottomrule
\end{tabular}
\end{table}

Table~\ref{tab:main}b breaks down the main results by dataset. Across all five sets, we use the same band-width rule, retain the original step indices, and set perturbation amplitudes from each unit's control ensemble.

\section{Verification guarantees, watermark strength, and forecast distortion}
\label{app:proofs}
\label{app:theory-deep}

\subsection{Assumptions and scope}
The verifier takes a multiset of pairs $(h,V)$, one for each valid forecast value, where $h$ is the original forecast step and $V$ is the integer obtained by serializing the value in units of $q=10^{-3}$. The public scaler, declared digit width, band width, and nonce are fixed before verification. In the ideal model, each key independently generates uniform phases on $\{0,\ldots,\Delta-1\}$ and fair bits for the band colors, all mutually independent. To approximate this model with a pseudorandom function, the implementation uses separate domains for phases and colors and samples the integer phase by rejection sampling to avoid bias.

The rank, row invariance, and decoy variance results apply directly to the verifier, while the displacement and CRPS bounds apply to VFF. We first analyze the effect of numerical changes on a single exponential tilt of a key-independent candidate distribution before nucleus truncation. We then account for correlations between candidate colors and derive the sampling law for the two stages of VFF. Predicting the fraction of evidence retained after a perturbation requires additional assumptions, which we state separately and assess empirically.

\subsection{Finite-sample calibration and release selection}
\begin{proof}[Proof of Theorem~\ref{prop:size}]
Let $N=K+1$ and condition on a null release and its metadata. Applying the same scoring rule to the fixed release for each of the independent, identically distributed key functions makes the score vector $(S_0,\ldots,S_K)$ exchangeable. Draw independent, identically distributed continuous tie breakers $U_0,\ldots,U_K$, independent of the scores, and rank the pairs $(S_k,U_k)$ in decreasing lexicographic order. By exchangeability, the owner's randomized rank $R_0$ is uniform on $\{1,\ldots,N\}$. The conservative rank places every tied decoy ahead of the owner, so $\rho\ge R_0$. Thus, for any integer threshold $1\le t\le N$, the probability of detection under the null satisfies
\begin{equation}
\Pr(\rho\le t\mid X,\text{metadata})
\le\Pr(R_0\le t\mid X,\text{metadata})=t/N.
\end{equation}
The bound allows dependent forecasts and holds with equality when there are no ties.
\end{proof}

\begin{theorem}[Row-order invariance and validity after selection]
\label{prop:invariance}
Permuting the rows leaves the entire score vector, all ties, and $\rho$ unchanged. Under the null assumptions of Theorem~\ref{prop:size}, suppose a key-independent rule retains rows $R'$ and steps $H'$ with their original indices. Then
\begin{equation}
S'_k=\sum_{(r,h)\in\mathcal I\cap(R'\times H')}c_k(h,V_{r,h}),
\qquad
\Pr(\rho'\le t\mid\text{selected release})\le\frac{t}{K+1}.
\label{eq:selection}
\end{equation}
The rule may use the observed null values and independent randomness.
\end{theorem}
\begin{proof}
For any row permutation $\pi$, reindexing the sum gives $\sum_{r,h}c_k(h,V_{\pi(r),h})=\sum_{r,h}c_k(h,V_{r,h})$ for every key, where both sums run over the corresponding valid cells. Under the null, selection based only on key-independent information leaves the selected release independent of all the key functions. Theorem~\ref{prop:size} therefore applies to the restricted sum. Keeping the original step indices ensures that the verifier applies the same key entry to each retained value before and after selection.
\end{proof}

Let $T_1,\ldots,T_m$ be fixed public transformations that preserve independence from the keys under the null. Applying the union bound to the $m$ tests at a common rank threshold $u$ gives
\begin{equation}
\Pr\!\left(\min_{1\le j\le m}\rho_j\le u\mid H_0\right)
\le\sum_{j=1}^m\Pr(\rho_j\le u\mid H_0)
\le\frac{mu}{K+1}.
\label{eq:scale-bound}
\end{equation}
The search over five scale factors sets $m=5$ and $u=8$, preserving the nominal level of $40/4096$ even when the tests are dependent. If the verifier tests additional hypotheses, it must reduce the threshold to retain the same false-positive guarantee.

\subsection{Carrier covariance and the effect of a release operation}
Let $\mathcal X$ be a finite candidate space and write $b_k(x)=2c_k(x)-1\in\{-1,1\}$. Assume $\E_k b_k(x)=0$ for every fixed candidate $x$. For any two candidates $x$ and $z$, define the kernel
\begin{equation}
\kappa(x,z)=\E_k[b_k(x)b_k(z)].
\end{equation}
The kernel measures the evidence two candidates share. Nearby values can fall in the same band and therefore have correlated colors. For a candidate distribution $\pi$ and a stochastic release map $Q(z\mid x)$, both independent of the key, define the tilted distribution, its normalizing constant, and the conditional probability of a green output by
\begin{equation}
\pi_{k,a}(x)=\frac{\pi(x)e^{ab_k(x)}}{Z_k(a)},\qquad
Z_k(a)=\sum_x\pi(x)e^{ab_k(x)},\qquad
r_k(x)=\sum_zQ(z\mid x)c_k(z).
\label{eq:carrier-local-law}
\end{equation}
The expected green excess after release is $\mu_Q(a)=\E_k\E_{\pi_{k,a}}r_k-1/2$. The map $Q$ can represent deterministic rounding, a fixed change of units, or independent noise, while operations chosen to suppress evidence across a marked ensemble require a separate model.

\begin{proof}[Proof of Theorem~\ref{prop:carrier}]
For fixed $k$, differentiating the finite sum yields
\begin{equation}
\frac{d}{da}\E_{\pi_{k,a}}r_k
=\operatorname{Cov}_{\pi_{k,a}}(r_k,b_k).
\label{eq:carrier-covariance}
\end{equation}
At $a=0$, let $X,X'$ be independent draws from $\pi$ and draw $Z\sim Q(\cdot\mid X)$. Expanding the covariance and using $c_k(z)=(1+b_k(z))/2$ and $\E_k b_k(x)=0$ for each fixed $x$ gives
\begin{align}
\E_k\E_\pi[r_k(X)b_k(X)]
&=\tfrac12\E\kappa(X,Z),\\
\E_k\big[\E_\pi r_k(X)\,\E_\pi b_k(X')\big]
&=\tfrac12\E\kappa(X',Z).
\end{align}
Subtraction proves Equation~\ref{eq:carrier-response}. Symmetry also gives $\mu_Q(0)=0$.

To bound the Taylor remainder, write $f_k(a)=\E_{\pi_{k,a}}r_k$. Differentiating again gives the mixed central moment
\begin{equation}
f_k''(a)=\E_{\pi_{k,a}}\!\left[(r_k-\E_{\pi_{k,a}}r_k)
(b_k-\E_{\pi_{k,a}}b_k)^2\right].
\end{equation}
Since $0\le r_k\le1$ and $b_k\in[-1,1]$, the absolute value of this moment is at most $\operatorname{Var}_{\pi_{k,a}}(b_k)\le1$. Integrating twice yields $|\mu_Q(a)-a\mu_Q'(0)|\le a^2/2$ for $a\ge0$.
\end{proof}

Write $R_Q=\E\kappa(X,Z)$ for the evidence a candidate retains after release, and $B_Q=\E\kappa(X',Z)$ for the overlap with an independent candidate. If $R_Q>B_Q$, the initial slope is positive and the remainder bound guarantees $\mu_Q(a)>0$ for $0<a<R_Q-B_Q$. For the band kernel, $R_Q\le1$ and $B_Q\ge0$, so this guarantee applies only to weak tilts ($a<1$). At the default strength $a=\lambda/T\approx7.1$, the remainder bound $a^2/2$ exceeds the entire range of $\mu_Q$. Theorems~\ref{prop:tilt} and~\ref{prop:units-capacity} characterize the role of accessible bands at larger strengths.

For the identity map, $R_Q=1$ and $B_Q=\E\kappa(X,X')$. If all accessible candidates share one color for every key, tilting cannot change the green fraction. A map that sends every candidate to a single fixed value erases all information carried by the choice of candidate, giving $R_Q=B_Q$ and an expected green fraction of exactly $1/2$ at every strength.

The geometry of the band kernel explains the trade-off between these two terms. For two values at the same step and a fixed phase, the expected product $b_k(h,V)b_k(h,V')$ is one if their shifted band indices agree and zero otherwise. Values at different steps have independent colors. For integers $V,V'$ with $d=|V-V'|<\Delta$, exactly $\Delta-d$ of the $\Delta$ possible phases place them in the same band, whereas no phase does so for $d\ge\Delta$. Averaging over phases proves Equation~\ref{eq:carrier-kernel} without assuming that marked values are uniformly distributed within a band. Small displacements favor high $R_Q$, while spreading the candidate mass across bands can reduce $B_Q$. A wider band can increase both terms, improving tolerance to numerical changes while limiting the sender's choice of colors.

\paragraph{Switching to independent key entries erases token evidence.}
Suppose the sender uses a random key table at a fixed set of addresses $\mathcal A$ and the verifier consults a fixed, disjoint set $\mathcal B$ after a transformation. Assume the owner's entries in $\mathcal B$ are independent of those in $\mathcal A$ and of all other randomness used to generate and transform the release. Conditional on the release, the unused entries in $\mathcal B$ then have the same distribution as the corresponding entries for each independent decoy. The rank argument yields an exchangeable score vector and a detection probability of at most $t/(K+1)$, even though the sender used the owner key.

Changes in token positions or contexts can bring an aligned detector close to this regime. Row deletion alone need not satisfy the disjointness condition, and some detectors can recover evidence at the original addresses. We therefore evaluate aligned and edit-distance detectors for EXP and ITS empirically. For \vb{}, a row permutation preserves every pair $(h,V)$, so invariance follows directly.

\begin{theorem}[A sufficient condition for retaining evidence at finite strength]
\label{prop:separated-retention}
Suppose the candidate distribution in Equation~\ref{eq:carrier-local-law} is supported on at least two values at a single original step $h$, with distinct values at least $2\Delta$ quanta apart. Let the key-independent release map preserve the step and satisfy $|Z-X|\le\varepsilon\Delta$ almost surely for some $0\le\varepsilon<1$. Under the random-phase band construction,
\begin{equation}
\mu_Q(a)\ge(1-\varepsilon)\mu_{\rm id}(a)>0\qquad(a>0).
\label{eq:separated-retention}
\end{equation}
Here $\mu_{\rm id}$ denotes the green excess under the identity map for the same untruncated local tilt. If the support contains $s$ values, then $\liminf_{a\to\infty}\mu_Q(a)\ge(1-\varepsilon)(1/2-2^{-s})$.
\end{theorem}
\begin{proof}
Let $v_i$ denote the candidates and $\pi_i$ their probabilities. Because the candidates occupy distinct bands at every phase, their colors $C_i$ are independent. Given $X=v_i$, we have $|Z-v_j|\ge2\Delta-\varepsilon\Delta>\Delta$ for $j\ne i$. The released value therefore either stays in the original band with color $C_i$ or falls in a band whose color is independent of every color used to select a candidate.
To quantify each candidate's contribution, define $A_i(a)=\E_C[\pi_{k,a}(v_i)(C_i-1/2)]$. Fix the colors of the other candidates and write $W=\sum_{j\ne i}\pi_j e^{a(2C_j-1)}>0$. Averaging first over $C_i$ gives
\begin{equation}
A_i(a)=\frac14\E_{C_{-i}}\left[
\frac{\pi_i e^a}{\pi_i e^a+W}
-\frac{\pi_i e^{-a}}{\pi_i e^{-a}+W}\right]>0.
\end{equation}
Each $A_i(a)$ is independent of the phase, and $\sum_iA_i(a)=\mu_{\rm id}(a)$. Averaging over phases and perturbations, the probability that $v_i$ and its released value share a band is $r_i=\E[\kappa(v_i,Z)\mid X=v_i]\ge1-\varepsilon$. A new band contributes zero expected excess, so $\mu_Q(a)=\sum_i r_iA_i(a)\ge(1-\varepsilon)\sum_iA_i(a)$. As $a\to\infty$, the tilt selects a green band whenever one is available. All $s$ bands are red with probability $2^{-s}$, which gives the claimed limiting bound.
\end{proof}

This result guarantees positive excess at every positive tilt strength without assuming uniform positions within bands. Its separation assumption can fail for closely spaced digit candidates, and the two-stage sender also applies nucleus truncation. We examine these effects separately below.

\subsection{Accessible bands, correlated colors, and the limit of units-only editing}
\begin{theorem}[Green probability under a tilt over accessible bands]
\label{prop:tilt}
Fix a phase and a candidate distribution $\pi$ independent of the band colors. Denote the probability mass in band $b$ by $p_b$, the number of occupied bands by $s_{\rm band}=|\{b:p_b>0\}|$, and the total green mass by $g=\sum_b p_b C_b$. Before nucleus truncation, a binary tilt of strength $a\ge0$ gives the green probability and derivative
\begin{equation}
P_a(g)=\frac{ge^{2a}}{1+g(e^{2a}-1)},\qquad
\frac{\partial P_a(g)}{\partial a}=2P_a(g)[1-P_a(g)].
\label{eq:tilt-law}
\end{equation}
Let $\mu(\pi,a)=\E_C P_a(g)-1/2$. If the occupied bands have independent fair colors, then
\begin{align}
0\le\mu(\pi,a)&\le\tfrac12\tanh a,\\
\mu(\pi,a)&=\frac a2\left(1-\sum_b p_b^2\right)+O(a^2),
\label{eq:weaktilt}\\
\lim_{a\to\infty}\mu(\pi,a)&=\tfrac12-2^{-s_{\rm band}}.
\label{eq:strongtilt}
\end{align}
For $a>0$, the excess is positive if and only if at least two bands have positive candidate mass.
\end{theorem}
\begin{proof}
Summing the tilted mass over green and red candidates gives $ge^a/[ge^a+(1-g)e^{-a}]$, which proves Equation~\ref{eq:tilt-law}. Setting $E=e^{2a}$ gives the change in probability and the curvature of $P_a$,
\begin{equation}
P_a(g)-g=\frac{g(1-g)(E-1)}{1+g(E-1)}\ge0,
\qquad
\frac{\partial^2P_a(g)}{\partial g^2}
=\frac{-2E(E-1)}{[1+g(E-1)]^3}\le0.
\end{equation}
The first inequality and $\E_Cg=1/2$ give the lower bound, while concavity and Jensen's inequality give the upper bound. For $a>0$, the gain is strictly positive when $0<g<1$, an event of positive probability exactly when at least two bands carry positive mass.
The expansion $P_a(g)=g+2ag(1-g)+O(a^2)$ holds uniformly for $g\in[0,1]$. Independence of the band colors gives $\E_Cg^2=1/4+(1/4)\sum_bp_b^2$, proving Equation~\ref{eq:weaktilt}. As $a\to\infty$, $P_a(g)\to\ind\{g>0\}$. The probability that all occupied bands are red is $2^{-s_{\rm band}}$, which proves Equation~\ref{eq:strongtilt}.
\end{proof}

When candidates have independent colors, the $p_b$ are the individual candidate probabilities, recovering the expression in terms of collision entropy. In \vb{}, neighboring units digits often yield values in the same band, so counting distinct digits can overstate capacity. If the phase is random and independent of $\pi$, the same results can be averaged over phases.

\begin{theorem}[Upper bound for a short editing interval at any strength]
\label{prop:units-capacity}
Fix a nonempty set of accessible integers $\mathcal A$ independent of the key, with span $L=\max\mathcal A-\min\mathcal A<\Delta$. Any randomized sender that selects a value from $\mathcal A$ has expected green excess at most $L/(4\Delta)$, even if it knows every band color. The expectation is over the uniform phase and independent fair colors. In particular, editing only the units digit with a fixed, key-independent prefix and $\Delta\ge10$ gives excess at most $9/(4\Delta)$.
\end{theorem}
\begin{proof}
Exactly $L$ of the $\Delta$ integer phases put the minimum and maximum candidates in different bands. The accessible set then intersects two bands and otherwise lies within one. With a single band, every selection has green probability $1/2$. With two bands, the sender can choose a green value only if at least one band is green, an event of probability $3/4$. Averaging the two cases over the random phase gives the following upper bound on the probability of selecting a green value,
\begin{equation}
\left(1-\frac L\Delta\right)\frac12+\frac L\Delta\frac34
=\frac12+\frac L{4\Delta}.
\end{equation}
With the higher digits fixed, the ten possible units digits span nine quanta. Restricting the model's support or applying nucleus truncation can only shrink the accessible set.
\end{proof}

At $\Delta=90$, the upper bound on excess is $0.025$ per value. Editing the tens digit as well expands the accessible range and can expose additional colors, although the model may assign little probability to some of these alternatives. In the units-only ablation on dev-64 at $\lambda=3$, identity detection was $0.297$ and joint survival was $0.047$. These rates are consistent with limited access to alternative colors, but they also depend on the number of scored values and their dependence. They therefore cannot be used to estimate the bound on green excess.

More generally, consider a complete interval of accessible integers with span $L=q_0\Delta+r_0$, where $0\le r_0<\Delta$. The interval intersects $q_0+1$ bands with probability $1-r_0/\Delta$ and $q_0+2$ otherwise. A sender that always selects a green value when one is available achieves the maximum expected excess
\begin{equation}
\mu_{\rm max}(L,\Delta)
=\frac12-2^{-(q_0+1)}\left(1-\frac{r_0}{2\Delta}\right).
\end{equation}
The formula follows by averaging the probability that all accessible bands are red. The full two-digit interval has span $L=99$ and intersects at least two bands for every phase when $\Delta\le90$. The gap between this upper bound and the expected excess achieved by the sender depends on the support of the model and the probabilities it assigns to accessible values.

\subsection{Completion weights and the VFF sampling distribution}
The weight $w_d\in[0,1]$ of a candidate tens digit is the fraction of its possible completions that are green. For a fixed digit distribution $\pi$ before nucleus truncation, define
\begin{equation}
Z(a)=\sum_d\pi_d e^{a(2w_d-1)},\qquad
\pi_d(a)=\frac{\pi_de^{a(2w_d-1)}}{Z(a)},\qquad
m(a)=\sum_d\pi_d(a)w_d.
\end{equation}
Differentiating with respect to $a$ relates the change in mean weight to the variance of the weights,
\begin{equation}
\frac{d\log Z}{da}=2m(a)-1,\qquad
m'(a)=2\operatorname{Var}_{\pi(a)}(w)\ge0,
\qquad
\frac{d}{da}D_{\rm KL}(\pi(a)\|\pi)
=4a\operatorname{Var}_{\pi(a)}(w).
\label{eq:softtilt}
\end{equation}
The last identity follows from $D_{\rm KL}(\pi(a)\|\pi)=a(2m(a)-1)-\log Z(a)$. Equal weights leave the normalized digit distribution unchanged, so the sender skips the update. Because a fractional weight measures the share of an interval that is green, substituting $\sum_d\pi_dw_d$ for $g$ in the binary formula generally fails to recover the tilted mean $m(a)$.

When the weights differ, the sender masks disallowed tokens, adds the digit bias, applies temperature scaling and nucleus truncation over the allowed vocabulary, and sums the remaining digit probabilities. Let $\pi(a)$ denote the distribution conditional on a digit before truncation, $A(a)$ the set of surviving digits, and $m_{\rm digit}(a)$ their total probability in the full vocabulary after truncation. If $m_{\rm digit}(a)>10^{-9}$, the sender samples from $\widehat\pi(a)=\pi(a)(\cdot\mid A(a))$, which satisfies
\begin{equation}
\operatorname{TV}(\widehat\pi(a),\pi(a))=1-\pi(a)(A(a)),\qquad
\big|\E_{\widehat\pi(a)}w-\E_{\pi(a)}w\big|
\le1-\pi(a)(A(a)).
\label{eq:nucleus-error}
\end{equation}
The absolute differences on $A(a)$ and its complement each sum to the discarded digit probability, so half their combined sum gives the equality. The expectation bound follows from $0\le w\le1$. If all weights are equal or $m_{\rm digit}(a)\le10^{-9}$, the sender copies the control digit $d^0$. For either fallback, $\widehat\pi(a)=\delta_{d^0}$ and its total variation distance from the pre-truncation digit distribution, when defined, is $1-\pi(a)(d^0)$. Equation~\ref{eq:nucleus-error} thus applies only when the sender samples a digit.

The conditional distribution satisfies the variance identity in Equation~\ref{eq:softtilt} as long as the surviving digits stay fixed, but the mean can jump when the set changes. Consider a synthetic example with digit probabilities $(0.4501,0.45,0.0549,0.045)$, weights $(0,0.8,0.2,1)$, and nucleus probability $0.9$. Only the first two digits survive at $a=0$, whereas the third digit also survives at $a=0.01$. As a result, the mean weight after truncation falls from approximately $0.4000$ to $0.3915$, even as the mean before truncation rises.

A top-$p$ threshold of $0.9$ can discard more than $0.1$ of the \emph{conditional digit} probability. If digits account for a fraction $\beta$ of the full probability mass, discarding mass $\varepsilon$ from the full vocabulary can remove up to $\min(1,\varepsilon/\beta)$ of the digit probability. The sender copies the control digit if too little digit mass survives. Conversely, even a single surviving digit in the unmarked nucleus can leave room for steering. With base probabilities $(0.999,0.001)$, a sufficiently strong tilt toward the second digit can bring it into the recomputed nucleus, whereas reweighting a point mass cannot introduce any alternative.

Combining the two stages of VFF for a fixed control row with copied prefix $P$ and conditioning context $Z$ gives the expected color of the published value,
\begin{equation}
\sum_{d_1}\widehat\pi_{k,1}(d_1\mid Z)
\sum_{d_0}\widehat\pi_{k,0}(d_0\mid Z,d_1)
c_k(h,P+10d_1+d_0).
\label{eq:two-stage-colour}
\end{equation}
In Equation~\ref{eq:two-stage-colour}, each $\widehat\pi$ denotes either the distribution over surviving digits or the point mass at the control digit when a fallback applies. Since the sender recomputes the units distribution given the published tens digit, both the prefix and the resulting distribution can depend on the owner's band colors. Applying Theorem~\ref{prop:tilt} twice would violate its assumption that the candidate distribution is independent of the colors, so that argument cannot establish detection power for VFF. Equation~\ref{eq:two-stage-colour} distinguishes the fraction of green completions, the model's conditional probability of a completion, and the color the verifier scores. Algorithms~\ref{alg:vff} and~\ref{alg:vff-cache} describe the sampling procedure.

\subsection{Evidence retention under numerical perturbations}
Equation~\ref{eq:carrier-kernel} averages over random keys for two fixed values, whereas a value selected by the sender already depends on the key. To model retention at finite steering strength, assume that the marked value is uniform within its band and that the displacement $e$ is independent of its position there. Further assume that the conditional green excess $\mu$ is constant across positions and displacements, and that crossing a boundary yields a destination band with an independent fair color. The expected excess after perturbation is then $\mu r$, where
\begin{equation}
r=\E\left[\left(1-\frac{|e|}{\Delta}\right)_+\right].
\label{eq:retention}
\end{equation}
For a fixed displacement $e$, the fraction of source positions that remain in their original band is $(1-|e|/\Delta)_+$. Those positions retain their conditional excess, while values that cross a boundary contribute zero expected excess. Averaging over $e$ gives Equation~\ref{eq:retention}.
For idealized rounding with a grid spacing of $g$ and uniform error on $[-g/2,g/2]$, integrating gives
\begin{equation}
r_{\rm round}(g)=\frac2g\int_0^{\min(g/2,\Delta)}\left(1-\frac u\Delta\right)du
=\begin{cases}
1-\dfrac g{4\Delta},&g\le2\Delta,\\[3pt]
\dfrac\Delta g,&g\ge2\Delta.
\end{cases}
\end{equation}
For independent Gaussian error with standard deviation $\tau$,
\begin{align}
r_{\rm Gauss}(\tau)
&=\frac2{\sqrt{2\pi}\tau}\int_0^\Delta\left(1-\frac u\Delta\right)e^{-u^2/(2\tau^2)}du\\
&=2\Phi(\Delta/\tau)-1
-\frac\tau\Delta\sqrt{\frac2\pi}\left[1-e^{-\Delta^2/(2\tau^2)}\right],
\end{align}
where $\Phi$ is the standard normal distribution function. We express both displacement and band width in serializer quanta. Deterministic rounding of structured data can yield nonuniform errors.

We assessed this approximation on the $983$ main-set units with identity excess of at least $0.05$. For rounding at $0.25\sigma$ and $0.5\sigma$, predicted mean retention was $0.832$ and $0.679$, compared with observed excess ratios of $0.706$ and $0.490$. For Gaussian noise at $0.05\sigma$ and $0.1\sigma$, the predictions were $0.892$ and $0.791$, compared with $0.804$ and $0.648$. The Pearson correlations across units were $0.72$, $0.69$, $0.78$, and $0.76$, respectively.

The model correctly orders the four perturbations by mean retention but overestimates retention in every case. Fractional weights for the tens digit may concentrate marked values on the green side of a band boundary, where a small displacement would change bands more often than the uniform model predicts. Conditional excess may also vary with position, and destination colors may depend on the selection process. The overlap with independent candidates in Equation~\ref{eq:carrier-response} illustrates a further effect that the probability of staying in a band alone misses. Equation~\ref{eq:retention} therefore gives neither a universal upper bound on retention nor a calibrated estimate of detection power.

\subsection{Repeated bands and effective evidence}
Two rows can have dependent scores even under a fresh decoy key because values in the same band at a given step share a color. For a fixed release with $M>0$ scored cells $x_i=(h_i,V_i)$, define
\begin{equation}
D(X)=\sum_{i,j=1}^{M}\kappa(x_i,x_j),\qquad
M_{\rm eff}(X)=\frac{M^2}{D(X)}.
\label{eq:effective-evidence}
\end{equation}

\begin{theorem}[Exact decoy variance and a finite-sample bound on missed detections]
\label{prop:effective-evidence}
For a fixed release $X$ and a fresh independent decoy key $k$, the score has conditional moments
\begin{equation}
\E(S_k\mid X)=M/2,\qquad
\operatorname{Var}(S_k\mid X)=D(X)/4.
\label{eq:decoy-variance}
\end{equation}
For a phase vector $\varphi$, let $n_{h,b}(\varphi_h)$ count the released values in band $b$ at step $h$. Define
\begin{equation}
Q_*(X)=\sum_h\max_{0\le\varphi_h<\Delta}\sum_b n_{h,b}(\varphi_h)^2.
\end{equation}
Condition on the release and the owner score $S_0=M/2+u$ with $u>0$. If the $K$ decoys are mutually independent and independent of both quantities, then
\begin{equation}
\Pr(\rho>t\mid X,S_0)
\le\min\left\{1,\frac Kt\exp\!\left(-\frac{2u^2}{Q_*(X)}\right)\right\}.
\label{eq:decoy-tail}
\end{equation}
\end{theorem}
\begin{proof}
Conditional on the phases, the score $S_k=\sum_{h,b}n_{h,b}C_k(h,b)$ is a weighted sum of independent fair bits. Its conditional mean is $M/2$ and its conditional variance is $\frac14\sum_{h,b}n_{h,b}^2$. The mean is constant across phases, so averaging the conditional variance gives the total variance. In the sum of squared counts, each pair $(i,j)$ contributes its probability of sharing a band, $\kappa(x_i,x_j)$. Summing these probabilities over all pairs gives $D(X)$ and establishes Equation~\ref{eq:decoy-variance}.

Given the phases, the moment-generating function of $S_k-M/2$ is $\prod_{h,b}\cosh(\theta n_{h,b}/2)$. Using $\cosh v\le e^{v^2/2}$ bounds this product by $\exp(\theta^2\sum_{h,b}n_{h,b}^2/8)$. Applying the exponential Markov inequality to the upper tail and minimizing the resulting bound over all $\theta>0$ gives
\begin{equation}
\Pr(S_k-M/2\ge u\mid X,\varphi)
\le\exp\!\left(-\frac{2u^2}{\sum_{h,b}n_{h,b}^2}\right)
\le\exp\!\left(-\frac{2u^2}{Q_*(X)}\right).
\end{equation}
The last bound holds for every phase vector and hence also after averaging over phases. For $J=\sum_{k=1}^K\ind\{S_k\ge S_0\}$, the event $\rho>t$ is equivalent to $J\ge t$. Since the conditional expectation of $J$ is at most $K\exp(-2u^2/Q_*)$, applying Markov's inequality to $J$ gives Equation~\ref{eq:decoy-tail}.
\end{proof}

The exact variance depends on the average over phases, $D(X)$. The uniform tail bound uses the maximum, $Q_*(X)$, and substituting the average is generally unjustified. Equation~\ref{eq:decoy-tail} bounds the chance of missing a watermark once the release and owner score are known. Predicting power before generation would also require the distribution of $S_0$ under the two-stage sender with nucleus truncation, for which we lack a closed form. The factor $K/t$ from Markov's inequality can make the bound loose. With independent decoys, the tail probability for a single key, $p_X=\Pr(S_k\ge S_0\mid X,S_0)$, gives the exact conditional detection probability
\begin{equation}
\Pr(\rho\le t\mid X,S_0)
=\sum_{j=0}^{t-1}\binom Kj p_X^j(1-p_X)^{K-j}.
\end{equation}
The definition of $p_X$ accounts for ties, and the identity holds regardless of how the sender generated the marked release.
Equation~\ref{eq:effective-evidence} explains how duplication and subsampling affect evidence. Repeating every row $c$ times multiplies every score by $c$ and preserves all ranks. It also leaves $M_{\rm eff}$ unchanged, because $M$ grows by a factor of $c$ and $D$ by a factor of $c^2$. Now suppose each row is retained independently with probability $f$. A pair of cells from distinct rows survives with probability $f^2$, and each diagonal pair survives with probability $f$. Pairs in the same row at different steps have zero kernel. Thus, for the retained release $X'$ with $M'$ scored cells,
\begin{equation}
\E[M']=fM,\qquad
\E[D(X')]=f^2D(X)+f(1-f)M.
\label{eq:thinning-evidence}
\end{equation}
Under the independent-cell approximation, $D=M$, yielding the familiar factor of $\sqrt f$ for the mean standardized margin. Shared bands change this relationship. Equation~\ref{eq:thinning-evidence} determines the expected value of $D(X')$ but gives neither the expectation of a ratio nor a universal power curve. The verifier can compute the exact variance from the released values and public $\Delta$ without rerunning the forecasting model.

\subsection{Forecast distortion and feedback under VFF}
\begin{theorem}[Horizon-independent bounds on VFF displacement and CRPS]
\label{prop:vff-stability}
Suppose VFF changes only digit positions with place values in $\mathcal P$ and copies the higher digits. Let $L_{\mathcal P}=9\sum_{p\in\mathcal P}p$. At every forecast step, the displacement of each published value in integer and original units satisfies
\begin{equation}
|V^{\rm pub}_{r,h}-V^0_{r,h}|\le L_{\mathcal P},\qquad
|x^{\rm pub}_{r,h}-x^0_{r,h}|\le sqL_{\mathcal P}.
\label{eq:vff-displacement}
\end{equation}
Equation~\ref{eq:vff-crps-main} holds for any two finite ensembles of equal size with $B\ge2$ paired rows and any finite target sequence. For the default $\mathcal P=\{10,1\}$, we have $L_{\mathcal P}=99$. The resulting absolute change in mean fair CRPS is at most $198sq$, regardless of the horizon.
\end{theorem}
\begin{proof}
Each digit can change by at most nine, so the triangle inequality bounds the integer displacement by $9\sum_{p\in\mathcal P}p$. The sender adds $q(V^{\rm pub}-V^0)$ to the scaled value, and applying the inverse affine map multiplies this displacement by $s$.
At a single forecast step, the fair score is
\begin{equation}
\operatorname{CRPS}_{\rm f}(x,y)
=\frac1B\sum_{r=1}^B|x_r-y|
-\frac1{B(B-1)}\sum_{r<r'}|x_r-x_{r'}|.
\end{equation}
Let $\delta_r=x'_r-x_r$. The reverse triangle inequality bounds the absolute change in the first term by $B^{-1}\sum_r|\delta_r|$. Each pairwise distance changes by at most $|\delta_r|+|\delta_{r'}|$, and each row appears in $B-1$ pairs. The same bound therefore applies to the second term. Adding the two bounds and averaging over $H$ steps proves Equation~\ref{eq:vff-crps-main}. The bound holds for dependent rows and arbitrary targets $y$.
\end{proof}

To apply the bound, restrict any larger control pool to the rows paired with the published ensemble and use the same finite-value mask for both scores. The bound controls absolute changes in CRPS, while relative changes also depend on the baseline score. Displacement can exceed the band width $\Delta$. For example, at $\Delta=10$, changing the last two digits from $00$ to $99$ moves the value by $99$ quanta. The observed effect on forecast quality depends on the model's conditional probabilities and the values the sender selects.

\paragraph{VFF prevents edits from accumulating through feedback.}
Consider a scalar recurrence $x_h^0=F_h(x_{h-1}^0,\xi_h)$ and a coupled release $x_h^c=F_h(x_{h-1}^c,\xi_h)+e_h$ driven by the same innovations $\xi_h$. Suppose $F_h$ is $L_h$-Lipschitz in its state and $|e_h|\le\varepsilon_h$. If the trajectories start at the same value, then
\begin{equation}
|x_h^c-x_h^0|
\le\sum_{j=1}^{h}\varepsilon_j\prod_{\ell=j+1}^{h}L_\ell.
\label{eq:feedback-propagation}
\end{equation}
To see this, set $D_h=|x_h^c-x_h^0|$ and iterate $D_h\le L_hD_{h-1}+\varepsilon_h$. For constant $L$ and $\varepsilon$, the bound becomes $\varepsilon\sum_{j=0}^{h-1}L^j$. A linear recurrence $F_h(x,\xi)=Lx+\xi$ with edits $e_h=\varepsilon$ attains the bound, so accumulation is possible even in this simple class. With VFF, the published value $x_h^{\rm pub}=x_h^0+e_h$ satisfies $|x_h^{\rm pub}-x_h^0|\le\varepsilon_h$ directly.
This example illustrates the effect of feedback without fitting Lipschitz constants to a language model. In the paired development experiment, the observed mean relative CRPS changes were $+1.68\%$ for coupled feedback and $+0.37\%$ for VFF. The bound neither predicts those percentages nor implies that coupling always reduces forecast quality.

\subsection{Worked digit-steering example}
\label{app:worked-example}
Consider the unmarked integer $1234$ with band width $\Delta=10$, and suppose the owner key assigns green to $[1223,1233)$ and red to both adjacent bands. With the leading digits $12$ fixed, a tens digit of $2$ allows seven green completions among $1220$--$1229$, while a tens digit of $3$ allows three among $1230$--$1239$. The corresponding weights of $0.7$ and $0.3$ increase the logit difference in favor of $2$ by $0.8\lambda$ under Equation~\ref{eq:tilt}. If the sender draws $2$, it recomputes the units distribution given the prefix $122$, for which digits $3$ through $9$ are green. Drawing $7$ yields the published value $1227$, while the model continues to use $1234$ when forecasting later steps.

\subsection{Batched implementation of VFF}
Algorithm~\ref{alg:vff-cache} computes the conditional distributions in Equation~\ref{eq:two-stage-colour} while preserving the control history. To predict the units digit, the model processes the published tens token and any separators between the two digits, using their original position identifiers. The attention mask exposes the cache entries preceding the original tens token and the newly appended local tokens while hiding the original tens token and all subsequent control tokens. After the forward pass, the sender discards the appended entries so that the next forecast step sees the unmarked history.

\begin{algorithm}[htbp]
\caption{Batched VFF cache updates for the tens and units digits}
\label{alg:vff-cache}
\small
\begin{algorithmic}[1]
\Require Control rows $X^0$, integers $V^0$, token and digit positions, model, $n\ge2$, $\Delta$, owner prefix sums $G_h$, strength $\lambda$
\State Set $V^{\rm pub}\gets V^0$ and identify valid cells of declared width $n$.
\For{each batch of control rows}
  \State Teacher-force the control sequences and retain the logits and cache of length $L$.
  \For{each valid cell $(r,h)$ in the batch}
    \State Read the tens position $p_{r,h}$ and compute $P=100\lfloor V^0_{r,h}/100\rfloor$.
    \State Read the logits $\ell$ for this position from the teacher-forced output.
    \State Draw $d_1$ using \Call{Steer}{$\ell,h,P,10,d^0_1$} and store $(P,d_1)$ for cell $(r,h)$.
  \EndFor
  \For{each forecast step $h$}
    \State For each active row, append the published tens token and any intervening separators.
    \State Use the original positions. Hide cached control tokens from the tens digit onward.
    \State Run a batched forward pass and read the units logits from each final local token.
    \For{each active row $r$}
      \State Retrieve $(P,d_1)$ for $(r,h)$ and the corresponding units logits $\ell$.
      \State Draw $d_0$ using \Call{Steer}{$\ell,h,P+10d_1,1,d^0_0$}.
      \State Set $V^{\rm pub}_{r,h}=P+10d_1+d_0$.
    \EndFor
    \State Restore the cache to length $L$.
  \EndFor
\EndFor
\State Publish $A^{-1}(A(X^0)+q(V^{\rm pub}-V^0))$, leaving skipped cells unchanged.
\Function{Steer}{$\ell,h,P,p,d^0$}
  \State Set $w_d=[G_h(P+(d+1)p)-G_h(P+dp)]/p$ for $d=0,\ldots,9$.
  \State Return $d^0$ if all $w_d$ are equal. Otherwise add $\lambda(2w_d-1)$ to each digit logit $\ell_d$.
  \State Mask disallowed tokens and apply temperature $0.7$ and nucleus probability $0.9$.
  \State Return $d^0$ if the digit mass is at most $10^{-9}$. Otherwise normalize over digits and sample.
\EndFunction
\end{algorithmic}
\end{algorithm}

For a declared width of one digit or a units-only ablation, the sender uses the teacher-forced distribution for the single editable digit and skips the local forward pass. To check that the masked cache yields the same conditional distribution as a direct forward pass, we compare selected digit logits from the two computations using the same edited prefix. The prefix itself can still depend on the key. The KL diagnostic and the ablation with a KL budget both use the digit distribution before nucleus truncation, as in Equation~\ref{eq:softtilt}.

The measurements agree with several predictions of the analysis. The detection rate was $0.996$ for the original, sorted, and shuffled releases, as expected from exact row invariance. The units-only ablation illustrates the limited choice of colors within a short editing interval. On the main set, identity detection rates of $0.944$, $0.986$, $0.996$, $0.999$, $0.999$, and $0.999$ for $\lambda=3,\ldots,8$ are consistent with saturation, although changes in the nucleus prevent the fixed-distribution formula from predicting the full sender's behavior exactly.
The negative log-likelihood (NLL) of the control digits is also an imperfect measure of capacity. Mean identity excess was $0.389$ below $0.1$ nats and $0.309$ at or above $1.5$ nats, with a Spearman correlation of $-0.19$ between NLL and excess. The occupancy calculation predicts that duplicating all rows leaves ranks unchanged and that the score variance for a fresh key equals $D/4$.

\section{Generation-time baselines}
\label{app:baselines}
All baselines use the same numerical forecast format, perturbation amplitudes derived from the control ensemble, and nine release operations. KGW \citep{kirchenbauer2023watermark} uses a green fraction of $\gamma=0.5$ and a bias of $\delta=2$. EXP and ITS \citep{kuditipudi2023robust} sample from the numerical alphabet and score the resulting tokens at aligned key coordinates. We use the corresponding numerical adaptations and scoring rules for SynthID-Text \citep{dathathri2024synthid}, Permute-and-Flip \citep{zhao2024pf}, DiPmark \citep{wu2024dipmark}, and Unigram \citep{zhao2023unigram}.

For each method, we take the lowest owner rank across its prespecified detector settings without an additional correction for multiple testing. These settings vary the key coordinates for KGW, EXP, and ITS, the $n$-gram length for SynthID-Text, the green fraction for DiPmark, and the scoring statistic for PF. Unigram uses a single setting. For each token baseline, we include units with at least one valid detector evaluation. For these units, any missing result counts as a failed detection, and joint survival requires all nine tests to pass. Of the 984 main-set units, 981--983 have valid identity evaluations for each of KGW, ITS, and PF. We use the available identity evaluations for Wilson intervals and matched units for paired comparisons. On finance/M4, DiPmark and \vb{} cover all 199 units. PF covers 195 because its generator rejects four units that fail an internal check on nucleus probability mass (assertion P-L4).
\begin{table}[htbp]
\centering
\caption{Identity detection and joint survival for token baselines on the confirmation sets. Each pair gives the two rates in that order. EXP and ITS use aligned detectors. Blank cells indicate unreported comparisons. PF covers 195 of 199 finance/M4 units.}
\label{tab:extra-token}
\small
\setlength{\tabcolsep}{4pt}
\begin{tabular}{lrrrr}
\toprule
Method & Finance/M4 & ETT & LSF4 & Monash/Darts\\
\midrule
KGW & 0.744 / 0.010 & 0.631 / 0.000 & 0.940 / 0.000 & 0.856 / 0.010\\
EXP & 0.869 / 0.005 & 0.857 / 0.000 & 0.988 / 0.000 & 0.904 / 0.010\\
ITS & 0.759 / 0.005 & 0.631 / 0.000 & 0.905 / 0.000 & 0.856 / 0.000\\
SynthID-Text & 0.834 / 0.000 &  &  & \\
PF ($n=195$) & 0.841 / 0.010 &  &  & \\
DiPmark & 0.809 / 0.000 &  &  & \\
Unigram & 0.744 / 0.030 &  &  & \\
\bottomrule
\end{tabular}
\end{table}

\section{Transfer across 26 generator checkpoints}
\label{app:models}
\subsection{Model versions and sources}
\label{app:model-sources}
Table~\ref{tab:model-sources} identifies the releases behind the abbreviated checkpoint names in Table~\ref{tab:models-main}. Qwen3-4B denotes Instruct-2507. The 1B and 3B Llama checkpoints belong to Llama 3.2, while the 8B checkpoint belongs to Llama 3.1. The Mistral family includes three distinct releases.

\begin{table}[htbp]
\centering\small
\setlength{\tabcolsep}{4pt}
\caption{Technical reports and release documentation for the 26 checkpoints in the transfer study.}
\label{tab:model-sources}
\begin{tabular}{@{}>{\raggedright\arraybackslash}p{.27\linewidth}>{\raggedright\arraybackslash}p{.32\linewidth}>{\raggedright\arraybackslash}p{.35\linewidth}@{}}
\toprule
Release & Sizes or variant & Reference\\
\midrule
Qwen2.5-Instruct & 0.5B, 1.5B, 3B, 7B, 14B, 32B & \citet{yang2024qwen25}\\
Qwen3 & 0.6B, 1.7B, 8B, 14B, 32B & \citet{yang2025qwen3}\\
Qwen3-Instruct-2507 & 4B & \citet{qwen2025instruct2507}\\
Qwen3.5 & 2B, 4B, 9B, 27B & \citet{qwen2026qwen35}\\
Gemma 3 IT & 1B, 4B, 12B, 27B & \citet{team2025gemma3}\\
Llama 3.2 Instruct & 1B, 3B & \citet{meta2024llama32}\\
Llama 3.1 Instruct & 8B & \citet{grattafiori2024llama3}\\
Mistral 7B & v0.1 base & \citet{jiang2023mistral}\\
Ministral 8B & Instruct-2410 & \citet{mistral2024ministral}\\
Mistral Small 24B & Instruct-2501 & \citet{mistral2025small3}\\
\bottomrule
\end{tabular}
\end{table}

We used gpt-oss-20b \citep{openai2025gptoss} only to test compatibility with the numerical format and excluded it from the 26-checkpoint transfer study. We follow the authors' recommended citation for Qwen3.5. The Qwen3-2507 and Mistral model cards specify the versions we used.

\begin{figure}[t]
\centering\includegraphics[width=\linewidth]{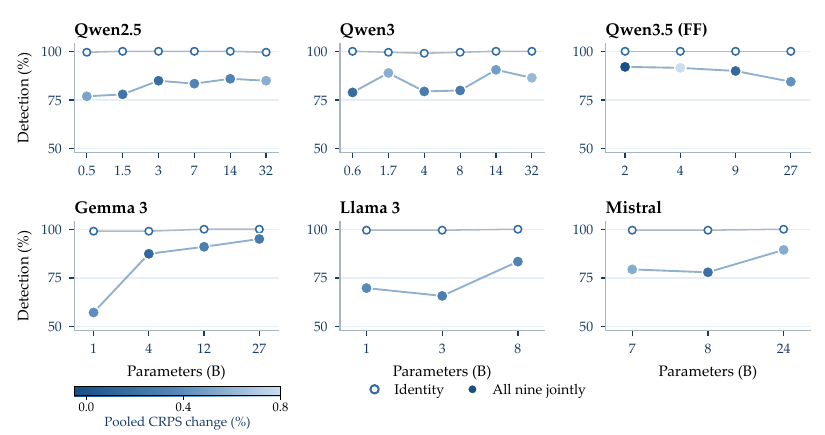}
\caption{\textbf{Transfer across 26 checkpoints.} Each panel shows identity detection and joint survival for one model family on the 199 finance/M4 units. Colors indicate the change in pooled CRPS. Lines connect checkpoints within each family. Qwen3.5 uses independently sampled in-loop FF and the other 22 checkpoints use VFF. All models share the band-width rule, steering strength, and verifier.}
\label{fig:models}
\end{figure}
\begin{table}[t]
\centering
\caption{\textbf{\vb{} on 199 finance/M4 units per checkpoint.} $I_4$ gives identity detection at $\rho\le4$. Joint requires $\rho\le40$ under all nine operations. Detection rates and changes in pooled CRPS are in percent. Brackets give 95\% cluster-bootstrap intervals. Higher detection and lower CRPS are preferable. The four Qwen3.5 checkpoints use in-loop FF (Section~\ref{sec:generalization}). Independent sampling adds variance to their CRPS estimates and precludes the row-paired bound in Proposition~\ref{prop:vff-distortion}. Table~\ref{tab:model-sources} identifies each release.}
\label{tab:models-main}
\fontsize{8.4}{10.5}\selectfont
\setlength{\tabcolsep}{2.3pt}
\resizebox{\linewidth}{!}{%
\begin{tabular}{@{}lrrr@{\hspace{10pt}}lrrr@{}}
\toprule
Checkpoint & $I_4\uparrow$ & Joint$\uparrow$ & CRPS$\downarrow$ [95\% CI] & Checkpoint & $I_4\uparrow$ & Joint$\uparrow$ & CRPS$\downarrow$ [95\% CI]\\
\midrule
Qwen2.5-0.5B & 99.0 & 76.9 & +0.51 [+0.10, +0.92] & Qwen3-0.6B & 97.0 & 78.9 & +0.17 [-0.28, +0.58]\\
Qwen2.5-1.5B & 100.0 & 77.9 & +0.23 [+0.00, +0.51] & Qwen3-1.7B & 98.5 & 88.9 & +0.56 [+0.28, +0.88]\\
Qwen2.5-3B & 100.0 & 84.9 & +0.18 [-0.07, +0.48] & Qwen3-4B & 99.0 & 79.4 & +0.29 [+0.08, +0.50]\\
Qwen2.5-7B & 99.5 & 83.4 & +0.34 [+0.14, +0.57] & Qwen3-8B & 98.0 & 79.9 & +0.27 [+0.08, +0.51]\\
Qwen2.5-14B & 100.0 & 85.9 & +0.33 [+0.12, +0.58] & Qwen3-14B & 98.5 & 90.5 & +0.48 [+0.26, +0.74]\\
Qwen2.5-32B & 99.5 & 84.9 & +0.56 [+0.36, +0.81] & Qwen3-32B & 100.0 & 86.4 & +0.61 [+0.37, +0.83]\\
Gemma-3-1B & 97.0 & 57.3 & +0.40 [-0.13, +0.89] & Qwen3.5-2B & 100.0 & 92.0 & -0.05 [-0.69, +0.61]\\
Gemma-3-4B & 99.0 & 87.4 & +0.14 [-0.06, +0.33] & Qwen3.5-4B & 100.0 & 91.5 & +0.80 [+0.28, +1.32]\\
Gemma-3-12B & 100.0 & 91.0 & +0.30 [+0.04, +0.60] & Qwen3.5-9B & 100.0 & 89.9 & +0.14 [-1.10, +1.27]\\
Gemma-3-27B & 100.0 & 95.0 & +0.27 [-0.01, +0.55] & Qwen3.5-27B & 100.0 & 84.4 & +0.42 [-0.89, +1.50]\\
Llama-3.2-1B & 99.5 & 69.8 & +0.38 [+0.08, +0.72] & Mistral-7B-v0.1 & 99.5 & 79.4 & +0.55 [+0.22, +0.93]\\
Llama-3.2-3B & 96.5 & 65.8 & +0.30 [-0.07, +0.68] & Ministral-8B & 98.5 & 77.9 & +0.20 [-0.30, +0.67]\\
Llama-3.1-8B & 100.0 & 83.4 & +0.33 [+0.04, +0.71] & Mistral-Small-24B & 100.0 & 89.4 & +0.55 [+0.27, +0.86]\\
\bottomrule
\end{tabular}}
\end{table}

We evaluated all 26 compatible checkpoints on the same 199 finance/M4 units, using 128 trajectories per unit and $\lambda=5$. Each model generates its own control ensemble. We apply the same band-width rule, verifier, and procedure for setting perturbation amplitudes throughout. Tables~\ref{tab:models-detection} and~\ref{tab:models-main} report detection rates and changes in forecast quality, respectively. Table~\ref{tab:cross-model-sets} gives results for three checkpoints on the main set.

Twenty-two checkpoints support VFF. The four Qwen3.5 checkpoints use in-loop feedback-free (FF) generation because their hybrid caches do not support the masked update that VFF requires. As in the digit-level FF ablation (Figure~\ref{fig:sender-conditioning}a), the model computes logits from unmarked prefixes. A separate autoregressive pass samples the unmarked trajectory used for conditioning and the digit substitutions for publication. The published trajectories are therefore sampled independently of the reference control rows. In-loop FF costs the equivalent of 0.75--1.0 additional generations, compared with 0.22--0.23 for VFF (Appendix~\ref{app:efficiency}). Independent sampling also puts the Qwen3.5 comparison outside the row-paired bound in Proposition~\ref{prop:vff-distortion}. The wider intervals in Table~\ref{tab:models-main} reflect the additional Monte Carlo variability.

Qwen2.5 and Mistral-7B base used Transformers 4.46.3 and PyTorch 2.5.1. Gemma 3, Qwen3, Llama 3, and the other Mistral models used Transformers 5.16.1. Qwen3.5 used PyTorch 2.6.

\begin{table}[htbp]
\centering
\caption{Detection on the 199 finance/M4 units for each checkpoint. $I_{40}$ and $I_4$ give identity detection at the two rank thresholds. $Q_{.5}$ denotes rounding at $0.5\sigma$. Joint is the fraction of units with detections under all nine operations (Table~\ref{tab:main}). FF denotes independently sampled in-loop generation without feedback.}
\label{tab:models-detection}
\small
\setlength{\tabcolsep}{4pt}
\begin{tabular}{llrrrr}
\toprule
Checkpoint & Sender & $I_{40}$ & $I_4$ & $Q_{.5}$ & Joint\\
\midrule
Qwen2.5-0.5B-Instruct & VFF & 0.995 & 0.990 & 0.774 & 0.769\\
Qwen2.5-1.5B-Instruct & VFF & 1.000 & 1.000 & 0.779 & 0.779\\
Qwen2.5-3B-Instruct & VFF & 1.000 & 1.000 & 0.849 & 0.849\\
Qwen2.5-7B-Instruct & VFF & 1.000 & 0.995 & 0.834 & 0.834\\
Qwen2.5-14B-Instruct & VFF & 1.000 & 1.000 & 0.859 & 0.859\\
Qwen2.5-32B-Instruct & VFF & 0.995 & 0.995 & 0.849 & 0.849\\
Qwen3-0.6B & VFF & 1.000 & 0.970 & 0.789 & 0.789\\
Qwen3-1.7B & VFF & 0.995 & 0.985 & 0.910 & 0.889\\
Qwen3-4B-Instruct-2507 & VFF & 0.990 & 0.990 & 0.804 & 0.794\\
Qwen3-8B & VFF & 0.995 & 0.980 & 0.799 & 0.799\\
Qwen3-14B & VFF & 1.000 & 0.985 & 0.905 & 0.905\\
Qwen3-32B & VFF & 1.000 & 1.000 & 0.864 & 0.864\\
Qwen3.5-2B & FF & 1.000 & 1.000 & 0.920 & 0.920\\
Qwen3.5-4B & FF & 1.000 & 1.000 & 0.915 & 0.915\\
Qwen3.5-9B & FF & 1.000 & 1.000 & 0.899 & 0.899\\
Qwen3.5-27B & FF & 1.000 & 1.000 & 0.844 & 0.844\\
gemma-3-1b-it & VFF & 0.990 & 0.970 & 0.573 & 0.573\\
gemma-3-4b-it & VFF & 0.990 & 0.990 & 0.874 & 0.874\\
gemma-3-12b-it & VFF & 1.000 & 1.000 & 0.910 & 0.910\\
gemma-3-27b-it & VFF & 1.000 & 1.000 & 0.950 & 0.950\\
Llama-3.2-1B-Instruct & VFF & 0.995 & 0.995 & 0.709 & 0.698\\
Llama-3.2-3B-Instruct & VFF & 0.995 & 0.965 & 0.663 & 0.658\\
Llama-3.1-8B-Instruct & VFF & 1.000 & 1.000 & 0.834 & 0.834\\
Mistral-7B-v0.1 & VFF & 0.995 & 0.995 & 0.804 & 0.794\\
Ministral-8B-Instruct-2410 & VFF & 0.995 & 0.985 & 0.779 & 0.779\\
Mistral-Small-24B-Instruct-2501 & VFF & 1.000 & 1.000 & 0.894 & 0.894\\
\bottomrule
\end{tabular}
\end{table}

Identity detection ranges from 0.990 to 1.000 across checkpoints, but joint survival varies from 0.573 to 0.950. Within several families, larger models do not consistently achieve higher joint survival. For Gemma-3-12B, Gemma-3-27B, and Qwen3-14B, survival is high and even the 90th percentile of the band width falls below the 90-quantum cap (Table~\ref{tab:models-geometry-restored}). The checkpoints differ in the distributions they sample as well as in parameter count.

\begin{table}[htbp]
\centering
\caption{Three generators on the 984-unit main set. Each uses VFF and 64 trajectories per unit. Detection rates and relative changes in pooled CRPS are in percent.}
\label{tab:cross-model-sets}
\small
\begin{tabular}{lrrr}
\toprule
Generator & Identity & Joint & CRPS (\%)\\
\midrule
Qwen2.5-3B & 99.6 & 75.9 & +0.26\\
Gemma-3-4B & 97.6 & 73.5 & +0.17\\
Qwen3-8B & 97.5 & 72.1 & +0.36\\
\bottomrule
\end{tabular}
\end{table}

\section{Steering strength and local design}
\label{app:ablations}
\begin{figure}[t]
\centering\includegraphics[width=\linewidth]{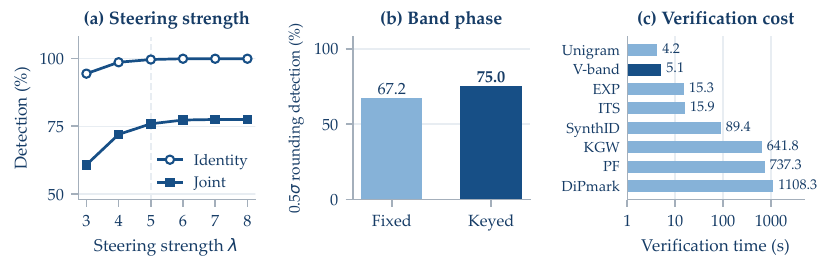}
\caption{\textbf{Steering strength, band phase, and verification time.} (a) Detection on the main set as steering strength varies. The default is $\lambda=5$. (b) Detection after $0.5\sigma$ rounding on dev-64 with fixed and keyed phases. (c) Verification times on one pinned CPU core for \vb{} and the token baselines, shown on a logarithmic scale. Each detector tests 4,096 keys on 64 trajectories of 128 steps.}
\label{fig:analysis}
\end{figure}
We varied $\lambda\in\{3,4,5,6,7,8\}$ on the main set while keeping the band-width rule fixed (Table~\ref{tab:lambda-robust}). Joint survival rises from 60.8\% at $\lambda=3$ to 75.9\% at $\lambda=5$, then gains only 1.6 percentage points by $\lambda=8$. We chose $\lambda=5$ because gains in detection taper off near this value, using pooled CRPS to assess forecast quality (Appendix~\ref{app:ablation-details}). Theorem~\ref{prop:tilt} explains why further increases in the tilt yield diminishing gains in green evidence. The band geometry in turn affects how much evidence survives numerical changes.
\begin{table}[htbp]
\centering
\caption{Effect of steering strength on the main set. Detection rates are proportions. Pooled and median per-unit CRPS changes are in percent, and coverage changes are in percentage points. Brackets give 95\% bootstrap intervals computed for this strength analysis.}
\label{tab:lambda-robust}
\small
\setlength{\tabcolsep}{4pt}
\begin{tabular}{rrrrrr}
\toprule
$\lambda$ & Identity & Joint & Pooled CRPS [CI] & Median [CI] & Coverage [CI]\\
\midrule
3 & 0.944 & 0.608 & +0.19 [+0.09, +0.29] & +0.17 [+0.12, +0.22] & +0.14 [-0.04, +0.33]\\
4 & 0.986 & 0.720 & +0.27 [+0.14, +0.41] & +0.28 [+0.21, +0.37] & +0.21 [-0.04, +0.49]\\
5 & 0.996 & 0.759 & +0.26 [+0.09, +0.43] & +0.39 [+0.31, +0.50] & +0.22 [-0.08, +0.55]\\
6 & 0.999 & 0.773 & +0.29 [+0.08, +0.50] & +0.48 [+0.38, +0.56] & +0.15 [-0.16, +0.48]\\
7 & 0.999 & 0.775 & +0.30 [+0.07, +0.54] & +0.49 [+0.39, +0.61] & +0.13 [-0.19, +0.46]\\
8 & 0.999 & 0.775 & +0.31 [+0.08, +0.54] & +0.50 [+0.42, +0.61] & +0.06 [-0.27, +0.40]\\
\bottomrule
\end{tabular}
\end{table}
In the sender comparison on dev-64, we requested 128 trajectories per unit and set $\lambda=1.5$. The mean relative increase in per-unit CRPS was 1.68\% for coupled generation, 0.38\% for digit-level FF, and 0.37\% for VFF (Figure~\ref{fig:sender-conditioning}a). Appendix~\ref{app:revisit-audit} gives actual trajectory counts and paired intervals. Both FF and VFF compute watermark weights from the published prefix. FF uses unmarked digit prefixes for the model logits, whereas VFF recomputes the units-digit logits conditional on the published tens digit. In the separate phase ablation, keyed phases raise detection after $0.5\sigma$ rounding from 67.2\% to 75.0\%, with identity detection at 96.9\% in both cases.

\section{Embedding and verification efficiency}
\label{app:efficiency}

We express embedding costs relative to the cost of generating one unmarked ensemble (Table~\ref{tab:embedding-cost}). On the 3B--7B models tested, the VFF pass adds 0.22--0.23, bringing the total to 1.22--1.23 including the control ensemble. Token watermarks embed during generation and cost 1.05--1.15 in total. In-loop FF adds 0.75--1.0, for a total of 1.75--2.0. These ratios depend on batching, cache support, and model size.

\begin{table}[htbp]
\centering
\caption{Embedding cost on one H800 relative to generating the same ensemble without a watermark. Added cost covers the extra VFF pass or the overhead of embedding during generation. Total cost includes all steps needed to release the marked ensemble, including control generation for VFF.}
\label{tab:embedding-cost}
\small
\setlength{\tabcolsep}{4pt}
\begin{tabular}{lrr}
\toprule
Method & Added & Total\\
\midrule
Qwen2.5-3B VFF & 0.23 & 1.23\\
Qwen2.5-7B VFF & 0.23 & 1.23\\
Mistral-7B VFF & 0.23 & 1.23\\
Gemma-3-4B VFF & 0.22 & 1.22\\
In-loop FF (reported range) & 0.75--1.0 & 1.75--2.0\\
KGW & 0.10 & 1.10\\
EXP & 0.05 & 1.05\\
ITS & 0.05 & 1.05\\
SynthID-Text & 0.14--0.15 & 1.14--1.15\\
Permute-and-Flip & 0.09--0.10 & 1.09--1.10\\
DiPmark & 0.12 & 1.12\\
Unigram & 0.07 & 1.07\\
\bottomrule
\end{tabular}
\end{table}

We timed verification against 4,096 candidate keys on one pinned CPU core (Table~\ref{tab:verification-cost}). The first benchmark uses an M4 quarterly unit with 64 trajectories of 128 steps (8,192 values). The second uses a monthly finance/M4 unit with 128 trajectories of 24 steps (3,072 values). On the first unit, verifying the unmodified \vb{} release takes 5.1 seconds, of which about 1.9 seconds go to building the lookup tables for all 4,096 keys.

In a second session, we measured six entries using the same host class and CPU affinity settings. We timed DiPmark and both Unigram evaluations on the main unit, and KGW, aligned EXP, and aligned ITS on finance/M4. Repeat measurements of all earlier entries agreed within 7\%. The post-hoc numerical baselines reportedly take milliseconds to embed a watermark, but comparable timings for individual methods are unavailable.

\begin{table}[htbp]
\centering
\caption{Verification time in seconds on one pinned CPU core. Each detector processes its own watermarked version of the same forecast unit in each column. Identity refers to an unmodified release. The aligned EXP and ITS timings each cover 13 variants, so they are not directly comparable to the identity timings.}
\label{tab:verification-cost}
\small
\setlength{\tabcolsep}{4pt}
\begin{tabular}{lrr}
\toprule
Detector/task & Main ($64\times128$) & Finance/M4 ($128\times24$)\\
\midrule
\vb{} identity & 5.1 & 1.0\\
\vb{} all 53 variants & 66.5 & 31.0\\
EXP aligned, 13 variants & 15.3 & 8.6\\
ITS aligned, 13 variants & 15.9 & 7.5\\
Unigram identity & 4.2 & 4.5\\
Unigram all reported variants & 6.9 & 4.5\\
SynthID-Text identity & 89.4 & 36.3\\
SynthID-Text all reported variants & 826.6 & 305.9\\
KGW identity & 641.8 & 373.0\\
Permute-and-Flip identity & 737.3 & 623.6\\
DiPmark identity & 1108.3 & 670.6\\
\bottomrule
\end{tabular}
\end{table}

\vb{} precomputes the keyed band tables and looks up colors in batches. The token baselines differ in the hashing and scoring operations that their numerical adaptations require. The timings reflect these specific implementations and workloads.

\section{Related work}
\label{sec:related}
\label{app:related}
A watermark can help establish ownership of a model or trace a particular forecast to its source. BiCoT embeds an ownership signature in a language model's reasoning representations and tests for it using top-$k$ token log probabilities \citep{lu2026bicot}. ArcTrace trains forecasters to favor digits according to a secret key, then tests for those preferences across responses to a set of queries \citep{lu2026arctrace}. For coding agents, CertClaim tests whether any authorized configuration of a claimed model can explain the observed behavior of a service \citep{lu2026certclaim}. Our setting begins once a forecast has left the service. Given the released values and public metadata, the key holder can test whether the ensemble carries the owner's watermark under the specified nonce. Identifying the checkpoint that generated the forecast would require further evidence.

One way to mark numerical data is to edit values after generation. WGTD and the method of Ngo et al.\ encode evidence by moving values into intervals selected by a secret key \citep{he2024wgtd,ngo2024adaptive}. HTW edits forecast values using a keyed heads-or-tails mapping \citep{vanschaik2024htw}. All three methods can operate without access to the generator's conditional probabilities, and we adapt them to forecast ensembles in Appendix~\ref{app:comparators-restored}. TabularMark partitions the allowed perturbations of selected cells into green and red regions \citep{zheng2024tabularmark}. To apply a one-proportion $z$-test, its verifier must match those cells to the owner's original records. Our verification setting excludes access to those records. This requirement and the lack of a reference implementation accompanying TabularMark preclude a direct comparison.

Access to a forecaster's internal representations can guide the choice of edits. Waltz builds a watermark book from rarely aligned token embeddings and uses projected gradient descent to optimize bounded perturbations of the output while holding the forecaster fixed \citep{yuan2025waltz}. Its experiments use the patch embeddings of TEMPO and UniTime. The digit-based LLMs we study lack this interface, and we could not locate a public implementation of the optimization. Our bounded-noise proxy therefore measures the effect of uniform perturbations at a given budget. Its results do not establish how the full Waltz algorithm would perform.

Methods that embed watermarks during generation also depend on the model architecture. TabWak marks tabular data during diffusion sampling and reconstructs latent variables for verification using the TabSyn variational autoencoder and diffusion model \citep{zhu2025tabwak}. TimeWak links seeds across time in the initial noise of a multivariate time-series diffusion model and recovers them through BDIA-DDIM inversion \citep{soi2025timewak}. Its inversion-error bound assumes that the model's noise estimator is Lipschitz continuous. LVQMark biases the autoregressive transformer in L-VQVAE toward green tokens in a learned codebook for multivariate time series \citep{kim2026lvqmark}. Its detector uses a trained encoder to map the released signal back to tokens. A frozen LLM already provides the digit vocabulary and conditional probabilities that \vb{} needs for embedding. Verification operates directly on the released values.

The way a forecaster represents values determines which sampling decisions a provider can influence. LLMTIME represents observations as digit strings, predicts one token at a time, and maps token probabilities to continuous predictive densities \citep{gruver2023llmtime}. This lets a provider run VFF in a separate pass before release, resampling local digits while conditioning later forecasts on the unmarked trajectory. PromptCast formulates forecasting as a text prompt \citep{xue2023promptcast}. Other approaches adapt pretrained transformers or learn mappings between time series and language-model representations, as in Time-LLM and LLM4TS \citep{zhou2023gpt4ts,jin2024timellm,chang2023llm4ts}. Models designed for time series also vary in how they represent observations. Chronos quantizes scaled values into tokens, TimesFM decodes patches, and Lag-Llama uses lagged covariates to generate probabilistic forecasts \citep{ansari2024chronos,das2024timesfm,rasul2023lagllama}. PatchTST treats subsequences as tokens \citep{nie2023patchtst}. Appendix~\ref{app:rb-tsfm} adapts the \vb{} sender to Chronos-T5 and TimesFM while retaining the same verifier.

Text watermarking offers several ways to modify sampling with a secret key. KGW favors a context-dependent green list of tokens, while Unigram-Watermark uses a fixed vocabulary partition to improve robustness to text editing \citep{kirchenbauer2023watermark,zhao2023unigram}. To preserve the output distribution, \citet{kuditipudi2023robust} couple a keyed random sequence to inverse-transform or exponential-minimum sampling and detect the resulting dependence by aligning the sequence with the text. Unbiased Watermark and DiPmark use distribution-preserving reweighting, and Permute-and-Flip integrates watermarking into its decoding rule \citep{hu2024unbiased,wu2024dipmark,zhao2024pf}. SynthID-Text introduces tournament sampling and supports speculative sampling at production scale \citep{dathathri2024synthid}. Cryptographic work formalizes when a watermark is undetectable to observers who lack the secret key \citep{christ2024undetectable}. In \vb{}, the bias for each digit depends on the fraction of its possible numerical completions that fall in green bands. The verifier scores each value at its original forecast step, so row order is irrelevant and the band width governs sensitivity to numerical changes.

Reuse can weaken a watermark. Watermarks can survive paraphrasing and text mixing when enough marked tokens remain \citep{kirchenbauer2023reliability}. Recursive paraphrasing, signature inference, and watermark stealing expose distinct risks of removal and spoofing \citep{sadasivan2023detection,jovanovic2024stealing}. Tests for artifacts of learned spoofing illustrate why a detected watermark may still leave its origin uncertain \citep{gloaguen2024spoofing}. For forecasts, even routine operations such as rounding can affect both detectability and predictive accuracy. We therefore measure both outcomes for each method at the tested settings. Fair CRPS accounts for finite ensemble size, while interval coverage helps assess calibration \citep{ferro2014fair,gneiting2007proper,gneiting2007calibration}.

\section{Additional comparisons with watermarking baselines}
\label{app:comparators-restored}

\subsection{Post-hoc watermarking of numerical values}
We apply each post-hoc method to the same unmarked ensembles used by \vb{}. HTW \citep{vanschaik2024htw} replaces selected digits with green digits at rate $r$ and scores the pooled digit colors. WGTD \citep{he2024wgtd} pairs bins of numerical values and uses a keyed rule that depends on position to select the green bin in each pair. Our adaptation of \citet{ngo2024adaptive} assigns colors by hashing numerical bins. Both bin-based methods attempt to edit every eligible value and use their own detection statistics. We specify the bin width $\delta$ in scaled units and round it to the nearest serializer quantum.

We also test a bounded-noise proxy for Waltz \citep{yuan2025waltz}. The proxy adds keyed uniform perturbations bounded by $\epsilon$ in scaled units. The published method uses projected gradient descent to optimize perturbations against the token embeddings of a patch-based forecasting encoder. We could not locate a public implementation for digit-serialized forecasts (Appendix~\ref{app:related}). The proxy measures how much evidence survives at a given noise budget. Its results cannot establish how the published optimizer would perform.

Tables~\ref{tab:value-detection-restored} and~\ref{tab:value-utility-restored} show how detection and forecast quality vary across selected configurations on the main set. Several methods detect every unmodified release, yet their joint survival rates and CRPS changes differ substantially. The bounded-noise proxy at $\epsilon=.10$ achieves 76.8\% joint survival with a 1.82\% increase in pooled CRPS. WGTD at $\delta=.05$ achieves 89.7\% with a 2.26\% increase, and HTW at $r=.5$ achieves 87.0\% with a 23.6\% increase. At $\lambda=5$, \vb{} achieves 75.9\% joint survival with a 0.26\% increase. Figure~\ref{fig:value-frontier} shows 13 post-hoc configurations. Appendix~\ref{app:rb-matched} compares a wider range of configurations at matched levels of distortion or survival.

\begin{table}[htbp]
\centering
\caption{Main-set detection rates for selected post-hoc methods and the default \vb{} configuration. Across methods, rounding ($Q_a$) and Gaussian noise ($G_a$) use the same stepwise control standard deviations. Joint survival requires detection under all nine operations. The Waltz proxy adds bounded uniform noise without encoder guidance.}
\label{tab:value-detection-restored}
\small
\setlength{\tabcolsep}{3pt}
\begin{tabular}{lrrrrrrr}
\toprule
Method & Identity $\uparrow$ & $Q_{.25}\uparrow$ & $Q_{.5}\uparrow$ & $G_{.1}\uparrow$ & Drop $\uparrow$ & Crop $\uparrow$ & Joint $\uparrow$\\
\midrule
\rowcolor{vbandblue}
\vb{} $\lambda=5$ & 0.996 & 0.946 & 0.761 & 0.941 & 0.995 & 0.991 & 0.759\\
HTW $r=.1$ & 0.821 & 0.190 & 0.098 & 0.272 & 0.819 & 0.728 & 0.052\\
HTW $r=.5$ & 1.000 & 0.977 & 0.871 & 0.999 & 1.000 & 1.000 & 0.870\\
Waltz proxy $\epsilon=.02$ & 1.000 & 0.440 & 0.179 & 0.564 & 1.000 & 1.000 & 0.170\\
Waltz proxy $\epsilon=.05$ & 1.000 & 0.801 & 0.495 & 0.922 & 1.000 & 1.000 & 0.487\\
Waltz proxy $\epsilon=.10$ & 1.000 & 0.923 & 0.773 & 0.980 & 1.000 & 1.000 & 0.768\\
WGTD $\delta=.02$ & 1.000 & 0.848 & 0.480 & 0.976 & 1.000 & 1.000 & 0.480\\
WGTD $\delta=.03$ & 1.000 & 0.963 & 0.636 & 0.993 & 1.000 & 1.000 & 0.636\\
WGTD $\delta=.05$ & 1.000 & 0.986 & 0.898 & 0.996 & 1.000 & 1.000 & 0.897\\
Ngo et al.\ $\delta=.02$ & 1.000 & 0.845 & 0.466 & 0.943 & 1.000 & 1.000 & 0.462\\
Ngo et al.\ $\delta=.03$ & 1.000 & 0.956 & 0.646 & 0.983 & 1.000 & 1.000 & 0.644\\
\bottomrule
\end{tabular}
\end{table}

\begin{table}[htbp]
\centering
\caption{Detection on unmodified releases and forecast quality for selected main-set configurations. Brackets indicate 95\% Wilson intervals. $I_4$ is the detection rate at rank $\le4$. Pooled and median per-unit CRPS changes are percentages. Coverage changes are in percentage points. The Waltz proxy uses bounded uniform noise (Appendix~\ref{app:related}).}
\label{tab:value-utility-restored}
\small
\setlength{\tabcolsep}{3pt}
\begin{tabular}{lrrrrr}
\toprule
Method & Identity $\uparrow$ [95\% CI] & $I_4\uparrow$ & Pooled $\downarrow$ & Median $\downarrow$ & Coverage $\Delta$\\
\midrule
\rowcolor{vbandblue}
\vb{} $\lambda=5$ & 0.996 [0.990, 0.998] & 0.988 & +0.26 & +0.39 & +0.22\\
HTW $r=.1$ & 0.821 [0.796, 0.844] & 0.678 & +0.25 & -0.23 & +3.48\\
HTW $r=.5$ & 1.000 & 0.999 & +23.6 & +3.26 & +7.97\\
Waltz proxy $\epsilon=.02$ & 1.000 & 1.000 & +0.11 & +0.07 & -0.13\\
Waltz proxy $\epsilon=.05$ & 1.000 & 1.000 & +0.59 & +0.44 & -0.55\\
Waltz proxy $\epsilon=.10$ & 1.000 & 1.000 & +1.82 & +1.62 & -1.14\\
WGTD $\delta=.02$ & 1.000 & 1.000 & +0.41 & +0.31 & -0.16\\
WGTD $\delta=.03$ & 1.000 & 1.000 & +0.89 & +0.81 & -1.03\\
WGTD $\delta=.05$ & 1.000 & 1.000 & +2.26 & +1.93 & -1.04\\
Ngo et al.\ $\delta=.02$ & 1.000 & 1.000 & +0.33 & +0.13 & +0.28\\
Ngo et al.\ $\delta=.03$ & 1.000 & 1.000 & +0.57 & +0.39 & -0.50\\
\bottomrule
\end{tabular}
\end{table}

\subsection{Paired comparisons on unmodified releases and diagnostic subsets}
Table~\ref{tab:token-paired-restored} compares \vb{} with each token watermark on matched units. For each comparator, we use the most favorable of its prespecified detector readings. Appendix~\ref{app:baselines} describes these readings and the denominators used when some results are unavailable. Because we apply no additional correction for testing multiple readings, the bound for a single reading in Theorem~\ref{prop:size} need not hold for the combined decision.

\begin{table}[htbp]
\centering
\caption{Main-set results for generation-time baselines. Brackets give 95\% Wilson intervals for identity detection. Median per-unit CRPS changes are percentages. The last two columns count units on which only \vb{} at $\lambda=5$ or only the baseline detected the watermark in an unmodified release.}
\label{tab:token-paired-restored}
\small\setlength{\tabcolsep}{4pt}
\begin{tabular}{lrrrr}
\toprule
Comparator & Identity $\uparrow$ [95\% CI] & Median CRPS $\downarrow$ & \vb{} only & Other only\\
\midrule
KGW & 0.785 [0.759, 0.810] & +0.64 & 209 & 1\\
EXP (aligned) & 0.884 [0.863, 0.903] & +0.00 & 111 & 1\\
ITS (aligned) & 0.788 [0.763, 0.814] & +0.00 & 206 & 1\\
SynthID-Text & 0.859 [0.836, 0.879] & -0.53 & 136 & 1\\
Permute-and-Flip & 0.853 [0.830, 0.874] & +0.48 & 142 & 1\\
\bottomrule
\end{tabular}
\end{table}

The exact two-sided McNemar $p$-values range from $2.6\times10^{-61}$ for KGW to $4.4\times10^{-32}$ for EXP. In the comparison with HTW at $r=.1$, only \vb{} detects the watermark on 173 units, and only HTW detects it on one. Each value-space configuration with perfect identity detection succeeds on the four units that \vb{} misses, with no discordant cases in the opposite direction ($p=0.13$). For these configurations, detection after reuse and changes in forecast quality provide additional ways to distinguish the methods.

\begin{table}[htbp]
\centering
\caption{Main-set detection on units with control negative log-likelihood (NLL) above 0.3 nats. For \vb{}, this subset comprises 829 units (84.2\% of the main set), with a pooled CRPS increase of 0.33\%. Token baselines use the available records and prespecified detector readings.}
\label{tab:main-gated}
\small
\setlength{\tabcolsep}{4pt}
\begin{tabular}{lrr}
\toprule
Method & Identity $\uparrow$ & Joint $\uparrow$\\
\midrule
\rowcolor{vbandblue}
\vb{} $\lambda=5$ & 0.999 & 0.753\\
KGW & 0.844 & 0.004\\
EXP (aligned) & 0.930 & 0.002\\
ITS (aligned) & 0.888 & 0.001\\
SynthID-Text & 0.918 & 0.000\\
Permute-and-Flip & 0.917 & 0.001\\
\bottomrule
\end{tabular}
\end{table}

Table~\ref{tab:main-gated} complements the full-set results with a diagnostic subset defined by control NLL. On ETT, \vb{} detects 80 of 84 unmodified releases (95\% Wilson interval $[0.884,0.981]$), and EXP detects 72 ($[0.767,0.916]$). Only \vb{} succeeds on nine units, and only EXP succeeds on one. On the ETT diagnostic subset, \vb{} detects 48 of 49 releases and EXP detects all 49. Both detect 77 of 78 releases in the LSF4 subset. For EXP, detection after $0.5\sigma$ rounding falls to 0.429 on ETT and 0.583 on LSF4. After row removal, the respective rates are 0.036 and 0.060. High detection rates on unmodified releases thus need not translate into robustness under reuse.

\subsection{Value-space comparisons on additional evaluation sets}
Table~\ref{tab:extra-value} reports joint survival and the change in pooled CRPS from Equation~\ref{eq:utility}. On ETT, WGTD achieves 90.5\% joint survival with a 1.58\% increase in pooled CRPS, compared with 75.0\% survival and a 0.01\% increase for \vb{}. When we match methods on the \emph{scale-normalized} pooled CRPS change, every comparator has a lower point estimate of joint survival than \vb{} on each set for which we have results (Appendix~\ref{app:rb-matched}).

\begin{table}[htbp]
\centering
\caption{Selected value-space baselines on three additional sets. Joint survival is a proportion. CRPS is the percentage change in the raw pooled score. The Waltz proxy adds bounded uniform noise to the forecast values without using the encoder to guide the edits.}
\label{tab:extra-value}
\small
\setlength{\tabcolsep}{4pt}
\begin{tabular}{llrr}
\toprule
Set & Comparator & Joint $\uparrow$ & CRPS $\downarrow$\\
\midrule
Finance/M4 & WGTD $\delta=.03$ & 0.759 & +0.60\\
Finance/M4 & Waltz proxy $\epsilon=.05$ & 0.548 & +0.50\\
ETT & HTW $r=.5$ & 0.750 & +0.57\\
ETT & WGTD $\delta=.05$ & 0.905 & +1.58\\
LSF4 & WGTD $\delta=.05$ & 0.881 & +1.27\\
\bottomrule
\end{tabular}
\end{table}

\subsection{Edit-distance detection for EXP and ITS}
We use the original Levenshtein kernels to align the entire stream of released values with the keyed sequence once, starting at a fixed key origin. The full robust detector also searches over text and key subsequences and alternative key origins. For each permutation test, we draw fresh keys and vocabulary permutations for 100 null evaluations. We declare a detection only if the owner's statistic exceeds all 100 null statistics, giving a nominal level of $1/101\approx0.990\%$. We test insertion and deletion penalties $c_{\mathrm{indel}}\in\{0,1\}$, with $0$ the original default. We use $c_{\mathrm{indel}}$ in place of the original $\gamma$, which denotes the KGW green-list fraction here.

Table~\ref{tab:editdistance} compares detectors on the same 104 Monash/Darts units. With $c_{\mathrm{indel}}=1$, the edit-distance detector achieves identity rates of 0.894 for EXP and 0.856 for ITS, close to the aligned rates of 0.904 and 0.856 in this experiment. For EXP, switching to edit distance raises detection from 0.115 to 0.202 after row shuffling and from 0.077 to 0.115 after row removal. For ITS, detection remains at or below 0.048 for both operations with either detector. After $0.5\sigma$ rounding, the fixed-origin edit-distance detector performs worse than the aligned detector, with rates falling from 0.346 to 0.019 for EXP and from 0.115 to 0.029 for ITS. With $c_{\mathrm{indel}}=0$, ITS assigns nearly zero edit cost to both owner and null alignments on the ten-digit alphabet and cannot distinguish keys even on unmodified releases.

\begin{table}[htbp]
\centering
\caption{Detection rates for fixed-origin edit-distance and aligned detectors on the same 104 Monash/Darts units. The final column counts units detected only by the aligned detector (left) or only by the edit-distance detector at $c_{\mathrm{indel}}=1$ (right). The dagger marks the degenerate ITS setting.}
\label{tab:editdistance}
\small
\setlength{\tabcolsep}{4pt}
\begin{tabular}{llrrrr}
\toprule
Arm & Operation & Aligned $\uparrow$ & $c_{\mathrm{indel}}=0\uparrow$ & $c_{\mathrm{indel}}=1\uparrow$ & Discordant\\
\midrule
EXP & Identity & 0.904 & 0.837 & 0.894 & 2 / 1\\
EXP & Crop 30\% & 0.904 & 0.827 & 0.846 & 6 / 0\\
EXP & Drop 30\% & 0.077 & 0.087 & 0.115 & 5 / 9\\
EXP & Shuffle & 0.115 & 0.144 & 0.202 & 4 / 13\\
EXP & Round $0.5\sigma$ & 0.346 & 0.010 & 0.019 & 35 / 1\\
ITS & Identity & 0.856 & 0.000$^\dagger$ & 0.856 & 4 / 4\\
ITS & Crop 30\% & 0.875 & 0.000$^\dagger$ & 0.750 & 13 / 0\\
ITS & Drop 30\% & 0.038 & 0.000$^\dagger$ & 0.038 & 1 / 1\\
ITS & Shuffle & 0.048 & 0.000$^\dagger$ & 0.038 & 1 / 0\\
ITS & Round $0.5\sigma$ & 0.115 & 0.000$^\dagger$ & 0.029 & 10 / 1\\
\bottomrule
\end{tabular}
\end{table}

Including all 101 score evaluations, the median runtime per unit and transformation ranges from 61 to 90 seconds for EXP and from 21 to 42 seconds for ITS. These timings cover the dynamic programming implementation of edit distance. Appendix~\ref{app:efficiency} reports separate timings for the aligned detectors.

\section{Component ablations and variation in forecast quality}
\label{app:ablation-details}

\subsection{Choosing the steering strength and aggregating scores}
Table~\ref{tab:lambda-robust} reports detection and pooled CRPS changes across the full range of steering strengths on the main set. Table~\ref{tab:lambda-ratios} compares three ways to summarize per-unit relative changes. The 23 units with control CRPS below $10^{-3}$ contribute little to the pooled ratio, but their small denominators can inflate the unweighted mean. At $\lambda=5$, excluding these units reduces the mean from +7.41\% to +2.55\%. Even after this exclusion, the mean exceeds both the full-set median (+0.39\%) and the pooled change (+0.26\%). Small denominators explain only part of this gap.

Our initial development criterion selected the largest strength for which the CRPS change interval stayed below +2\% and the coverage change interval remained within $\pm2$ percentage points. Because the mean of per-unit relative changes is sensitive to near-zero control scores, we adopted the pooled ratio as our primary utility measure. On the main set, every tested strength from 3 to 8 meets the criterion under the pooled, median, and 5\%-trimmed summaries. No strength qualifies under the untrimmed mean, and only $\lambda=3$ qualifies after excluding near-zero controls. We chose $\lambda=5$ because detection gains diminish beyond this point, although the pooled criterion permits larger strengths.

\begin{table}[htbp]
\centering
\caption{Main-set relative CRPS changes under three aggregation rules, in percent with 95\% intervals. The middle estimate excludes the 23 units with control CRPS below $10^{-3}$.}
\label{tab:lambda-ratios}
\small
\setlength{\tabcolsep}{4pt}
\begin{tabular}{rrrr}
\toprule
$\lambda$ & Mean $\downarrow$ [CI] & Controls $\ge10^{-3}\downarrow$ [CI] & 5\%-trimmed $\downarrow$ [CI]\\
\midrule
3 & +1.10 [+0.47, +2.11] & +0.67 [+0.43, +1.02] & +0.31 [+0.25, +0.38]\\
4 & +4.24 [+0.87, +10.98] & +1.41 [+0.71, +2.44] & +0.49 [+0.38, +0.60]\\
\rowcolor{vbandblue}
5 & +7.41 [+1.37, +18.21] & +2.55 [+1.05, +4.94] & +0.64 [+0.52, +0.78]\\
6 & +10.70 [+2.38, +25.56] & +3.85 [+1.40, +7.18] & +0.72 [+0.58, +0.89]\\
7 & +15.08 [+3.18, +35.03] & +5.39 [+1.56, +11.13] & +0.76 [+0.62, +0.93]\\
8 & +18.07 [+3.92, +40.84] & +6.54 [+1.69, +14.07] & +0.78 [+0.64, +0.95]\\
\bottomrule
\end{tabular}
\end{table}

On finance/M4, increasing $\lambda$ from 1.5 to 5 raises identity detection from 0.874 to 1.000 and joint survival from 0.638 to 0.849. The pooled CRPS change rises from +0.02\% to +0.18\%. All five summaries meet the criterion through $\lambda=5$ on this set. At the same default strength, the untrimmed mean on ETT is +1.09\% (95\% CI $[+0.28,+2.33]$\%), and the coverage change interval on LSF4 extends to $-2.03$ percentage points. Using one strength across sets makes these differences visible.

\subsection{Separating temporal feedback from conditioning within a value}
We compare three senders on dev-64, requesting 128 trajectories per unit. All use the same unmarked controls, $\lambda=1.5$, the spread-based band width, and keyed phases. The coupled sender feeds marked values into subsequent predictions. FF computes the model logits from unmarked values and unmarked digit prefixes. VFF also uses unmarked values from earlier forecast steps but recomputes the units-digit logits conditional on the published tens digit. Both FF and VFF compute watermark weights from the published prefix. Table~\ref{tab:senders-restored} reports detection and mean per-unit CRPS changes with intervals from 2,000 bootstrap draws. Appendix~\ref{app:revisit-audit} gives the realized ensemble sizes and a paired analysis with 10,000 draws over source series.

\begin{table}[htbp]
\centering
\caption{Sender comparison on dev-64 at $\lambda=1.5$. Detection rates are proportions and coverage changes are in percentage points. We report the mean per-unit percentage change in CRPS here and the pooled change in the main evaluation. The 95\% intervals use 2,000 bootstrap draws, so they differ slightly from the intervals based on 10,000 draws in Table~\ref{tab:revisit-crps-audit}.}
\label{tab:senders-restored}
\small\setlength{\tabcolsep}{4pt}
\begin{tabular}{lrrrr}
\toprule
Sender & Identity $\uparrow$ & $Q_{.5}\uparrow$ & Mean CRPS $\downarrow$ [95\% CI] & Coverage $\Delta$\\
\midrule
Coupled & 0.922 & 0.703 & +1.68 [-1.58, +6.15] & +2.29\\
FF & 0.828 & 0.594 & +0.38 [+0.13, +0.59] & +0.50\\
\rowcolor{vbandblue}
VFF & 0.828 & 0.594 & +0.37 [+0.07, +0.61] & +0.59\\
\bottomrule
\end{tabular}
\end{table}

At this strength, coupled generation improves detection and increases dispersion. Its interval-width ratio relative to the control is 1.077, compared with 1.000 for FF. For the 40 development units with $H\ge64$, we also compare the fractions of green values under the owner's key. The gap between coupled generation and FF grows from 0.020 in the first quarter of the horizon to 0.059, 0.086, and 0.099 in successive quarters. This pattern is consistent with earlier edits affecting later predictions. FF and VFF achieve the same detection rates both before and after rounding despite their different conditioning rules.

\subsection{FF and VFF keep interval widths near baseline}
\label{app:revisit-audit}
In the comparison of token watermarks on 984 main-set units with Qwen2.5-3B-Instruct (Figure~\ref{fig:revisit}a,b), shuffling rows preserves every identity decision for KGW and SynthID, whereas the aligned EXP and ITS detectors are sensitive to row operations. Table~\ref{tab:editdistance} tests an alternative detector. For \vb{}, row-order invariance requires the original forecast-step indices and does not extend to arbitrary permutations of time steps. Tolerance to numerical changes depends on whether they cross band boundaries.

We count missing results as missed detections for both unmodified and transformed releases. For each comparator, we take the most favorable of its prespecified detector readings without an additional multiplicity correction. To estimate detection intervals, we draw 2,000 paired bootstrap samples from the 581 source-series clusters, using the same sampled clusters for every method and transformation. Tables that use only available cases report their own denominators.

\begin{figure}[t]
\centering
\includegraphics[width=\linewidth]{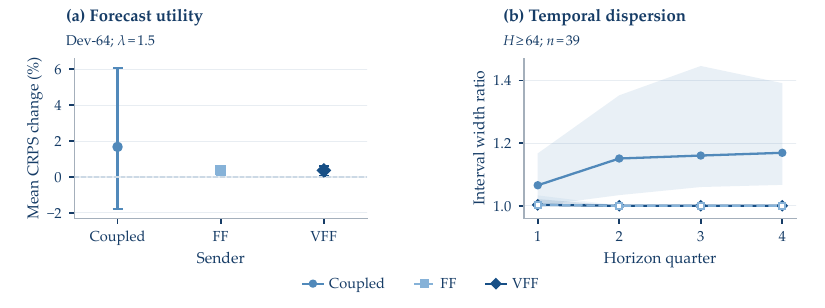}
\caption{\textbf{Effect of sender conditioning on dev-64 at $\lambda=1.5$.} (a) Mean per-unit relative CRPS change for the coupled, FF, and VFF senders. (b) Median ratio of released to control 10--90\% interval widths by horizon quarter for 39 units with $H\ge64$ and nonzero control widths in each quarter. All senders share controls, keys, and band widths and request $B=128$ trajectories. Error bars and shading show 95\% bootstrap intervals over source series.}
\label{fig:sender-conditioning}
\end{figure}

To isolate the effect of sender conditioning, we compare coupled generation, FF, and VFF on 64 development windows (Figure~\ref{fig:sender-conditioning}). The senders share the observed contexts, unmarked controls, keys, nonces, band widths, digit widths, and sampling settings. Each sender samples its own marked trajectories, so we pair observations by window. Each sender produces 128 valid trajectories in 63 windows. In the remaining window, the control, FF, and VFF ensembles contain 120 trajectories each, and the coupled ensemble contains 114. We retain all windows and compute fair CRPS using the actual size of each ensemble.

On unmodified releases, FF and VFF yield identical detection decisions in all 64 windows, with 53 detections. The releases themselves coincide in only two windows. Across windows, an average of 31.34\% of numerical entries differ. Both senders use unmarked values as history across forecast steps and the published prefix to compute the watermark weights within a value. VFF also conditions the model's units-digit logits on the published tens digit, using a batched update that reuses the cache for the unmarked history. Similar detection and forecast scores can therefore arise from distinct sampling distributions.

Table~\ref{tab:revisit-crps-audit} compares the mean of per-unit relative CRPS changes with the pooled change. The mean gives all windows equal weight, while the pooled change weights each window by its unmarked CRPS and measures the change in the total score. We form percentile intervals from 10,000 bootstrap draws (seed 20260913). Each draw resamples the 42 clusters defined by dataset and source series with replacement, retains every window in each sampled cluster, and uses the same sample for all senders.

\begin{table}[htbp]
\centering
\caption{Percentage changes in CRPS on the dev-64 set. We obtain paired 95\% bootstrap intervals by resampling the same source series for all three sender configurations.}
\label{tab:revisit-crps-audit}
\small\setlength{\tabcolsep}{4pt}
\begin{tabular}{lrr}
\toprule
Sender & Mean per-unit CRPS change & Pooled CRPS change\\
\midrule
Coupled & +1.68 [$-1.76$, +6.06] & +8.87 [$-5.32$, +20.16]\\
FF & +0.38 [+0.10, +0.58] & +0.02 [$-0.04$, +0.06]\\
VFF & +0.37 [+0.07, +0.60] & +0.03 [$-0.03$, +0.07]\\
\bottomrule
\end{tabular}
\end{table}

The mean per-unit relative CRPS increase for coupled generation exceeds that for FF by 1.30 percentage points ($[-2.11,+5.75]$) and that for VFF by 1.31 points ($[-2.11,+5.78]$). FF exceeds VFF by 0.01 points ($[-0.05,+0.07]$). All three intervals include zero. At $\lambda=1.5$ on 64 units, we therefore find no statistically significant CRPS benefit from isolating temporal feedback or from conditioning on the published prefix within each value. Detection is higher for unmodified releases from the coupled sender at this strength (59/64 versus 53/64 for each feedback-free sender). On the 984 main-set units at $\lambda=5$, coupled generation raises scale-normalized pooled CRPS by 7.7\% ($[4.9,11.0]$\%), compared with 0.31\% for VFF (Appendix~\ref{app:rb-feedback}).

Feedback also affects the dispersion of the forecasts (Figure~\ref{fig:sender-conditioning}b). We divide each horizon into four equal parts and restrict the analysis to the 40 units with $H\ge64$. We exclude one unit because its control interval has zero width throughout one quarter. The remaining 39 units span 27 source-series clusters and 3,712 forecast steps. For the coupled sender, the median ratio of released to control interval width rises from 1.065 in the first quarter to 1.169 in the last. Both FF and VFF stay near 1.000. These descriptive ratios alone establish neither better calibration nor a statistically significant monotone trend.

\subsection{Editable digits, band phase, and band width}
Table~\ref{tab:schedule-restored} shows how the choice of editable digits and band phase affects detection on dev-64 at $\lambda=3$. Editing only the units digit rarely changes the band color. Editing all digits allows larger changes and improves joint survival, but the median per-unit CRPS increase reaches 9.31\%. A keyed phase improves detection after rounding and after shifting values by half a band width, with no change in identity detection.

\begin{table}[htbp]
\centering
\caption{Digit and phase ablations on dev-64 at $\lambda=3$. Detection rates are proportions. Offset adds half a band width to each value as a separate diagnostic. The final two columns give pooled and median per-unit percentage changes in CRPS from each configuration's saved scores.}
\label{tab:schedule-restored}
\small\setlength{\tabcolsep}{3.5pt}
\begin{tabular}{lrrrrrr}
\toprule
Configuration & Identity $\uparrow$ & $Q_{.5}\uparrow$ & Offset $\uparrow$ & Joint $\uparrow$ & Pooled $\downarrow$ & Median $\downarrow$\\
\midrule
\rowcolor{vbandblue}
Keyed, band-capped & 0.969 & 0.750 & 0.422 & 0.750 & +0.13 & +0.19\\
Fixed phase & 0.969 & 0.672 & 0.375 & 0.672 & +0.15 & +0.43\\
Units only & 0.297 & 0.078 & 0.031 & 0.047 & -0.00 & +0.00\\
All digit places & 0.953 & 0.906 & 0.812 & 0.891 & +1.38 & +9.31\\
\bottomrule
\end{tabular}
\end{table}

Band width also affects detection at fixed steering strength. On dev-64 at $\lambda=2$, VFF with a fixed width of $\Delta=30$ quanta detects 92.2\% of unmodified releases and 51.6\% after $0.5\sigma$ rounding. Setting the width from the control spread with a multiplier of 0.40 gives 90.6\% and 64.1\%, respectively. At $\lambda=3$, multipliers of 0.25 and 0.40 both yield 96.9\% identity detection, but detection after rounding rises from 67.2\% to 75.0\%. This comparison varies the width independently of the phase ablation in Table~\ref{tab:schedule-restored}.

\begin{table}[htbp]
\centering
\caption{Effect of raising the band-width cap at $\lambda=4$. The coarse multiplier scales the steering strength for the hundreds digit when the larger cap makes it editable. Detection rates are proportions. CRPS is the mean per-unit relative change in percent.}
\label{tab:cap-restored}
\small\setlength{\tabcolsep}{4pt}
\begin{tabular}{llrrrr}
\toprule
Set & Cap / coarse multiplier & Identity $\uparrow$ & $Q_{.5}\uparrow$ & Joint $\uparrow$ & CRPS $\downarrow$\\
\midrule
\rowcolor{vbandblue}
LSF4 & 90 / default & 0.976 & 0.643 & 0.643 & +0.36\\
LSF4 & 300 / $1$ & 0.988 & 0.798 & 0.798 & +1.78\\
LSF4 & 300 / $0.5$ & 0.976 & 0.714 & 0.702 & +0.44\\
LSF4 & 300 / $0.25$ & 0.964 & 0.679 & 0.667 & +0.27\\
\rowcolor{vbandblue}
ETT & 90 / default & 0.881 & 0.655 & 0.655 & +0.29\\
ETT & 300 / $1$ & 0.905 & 0.750 & 0.750 & +1.42\\
ETT & 300 / $0.5$ & 0.905 & 0.738 & 0.738 & +0.51\\
\rowcolor{vbandblue}
Finance/M4 & 90 / default & 1.000 & 0.834 & 0.834 & +0.89\\
Finance/M4 & 300 / $0.5$ & 0.990 & 0.859 & 0.859 & +1.74\\
\bottomrule
\end{tabular}
\end{table}

A higher cap can improve detection on LSF4 units with high forecast dispersion, though steering the hundreds digit can raise the cost in CRPS (Table~\ref{tab:cap-restored}). With $\lambda=5$, a cap of 300 quanta, and half-strength steering of the hundreds digit, joint survival reaches 0.859 on dev-64, 0.889 on finance/M4, and 0.810 on both ETT and LSF4. The corresponding mean per-unit CRPS changes are +3.23\%, +2.17\%, +1.49\%, and +0.78\%, respectively. The tradeoff between joint survival and forecast quality therefore varies across domains.

We also test two other ways to allocate the edit budget. A tapered schedule progressively reduces the tilt for coarser digits. At $\lambda=4$, the mean per-unit relative increases in CRPS are 13.36\% on dev-64, 3.80\% on ETT, and 4.53\% on LSF4. On ETT, a tilt with a KL divergence budget of $\kappa=0.5$ and $\lambda_{\max}=8$ yields 58.3\% identity detection on the full set and 79.6\% on the diagnostic subset, with a mean per-unit relative CRPS increase of 0.12\%. These results support limiting both the size of numerical edits and the tilt applied at each digit.

\subsection{Number of retained trajectories and choice of perturbation scale}
At $\lambda=5$, identity detection on the main set reaches 99.4\% with 32 retained rows and 99.6\% with all 64. At $\lambda=3$, the corresponding rates are 93.6\% and 94.4\%. On finance/M4 at $\lambda=5$, identity detection remains at 100\% with 32, 64, and 128 rows. We subsample each release, so these results measure the effect of retaining fewer rows and provide no estimate of the cost of generating smaller ensembles. The verifier ignores row order and uses the original forecast-step indices after cropping.

If each method's perturbation amplitude depended on the spread of its own released ensemble, methods that widened the ensemble would face larger absolute perturbations. We therefore use the same control-derived scale for all methods in the nine prespecified operations. On finance/M4, estimating the scale from a pool of 192 unmarked rows reproduces the identity and joint rates of 1.000 and 0.849 at $\lambda=5$. This check applies to that operating point.

\section{Empirical tests of evidence creation and retention}
\label{app:mechanism-diagnostics}

\begin{figure}[htbp]
\centering\includegraphics[width=\linewidth]{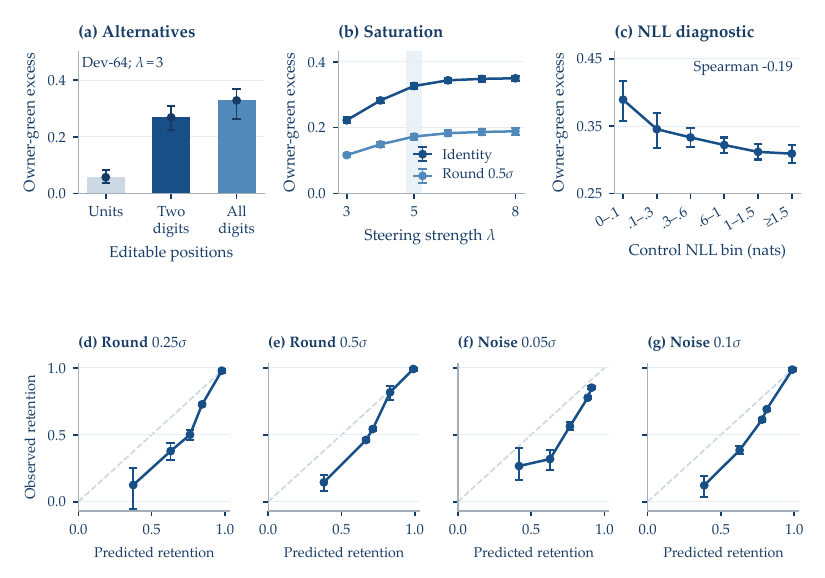}
\caption{\textbf{Evidence creation and retention.} Panels (a) and (b) show the effect of editable digits on dev-64 and steering strength on the main set. Panel (c) shows how mean green excess varies with the negative log-likelihood of sampled control digits. Panels (d)--(g) compare predicted and observed retention for each transformation in five bins of predicted retention. This analysis uses the 983 units with identity excess of at least $0.05$. Dashed lines mark equality. Intervals use 2,000 bootstrap draws over clusters defined by dataset and source series.}
\label{fig:mechanism-full}
\end{figure}
Figure~\ref{fig:mechanism-full} shows how the available numerical alternatives and the steering strength affect the excess fraction of green values under the owner's key. On the main set, mean excess on unmodified releases rises from $0.223$ to $0.283$, $0.327$, $0.344$, $0.348$, and $0.350$ as $\lambda$ increases from 3 to 8 in unit steps. On the same 64 development units at $\lambda=3$, mean excess is $0.057$ $[0.036,0.081]$ when only the units digit is editable, $0.269$ $[0.225,0.309]$ when the last two digits are editable, and $0.329$ $[0.265,0.369]$ when all digits are editable. Varying the editable digits changes the set of possible moves without reconstructing the full support of each conditional model distribution.

\subsection{Control negative log-likelihood and evidence creation}
We compute the control negative log-likelihood (NLL) by averaging the negative log probabilities that the unmarked model assigns to the sampled digits at editable positions. We chose the 0.3-nat threshold on dev-64 and use it only for diagnostic subsets. Table~\ref{tab:gatebins} includes all main-set units. Of the four missed detections on unmodified releases, three fall below 0.3 nats and one above. Mean green excess declines across the bins, and the Spearman correlation between NLL and excess is $-0.19$.

Local capacity depends on which alternatives have positive probability and on their keyed colors. The NLL of a sampled digit gives only partial information about those alternatives, and nucleus truncation can further restrict the support. As the tilt grows, the available green alternatives may already carry nearly all the probability mass, leaving little room for improvement at higher NLL. The bin averages are consistent with this saturation effect, although they cannot identify the full support of the conditional distributions.

\begin{table}[htbp]
\centering
\caption{Mean green excess and detection on unmodified releases at $\lambda=5$. We group the 984 main-set units by the negative log-likelihood (NLL) of the control digits, measured in nats.}
\label{tab:gatebins}
\small
\setlength{\tabcolsep}{4pt}
\begin{tabular}{lrrr}
\toprule
NLL interval & $n$ & Owner-green excess $\uparrow$ & Identity $\uparrow$\\
\midrule
$[0,0.1)$ & 66 & 0.389 & 0.955\\
$[0.1,0.3)$ & 89 & 0.345 & 1.000\\
$[0.3,0.6)$ & 214 & 0.333 & 1.000\\
$[0.6,1.0)$ & 235 & 0.322 & 1.000\\
$[1.0,1.5)$ & 252 & 0.312 & 0.996\\
$[1.5,\infty)$ & 128 & 0.309 & 1.000\\
\bottomrule
\end{tabular}
\end{table}

\subsection{Numerical perturbations and retained evidence}
We analyze the 983 main-set units with owner-green excess of at least 0.05 on the unmodified release. For each unit, we measure retention by dividing the excess after transformation by the original excess, allowing the set of valid cells to change. We assess detection probability and forecast quality separately. To predict retention, we evaluate Equation~\ref{eq:retention} using that unit's band width and the control standard deviation at each step, then average over the horizon. Table~\ref{tab:retention} compares predicted and observed retention.

\begin{table}[htbp]
\centering
\caption{Mean predicted and observed retention of owner-green excess on 983 main-set units with identity excess of at least 0.05. Retention is the ratio of transformed to original excess. The final column gives the Pearson correlation across units.}
\label{tab:retention}
\small
\setlength{\tabcolsep}{4pt}
\begin{tabular}{lrrr}
\toprule
Transformation & Predicted & Observed & Correlation\\
\midrule
Round $0.25\sigma$ & 0.832 & 0.706 & 0.72\\
Round $0.5\sigma$ & 0.679 & 0.490 & 0.69\\
Gaussian $0.05\sigma$ & 0.892 & 0.804 & 0.78\\
Gaussian $0.1\sigma$ & 0.791 & 0.648 & 0.76\\
\bottomrule
\end{tabular}
\end{table}

The model correctly orders the four transformations by mean retention. Across units, Pearson correlations range from 0.69 to 0.78. Pooling the four transformations, we group predicted retention into bins $[0,.5)$, $[.5,.7)$, $[.7,.8)$, $[.8,.9)$, and $[.9,1]$. Mean observed retention increases across these bins from 0.14 to 0.45, 0.58, 0.73, and 0.88, consistent with the role of displacement relative to band width.

The model overestimates mean retention for every transformation. Equation~\ref{eq:retention} assumes that positions within each band are uniform, that excess is constant across the band, and that displacement is independent of position. In digitwise steering, fractional completion weights bias samples toward band boundaries. Small displacements can then move values across a boundary more often than the uniform model predicts. The observed overestimation provides neither a universal upper bound nor a guarantee against adaptive removal. Individual displacements can also exceed the band width $\Delta$ because editing the tens and units digits while copying the higher digits can change a serialized integer by up to 99 quanta.

\subsection{Dependence among cells and miscalibration of z-scores}
\label{app:z-calibration}
Several cells of a forecast ensemble can share the same keyed band. If $M$ valid values contribute to the owner score $S_0$, treating their green indicators as independent fair Bernoulli trials gives
\begin{equation}
z_{\mathrm{ind}}=\frac{S_0-M/2}{\sqrt{M/4}}.
\label{eq:naive-z}
\end{equation}
Under the null assumptions of Theorem~\ref{prop:size}, the release is independent of the evaluated key functions. For a fixed release and an independent ideal key, Equation~\ref{eq:decoy-variance} gives $\operatorname{Var}(S_k\mid X)=D(X)/4$. Substituting this variance into the definition of the cellwise score gives
\begin{equation}
\operatorname{Var}(z_{\mathrm{ind}}\mid X)=\frac{D(X)}{M},
\label{eq:naive-z-variance}
\end{equation}
where $D(X)$ sums the shared-band contributions in Equation~\ref{eq:effective-evidence}. Values at the same forecast step may share a single band bit. Conditional on the phase, a band containing $m$ values contributes $m^2/4$ to the score variance, compared with $m/4$ under independence. The independence assumption can therefore understate the null variance. Doubling the number of rows need not double the amount of independent evidence.

In two fixed-width experiments at $\lambda=0$, the standard deviations of $z$ were 3.422 and 4.546, both well above the standard normal value of one (Table~\ref{tab:historical-z-null}). At a threshold of 2.326, the respective exceedance rates were 41.27\% and 58.29\%. The recorded summaries do not specify whether the threshold applied to $z$ or $|z|$. Both rates far exceed either normal reference value, approximately 1\% for a one-sided test or 2\% for a two-sided test.

\begin{table}[htbp]
\centering
\caption{Null diagnostics for fixed-width \vb{} at $\lambda=0$, before adoption of the spread-based band rule. Exceedance rates use a threshold of 2.326. The available summaries do not distinguish one-sided from two-sided tests. Rank decisions compare the owner with 4,095 decoy keys.}
\label{tab:historical-z-null}
\small
\setlength{\tabcolsep}{4pt}
\begin{tabular}{lrrrrr}
\toprule
Setting & Units & $\Delta$ (quanta) & $z$ SD & $z$ exceedance (\%) & Rank $\le40$ (\%)\\
\midrule
Development & 63 & 20 & 3.422 & 41.27 & 0.000\\
Confirmation & 199 & 30 & 4.546 & 58.29 & 0.503\\
\bottomrule
\end{tabular}
\end{table}

\subsection{False positives across evaluation sets}
The decoy-key test compares complete scores on the same release, preserving dependence across cells. The finite-sample bound in Theorem~\ref{prop:size} conditions on the release and averages over exchangeable keys without a normal approximation. It need not hold separately for every dataset and fixed key. Table~\ref{tab:family-null-restored} reports false positives on unmarked controls under the spread-based band rule for a fixed owner key and eight fresh keys. Because the fresh keys share the same controls, we report counts across key--unit pairs without assuming independent Bernoulli trials.

\begin{table}[htbp]
\centering
\caption{False positives on unmarked controls at rank $\le40$. For the final column, each of eight fresh keys serves as the owner key on the same controls. The nominal bound for a single reading is $40/4096$.}
\label{tab:family-null-restored}
\small\setlength{\tabcolsep}{5pt}
\begin{tabular}{lrrr}
\toprule
Evaluation set & Units & Fixed owner positives & Fresh-key positives\\
\midrule
Main & 984 & 18/984 & 83/7872\\
Finance/M4 & 199 & 1/199 & 22/1592\\
ETT & 84 & 0/84 & 8/672\\
LSF4 & 84 & 0/84 & 8/672\\
Monash/Darts & 104 & 1/104 & 6/832\\
\bottomrule
\end{tabular}
\end{table}

\section{Generator diagnostics and additional transfer experiments}
\label{app:model-diagnostics}
Tables~\ref{tab:models-detection} and~\ref{tab:models-main} report detection and forecast quality for 26 checkpoints on finance/M4. Table~\ref{tab:models-geometry-restored} adds the fraction of units in the control-NLL subset, the 90th percentile of band width, and the false-positive rate for fresh keys. Several checkpoints with high joint survival, including Gemma-3-12B, Gemma-3-27B, and Qwen3-14B, have 90th-percentile band widths below the default cap of 90 quanta. The forecast spread varies across generators and affects how large a given displacement is relative to the band width. Joint survival does not increase monotonically with model size.

\begin{table}[htbp]
\centering
\caption{Diagnostics for the 26 checkpoints on finance/M4. Gate is the percentage of units in the control-NLL subset. $\Delta_{.9}$ is the 90th percentile of band width in integer quanta. Null is the false-positive rate at rank $\le40$ across 1,592 fresh key--unit pairs per checkpoint.}
\label{tab:models-geometry-restored}
\small
\setlength{\tabcolsep}{3pt}
\begin{tabular}{lrrr}
\toprule
Checkpoint & Gate (\%) & $\Delta_{.9}$ & Null (\%)\\
\midrule
Qwen2.5-0.5B-Instruct & 79.9 & 90 & 1.01\\
Qwen2.5-1.5B-Instruct & 84.4 & 90 & 1.01\\
Qwen2.5-3B-Instruct & 92.5 & 90 & 1.38\\
Qwen2.5-7B-Instruct & 91.5 & 90 & 0.88\\
Qwen2.5-14B-Instruct & 93.5 & 86 & 1.01\\
Qwen2.5-32B-Instruct & 92.0 & 86 & 1.13\\
Qwen3-0.6B & 63.3 & 90 & 0.75\\
Qwen3-1.7B & 80.4 & 82 & 1.07\\
Qwen3-4B-Instruct-2507 & 84.9 & 90 & 0.75\\
Qwen3-8B & 91.0 & 90 & 0.75\\
Qwen3-14B & 92.5 & 75 & 1.13\\
Qwen3-32B & 93.0 & 85 & 0.75\\
Qwen3.5-2B & 89.4 & 75 & 0.69\\
Qwen3.5-4B & 91.5 & 68 & 0.88\\
Qwen3.5-9B & 93.0 & 75 & 1.01\\
Qwen3.5-27B & 89.9 & 88 & 0.94\\
gemma-3-1b-it & 53.8 & 90 & 0.88\\
gemma-3-4b-it & 84.4 & 81 & 1.07\\
gemma-3-12b-it & 89.9 & 69 & 1.26\\
gemma-3-27b-it & 88.9 & 72 & 1.32\\
Llama-3.2-1B-Instruct & 79.4 & 90 & 1.38\\
Llama-3.2-3B-Instruct & 82.9 & 90 & 1.01\\
Llama-3.1-8B-Instruct & 95.5 & 90 & 0.75\\
Mistral-7B-v0.1 & 86.9 & 90 & 0.88\\
Ministral-8B-Instruct-2410 & 82.4 & 90 & 0.44\\
Mistral-Small-24B-Instruct-2501 & 94.5 & 75 & 0.94\\
\bottomrule
\end{tabular}
\end{table}

\subsection{Transfer beyond finance/M4}
We also test seven checkpoints, including Qwen2.5-1.5B, on ETT and LSF4 (Table~\ref{tab:cross-ett-lsf-restored}). Each model uses its own control ensemble with the same band-width rule and $\lambda=5$. Qwen3.5-9B uses independently sampled in-loop FF, and the other six models use VFF. On LSF4, Qwen3.5-9B achieves 85.7\% joint survival with a 2.84\% increase in pooled CRPS (95\% CI $[+1.71,+4.43]$\%). This increase exceeds the range reported for finance/M4 in the main text.

\begin{table}[htbp]
\centering
\caption{Detection rates by generator on ETT and LSF4 at rank $\le40$. Each set contains 84 units with 128 sampled rows per unit. Table~\ref{tab:cross-model-sets} gives the corresponding main-set comparisons.}
\label{tab:cross-ett-lsf-restored}
\small\setlength{\tabcolsep}{5pt}
\begin{tabular}{lrrrr}
\toprule
Checkpoint & ETT identity $\uparrow$ & ETT joint $\uparrow$ & LSF4 identity $\uparrow$ & LSF4 joint $\uparrow$\\
\midrule
\rowcolor{vbandblue}
Qwen2.5-3B & 0.952 & 0.750 & 0.988 & 0.738\\
Qwen2.5-1.5B & 0.976 & 0.643 & 0.988 & 0.583\\
Qwen2.5-7B & 0.952 & 0.738 & 0.976 & 0.667\\
Mistral-7B & 0.964 & 0.798 & 0.988 & 0.690\\
Gemma-3-4B & 0.857 & 0.667 & 0.952 & 0.655\\
Qwen3-8B & 0.905 & 0.726 & 0.964 & 0.667\\
Qwen3.5-9B (FF) & 0.952 & 0.774 & 0.988 & 0.857\\
\bottomrule
\end{tabular}
\end{table}

In the additional main-set experiments, approximately 71\% of units for Gemma-3-4B and 78\% for Qwen3-8B fall in the control-NLL subset. Their identity detection rates on these subsets are 0.990 and 0.996, respectively. Across 7,872 fresh key--unit evaluations per model, the false-positive rates are 0.978\% and 0.940\%. The full-set results in Table~\ref{tab:cross-model-sets} include the low-NLL units.

\subsection{Compatibility with the numerical format}
The 26-checkpoint study covers models that can maintain the required numerical format. In a separate format check, gpt-oss-20b \citep{openai2025gptoss} produces 114 valid rows out of 128 at $H=24$, but only 1 out of 128 at horizons of at least 64. Long runs of digits replace the required value separators. This failure occurs before verification, so we exclude it from the detection results and restrict our transfer claims to compatible generators.

\section{Recovering the original units of measurement}
\label{app:scale}
\subsection{Searching over decimal scale factors}
We test five candidate rescalings, $10^{-2},10^{-1},1,10,10^2$. After each rescaling, the verifier applies the original public serializer settings and computes the owner rank. We declare a detection if the smallest rank is at most $8$. By the union bound in Equation~\ref{eq:scale-bound}, this rule preserves the nominal level of $40/4096$ even when the five tests are dependent. A full search requires five times as many score evaluations as verification at a fixed scale. We did not time this search separately.
\begin{table}[htbp]
\centering
\caption{Detection after decimal unit changes on the 984-unit main set. Plain-full counts unparsable releases as misses. Plain-parsable includes only the $n$ parsable releases. Scale search uses the minimum rank across five candidates with a threshold of 8. Raw disp.\ denotes displacement before correction. Forecast quality can be assessed only after restoring the original units.}
\label{tab:scale-results}
\small
\setlength{\tabcolsep}{4pt}
\begin{tabular}{lrrrr}
\toprule
Release & Plain-full $\uparrow$ & Plain-parsable ($n$) $\uparrow$ & Scale search $\uparrow$ & Raw disp.\\
\midrule
Identity & 0.996 & 0.996 (984) & 0.989 & 0\\
$\times10$ & 0.013 & 0.049 (263) & 0.989 & 150\\
$\times0.1$ & 0.002 & 0.007 (290) & 0.989 & 15\\
\bottomrule
\end{tabular}
\end{table}

\begin{table}[htbp]
\centering
\caption{Main-set false positives for fixed-scale verification and the five-scale search. Eight fresh keys each serve as the owner key on the same unmarked controls.}
\label{tab:scale-null}
\small
\setlength{\tabcolsep}{4pt}
\begin{tabular}{lrr}
\toprule
Null evaluation & Plain rank $\le40$ & Five-scale minimum rank $\le8$\\
\midrule
Fixed owner & 18/984 (1.83\%) & 6/984 (0.61\%)\\
Eight fresh keys & 83/7872 (1.05\%) & 29/7872 (0.37\%)\\
\bottomrule
\end{tabular}
\end{table}

The search detects the watermark on 98.9\% of releases in each condition (Table~\ref{tab:scale-results}). Evaluating scale selection separately, we find that the verifier identifies the correct scale for 979 of 984 unmodified releases, 979 of 984 releases multiplied by ten, and 981 of 984 releases divided by ten. Because the nominal guarantee averages over keys, Table~\ref{tab:scale-null} reports false positives separately for the fixed owner and fresh keys, as in Table~\ref{tab:family-null-restored}.

The five-factor search covers decimal shifts that return values to the original integer grid after correction. More general affine changes can disrupt the grid alignment in Equation~\ref{eq:colour}. Extending the search to a fine grid of affine parameters would require a stricter threshold under Equation~\ref{eq:scale-bound} and a larger decoy pool to resolve smaller tail probabilities. Recovery under arbitrary affine changes without additional metadata remains open. Appendix~\ref{app:rb-rescale} evaluates a separate procedure for positive affine changes when the release includes two public anchors per step.

\section{Detection distributions and paired comparisons}
\label{app:distributions}

\subsection{Numerical reuse across datasets and detection thresholds}
\begin{figure}[htbp]
\centering\includegraphics[width=\linewidth]{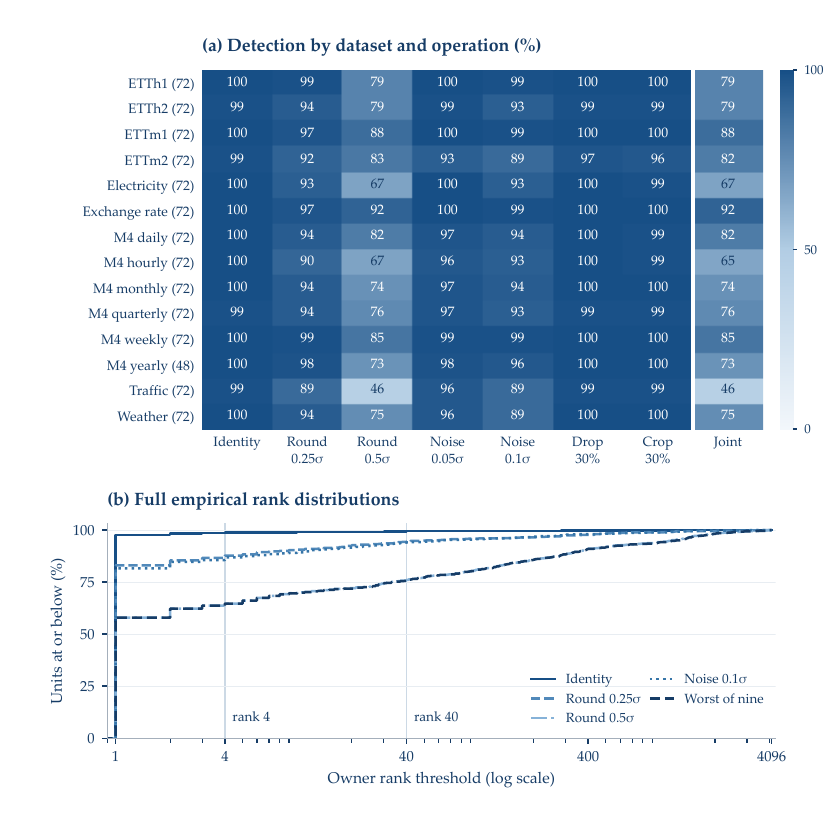}
\caption{\textbf{Detection across datasets and rank thresholds.} (a) Detection rates at rank $\le40$. Parentheses give the number of units in each dataset. Cell labels show whole percentages, and colors reflect the unrounded rates. (b) Empirical cumulative distributions of owner ranks across all 984 units. Vertical lines mark ranks 4 and 40. The worst-of-nine curve uses each unit's largest rank across the nine operations applied separately. Appendix~\ref{app:dataset-sources} lists the dataset sources.}
\label{fig:reuse-distributions}
\end{figure}

Figure~\ref{fig:reuse-distributions} shows how detection varies across datasets and rank thresholds on the 984 main-set units. Sorting and shuffling leave every owner rank unchanged, so the heatmap represents both operations in the identity column. The joint result includes all nine operations, with each unit's largest rank giving the smallest threshold at which its watermark survives every operation. The empirical cumulative distribution of these maxima therefore gives the joint survival rate at any threshold.

Coarse rounding accounts for most of the gap between identity detection and joint survival. The gap is especially large on Traffic, where 62\% of units reach the 90-quantum cap in Equation~\ref{eq:bandwidth}, the highest share of any dataset. At $0.5\sigma$, the median rounding grid spacing $g$ is 125 quanta, about 1.4 times the cap. For the 17\% of Traffic units with $g\ge 2\Delta$, averaging the triangular kernel in Equation~\ref{eq:carrier-kernel} over a uniform rounding error predicts retention of $\Delta/g\le 1/2$ under the assumptions of Equation~\ref{eq:retention}. Under the default schedule, the cap restricts edits to the last two digits (Proposition~\ref{prop:vff-distortion}). This bounds distortion but leaves forecasts with high dispersion more vulnerable to rounding. Appendix~\ref{app:rb-traffic} examines the effect of raising the cap.

\subsection{Joint survival and forecast quality}
\begin{figure}[htbp]
\centering\includegraphics[width=\linewidth]{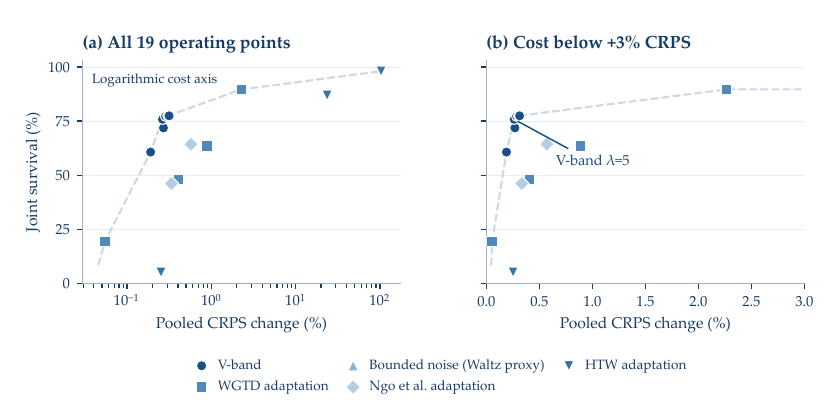}
\caption{\textbf{Joint survival versus change in pooled CRPS.} Each point represents one configuration evaluated on 984 units. (a) All 19 configurations on a logarithmic horizontal axis. (b) Configurations with CRPS increases below 3\% on a linear axis. Dashed lines connect nondominated points and serve only as a visual guide. The Waltz proxy uses uniform bounded noise and omits the encoder-guided optimization in Waltz. Appendix~\ref{app:comparators-restored} describes the adaptations.}
\label{fig:value-frontier}
\end{figure}

Figure~\ref{fig:value-frontier} compares six V-band strengths, $\lambda\in\{3,\ldots,8\}$, with 13 configurations that edit the forecasts after generation. For HTW \citep{vanschaik2024htw}, we vary the rewrite rate over $r\in\{0.1,0.5,1.0\}$. We test bin widths $\delta\in\{0.01,0.02,0.03,0.05\}$ for the WGTD adaptation \citep{he2024wgtd} and $\delta\in\{0.02,0.03\}$ for the method adapted from \citet{ngo2024adaptive}. We also test an unguided bounded-noise proxy for Waltz \citep{yuan2025waltz} at $\epsilon\in\{0.01,0.02,0.05,0.10\}$. All configurations use the same 984 units and nine operations. We compute the change in pooled CRPS in the original units (Equation~\ref{eq:utility}). Appendix~\ref{app:rb-matched} extends the comparison to 33 post-hoc configurations and normalizes CRPS by each unit's context scale.

V-band at $\lambda=5$ and the bounded-noise proxy at $\epsilon=0.10$ achieve similar joint survival rates (75.9\% and 76.8\%, respectively), but pooled CRPS increases by 0.26\% for V-band and 1.82\% for the proxy. At the highest HTW rewrite rate tested ($r=1.0$), joint survival reaches 98.2\%, while pooled CRPS increases by 103.49\% relative to the unmarked ensemble.

\subsection{Paired comparisons of senders}
\begin{figure}[htbp]
\centering\includegraphics[width=\linewidth]{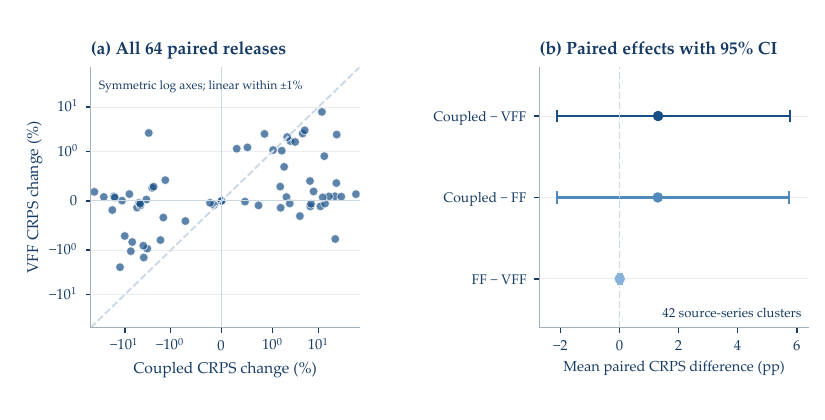}
\caption{\textbf{Forecast quality by sender on dev-64 at $\lambda=1.5$.} (a) Each point gives the relative CRPS changes for one unit against the same unmarked control. The dashed diagonal marks equality. Both axes use a symmetric logarithmic scale that is linear within $\pm1\%$. (b) Mean paired differences in percentage points with 95\% intervals from 10,000 bootstrap draws over 42 source-series clusters. Positive differences favor the second sender in each pair.}
\label{fig:sender-paired}
\end{figure}

On dev-64, the three senders share the same contexts, control ensembles, keys, and steering strength. Figure~\ref{fig:sender-paired}a shows how CRPS changes for coupled generation and VFF vary across the 64 units, and Figure~\ref{fig:sender-paired}b compares all three pairs of senders. The bootstrap preserves the pairing within units and accounts for dependence among windows from the same source series. All three confidence intervals for the mean differences include zero at $\lambda=1.5$ (Appendix~\ref{app:revisit-audit}).

\section{Autoregressive feedback amplifies a single digit edit}
\label{app:feedback-pulse}
To isolate the effect of feeding a single edit back into the model, we compare two continuations of the same forecast. We run this experiment with Qwen2.5-3B-Instruct and Qwen2.5-7B-Instruct on the same 112 windows. We select eight windows from each of the 14 main-set datasets using a fixed ordering based on the hash of each window identifier. Each window contains 128 context values and a 64-step forecast horizon. Each model generates 64 trajectories per window in two independent groups of 32. We run inference in float32 with TF32 disabled on NVIDIA H800 GPUs using PyTorch 2.5.1 and Transformers 4.46.3.

We edit only the units digit of the first forecast value. Holding the sign and higher digits fixed, we sample the unmarked and marked units digits with the same uniform random draw. KGW assigns five of the ten digits to the green list based on the preceding tens digit ($\gamma=0.5$). We add a bias of $\delta=2$ to the logits of the green digits in the primary experiment and repeat the experiment with $\delta=4$. We leave values without a tens digit unchanged and include them in the analysis. The first value can therefore change by at most nine serializer quanta, or $9sq$ in the original units, where $q=10^{-3}$ and $s$ is the scale derived from the context.

Both branches publish the same edited first value and disable watermark steering for all later steps. They differ only in the input to the next step. The feedback branch uses the edited value, while the publication-only branch uses the original. The two branches share uniform random draws indexed by window, replicate, row, forecast step, and token position within the value. Changes in digit count thus leave the draws for later steps unchanged. Both branches use the same numerical grammar, temperature of $0.7$, top-$p$ threshold of $0.9$, and eight-digit cap. With the edit disabled, the branches yield identical continuations in all 224 window--model comparisons. Whenever the first value remains unchanged, its entire trajectory also matches the unmarked trajectory.

To measure how far the trajectory generated with feedback $X^{\mathrm{fb}}$ departs from the unmarked trajectory $X^0$, we normalize each displacement by the standard deviation $\sigma_i$ of the observed context in window $i$. We define the mean normalized displacement $D_h$ at lag $h$ and the amplification factor $A$ as
\begin{equation}
D_h=\frac{1}{N}\sum_{i=1}^{N}\frac{1}{B\sigma_i}\sum_{r=1}^{B}
\left|X^{\mathrm{fb}}_{i,r,h}-X^0_{i,r,h}\right|,
\qquad
A=\frac{1}{D_0(H-1)}\sum_{h=1}^{H-1}D_h,
\label{eq:pulse-amplification}
\end{equation}
where $N=112$, $H=64$, $B=64$, and $h=0$ denotes the first forecast step. The ratio $A$ compares the mean displacement over all later steps with the mean initial edit. Both means include every trajectory, even when the first value is unchanged. We count a window as amplified if its mean future displacement exceeds its mean initial edit. A later value exceeds the original edit bound if its displacement is greater than $9s_iq$, where $s_i$ is the scale for window $i$. The publication-only branch reproduces the unmarked trajectory for all $h>0$.

We also compute the empirical Wasserstein-1 distance between the sorted ensembles and evaluate fair CRPS against the observed outcomes. The two releases have identical first values, so any difference in CRPS comes from later steps. We construct intervals from 10,000 paired bootstrap draws over 92 source-series clusters (seed 20260915). Each draw includes all windows in each sampled cluster and is shared across branches.

\begin{figure}[t]
\centering
\includegraphics[width=\linewidth]{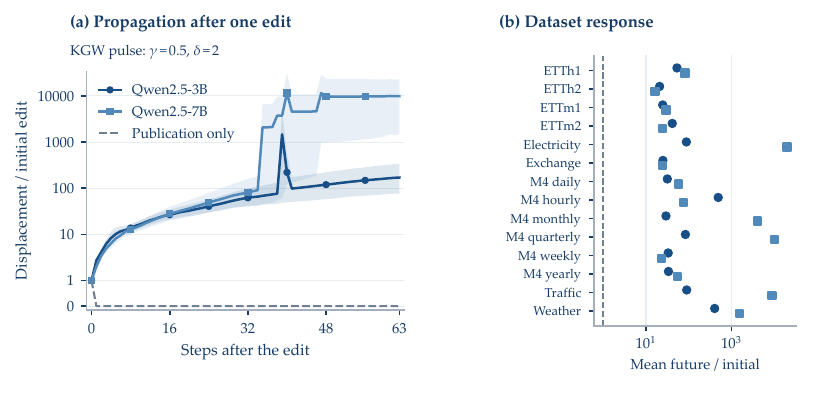}
\caption{\textbf{Response to a single KGW edit at $\delta=2$.} Both models use the same 112 windows. (a) Mean paired displacement relative to the initial edit, $D_h/D_0$, with 95\% bootstrap intervals clustered by source series. The vertical scale is linear up to one and logarithmic above it. (b) Amplification by dataset. The vertical line marks equal mean displacement at the initial and subsequent steps.}
\label{fig:feedback-pulse}
\end{figure}

\begin{table}[htbp]
\centering
\caption{Single-digit feedback experiment on 112 windows per model. Amplification and W1 / initial divide the mean future paired displacement and the mean future Wasserstein-1 distance, respectively, by the mean initial displacement. Changed (\%) counts any nonzero displacement at lags 1--63 (forecast steps 2--64). CRPS changes compare the feedback and publication-only releases, which share the same first value. Brackets give 95\% bootstrap intervals clustered by source series.}
\label{tab:feedback-pulse}
\small\setlength{\tabcolsep}{3pt}
\begin{tabular}{lcrrrr}
\toprule
Model & $\delta$ & Amplification & W1 / initial & Changed (\%) & CRPS change (\%)\\
\midrule
3B & 2 & $97.46$ [$ 40.78, 184.48 $] & $59.66$ [$ 17.34, 135.22 $] & 41.4 & $-0.75$ [$ -2.77, +1.12 $]\\
3B & 4 & $86.19$ [$ 37.77, 162.11 $] & $51.52$ [$ 15.40, 116.87 $] & 44.5 & $-0.85$ [$ -2.82, +0.99 $]\\
7B & 2 & $3531.40$ [$ 548.48, 7689.99 $] & $3431.76$ [$ 463.97, 7577.15 $] & 36.9 & $+2.23$ [$ -1.18, +6.05 $]\\
7B & 4 & $3716.47$ [$ 858.15, 7589.50 $] & $3631.78$ [$ 783.80, 7495.93 $] & 40.6 & $+1.79$ [$ -1.27, +5.36 $]\\
\bottomrule
\end{tabular}
\end{table}

\begin{table}[htbp]
\centering
\caption{Feedback by dataset at $\delta=2$. Each model generates 64 trajectories for each of eight windows per dataset. Amplification is the ratio of mean future displacement to mean initial displacement. A window counts as amplified if the mean displacement after the edit exceeds the initial displacement.}
\label{tab:feedback-datasets}
\small\setlength{\tabcolsep}{7pt}
\begin{tabular}{lrrrr}
\toprule
Dataset & \multicolumn{2}{c}{Amplification} & \multicolumn{2}{c}{Amplified windows}\\
\cmidrule(lr){2-3}\cmidrule(lr){4-5}
& 3B & 7B & 3B & 7B\\
\midrule
ETTh1 & 52.9 & 81.4 & 7/8 & 5/8\\
ETTh2 & 20.8 & 16.3 & 8/8 & 8/8\\
ETTm1 & 24.6 & 29.5 & 7/8 & 5/8\\
ETTm2 & 41.1 & 24.3 & 7/8 & 6/8\\
Electricity & 87.8 & 19625.9 & 8/8 & 8/8\\
Exchange rate & 24.9 & 24.2 & 8/8 & 8/8\\
M4 daily & 31.5 & 58.4 & 8/8 & 8/8\\
M4 hourly & 486.8 & 76.1 & 6/8 & 5/8\\
M4 monthly & 29.3 & 4026.1 & 8/8 & 8/8\\
M4 quarterly & 83.4 & 10205.1 & 8/8 & 8/8\\
M4 weekly & 33.0 & 23.5 & 8/8 & 8/8\\
M4 yearly & 33.5 & 54.0 & 8/8 & 8/8\\
Traffic & 89.3 & 8719.7 & 8/8 & 8/8\\
Weather & 402.3 & 1516.7 & 7/8 & 6/8\\
\bottomrule
\end{tabular}
\end{table}

Figure~\ref{fig:feedback-pulse} shows how the initial edit propagates through each forecast. At $\delta=2$, the mean future displacement is $97.5\times$ the mean initial edit for the 3B model and $3531.4\times$ for the 7B model. Tables~\ref{tab:feedback-pulse} and~\ref{tab:feedback-datasets} report the aggregate and dataset-level results, respectively. Across the four combinations of model and bias strength, the fraction of later values with nonzero displacement ranges from 36.9\% to 44.5\% (Table~\ref{tab:feedback-pulse}). At $\delta=2$, the fraction that moves by \emph{more than nine quanta} is 33.0\% for 3B and 28.4\% for 7B (Figure~\ref{fig:revisit}c).

Despite this amplification, the 95\% interval for the fair-CRPS difference between branches includes zero for both models and both bias strengths. The paired dev-64 comparison at $\lambda=1.5$ likewise detects no significant difference in CRPS between coupled and feedback-free senders (Appendix~\ref{app:revisit-audit}). When we steer every value at $\lambda=5$ on the 984 main-set units, the accuracy loss becomes measurable (Appendix~\ref{app:rb-feedback}). Coupled generation increases scale-normalized pooled CRPS by 7.7\% and the CRPS of the horizon total by 10.6\%. The corresponding changes under VFF are $+0.31\%$ and $-0.09\%$. VFF bounds each edit independently of the horizon (Proposition~\ref{prop:vff-distortion}). For horizons of at least 64 steps, the median ratio of VFF to unmarked interval widths is 1.00 in each quarter of the horizon. The ratio for coupled generation reaches 1.97 in the final quarter (Table~\ref{tab:rb-feedback}).

\section{Forecast quality, robustness, and generalization}
\label{app:rebuttal}
\begingroup
\providecommand{\rbci}[2]{\begin{tabular}[c]{@{}c@{}}#1\\[-1.5pt]{\scriptsize #2}\end{tabular}}
Unless stated otherwise, we use the releases, keys, nonces, verifier, and nine operations from the main evaluation. Joint survival requires an owner rank of at most 40 under each operation. For the \emph{scale-normalized} pooled CRPS change, we divide each unit's fair CRPS by its public context scale $s$ (Equation~\ref{eq:appscaler}) before taking the ratio in Equation~\ref{eq:utility}. P95 denotes the 95th percentile of relative CRPS changes across units, and $>x\%$ denotes the fraction of units whose CRPS increases by more than $x\%$. We obtain 95\% bootstrap intervals from 2,000 draws, resampling clusters defined by dataset and source series.

\subsection{Trajectory-level forecast quality}
\label{app:rb-traj}
Two ensembles can have identical marginal distributions at every step yet assign different probabilities to a sustained rise in activity. Such differences matter when applications use the shape of a trajectory. For instance, M$^3$TR uses the time course of past engagement to find videos with similar popularity dynamics \citep{lu2026m3tr}. To assess whole trajectories, we compare each released ensemble and its unmarked control with the observed future using the energy score \citep{gneiting2007proper}, which generalizes CRPS to $H$-step paths, and the variogram score \citep{scheuerer2015variogram}, which is sensitive to dependence across steps. For the latter, we use order $p=0.5$ and weights $1/|i-j|$ for steps $i$ and $j$.

We also score trajectory summaries and extreme events. We compute fair CRPS for the horizon total $\sum_h x_h$, the path maximum, and the path minimum. For the cumulative path, we average the fair CRPS of the running sum across steps. We normalize these scores by scale before pooling. We average Brier scores across units for two events, a path maximum above the 90th percentile of the observed context and a path minimum below its 10th percentile. We exclude units with a control value more than $50s$ from the context median because a single such unit can dominate the pooled scores.

\begin{table}[htbp]
\centering
\caption{Changes in trajectory scores for \vb{} at $\lambda=5$ relative to the unmarked forecast. Brier score changes are absolute. All other entries are percentage changes in scale-normalized pooled scores. Negative values indicate improvements. Column headings give the number of units retained.}
\label{tab:rb-traj}
\footnotesize
\setlength{\tabcolsep}{4pt}
\resizebox{\linewidth}{!}{%
\begin{tabular}{lccccc}
\toprule
Score & Main (983) & Finance/M4 (197) & ETT (84) & LSF4 (84) & Monash/Darts (103)\\
\midrule
Energy score & \rbci{$-0.49$}{[$-0.60$, $-0.40$]} & \rbci{$-0.70$}{[$-0.90$, $-0.51$]} & \rbci{$-0.54$}{[$-0.81$, $-0.32$]} & \rbci{$-0.39$}{[$-0.63$, $-0.19$]} & \rbci{$-0.21$}{[$-0.50$, $-0.08$]}\\
Variogram score & \rbci{$-19.5$}{[$-20.9$, $-17.9$]} & \rbci{$-17.9$}{[$-19.8$, $-15.8$]} & \rbci{$-17.5$}{[$-22.7$, $-11.9$]} & \rbci{$-20.2$}{[$-24.1$, $-16.4$]} & \rbci{$-10.3$}{[$-17.4$, $-6.9$]}\\
CRPS of horizon total & \rbci{$-0.09$}{[$-0.26$, +0.08]} & \rbci{$-0.24$}{[$-0.67$, +0.16]} & \rbci{$-0.13$}{[$-0.47$, +0.19]} & \rbci{+0.27}{[$-0.05$, +0.61]} & \rbci{+0.02}{[$-0.36$, +0.58]}\\
CRPS of cumulative path & \rbci{$-0.05$}{[$-0.24$, +0.15]} & \rbci{$-0.37$}{[$-0.82$, +0.01]} & \rbci{$-0.16$}{[$-0.49$, +0.15]} & \rbci{+0.09}{[$-0.25$, +0.42]} & \rbci{+0.17}{[$-0.15$, +0.96]}\\
CRPS of path maximum & \rbci{$-3.4$}{[$-4.1$, $-2.8$]} & \rbci{$-3.7$}{[$-4.7$, $-2.8$]} & \rbci{$-0.4$}{[$-1.2$, +0.4]} & \rbci{$-3.4$}{[$-5.0$, $-2.2$]} & \rbci{$-1.1$}{[$-2.7$, $-0.6$]}\\
CRPS of path minimum & \rbci{$-3.7$}{[$-4.4$, $-3.0$]} & \rbci{$-3.5$}{[$-4.5$, $-2.6$]} & \rbci{$-3.1$}{[$-4.6$, $-1.7$]} & \rbci{$-4.4$}{[$-7.2$, $-1.2$]} & \rbci{$-2.5$}{[$-4.4$, $-0.5$]}\\
Brier, maximum event & \rbci{$-0.025$}{[$-0.035$, $-0.015$]} & \rbci{$-0.037$}{[$-0.067$, $-0.009$]} & \rbci{+0.003}{[$-0.036$, +0.044]} & \rbci{$-0.008$}{[$-0.034$, +0.018]} & \rbci{$-0.024$}{[$-0.047$, $-0.006$]}\\
Brier, minimum event & \rbci{$-0.005$}{[$-0.012$, +0.002]} & \rbci{$-0.037$}{[$-0.061$, $-0.011$]} & \rbci{$-0.010$}{[$-0.070$, +0.048]} & \rbci{$-0.015$}{[$-0.040$, +0.015]} & \rbci{$-0.016$}{[$-0.028$, $-0.006$]}\\
\bottomrule
\end{tabular}}
\end{table}

Across all five sets, the 95\% intervals for changes in the scores of the horizon total and cumulative path include zero (Table~\ref{tab:rb-traj}). For every other score, the interval either includes zero or indicates an improvement. Proposition~\ref{prop:vff-distortion} extends to trajectory summaries that are Lipschitz in the sup norm. The path maximum, minimum, and mean each have $L_g=1$, while the horizon total has $L_g=H$.

\begin{proposition}[Path summaries under VFF]
\label{prop:path}
Let $g:\R^H\to\R$ satisfy $|g(u)-g(v)|\le L_g\max_h|u_h-v_h|$. Under the assumptions of Proposition~\ref{prop:vff-distortion}, consider two row-paired ensembles and any target path $y$. The change in fair CRPS for the summary $g$ satisfies
\begin{equation}
\Big|\mathrm{CRPS}_{\mathrm f}\big(\{g(x^{\mathrm{pub}}_r)\}_r,g(y)\big)-\mathrm{CRPS}_{\mathrm f}\big(\{g(x^0_r)\}_r,g(y)\big)\Big|\le2L_g\cdot99sq.
\end{equation}
For the event $\{g(x)>c\}$, a row can change its classification only if the unmarked summary lies within $99L_gsq$ of the threshold, i.e., $|g(x^0_r)-c|\le99L_gsq$.
\end{proposition}
\begin{proof}
The proof of Theorem~\ref{prop:vff-stability} bounds the change in fair CRPS for a scalar ensemble by $(2/B)\sum_r|\delta_r|$, where $\delta_r$ is the shift in member $r$. Here $\delta_r=g(x^{\mathrm{pub}}_r)-g(x^0_r)$. By Equation~\ref{eq:vff-displacement}, $|\delta_r|\le L_g\max_h|x^{\mathrm{pub}}_{r,h}-x^0_{r,h}|\le99L_gsq$. Substituting this bound gives the score inequality. A row can cross the threshold only if its original summary lies within $99L_gsq$ of $c$.
\end{proof}

\subsection{Forecast feedback at the default steering strength}
\label{app:rb-feedback}
Feeding marked values back into the model increases forecast error and widens prediction intervals at the default strength (Table~\ref{tab:rb-feedback}). We extend the comparison on 64 development units at $\lambda=1.5$ in Appendix~\ref{app:revisit-audit} to all 984 main-set units at $\lambda=5$. The coupled sender uses the same model, unmarked ensembles, keys, nonces, band widths, and digit schedule as VFF. Both senders are evaluated against the same unmarked forecasts.

For each of the 648 units with $H\ge64$, we divide the horizon into quarters. Within each quarter, we take the median ratio of released to unmarked interval widths over steps with positive unmarked width. We then report the median across units with at least one such step (631 units in the first quarter and 628 in each remaining quarter). We score the horizon total on the 983 units retained in Table~\ref{tab:rb-traj}. To measure how much the distribution of trajectories changes, we divide the energy distance between released and unmarked ensembles by $\frac12\E\|Y-Y'\|$, where $Y,Y'$ are draws from the unmarked ensemble. We omit the 28 constant unmarked ensembles from this statistic because the denominator vanishes.

\begin{table}[htbp]
\centering
\caption{Changes relative to the unmarked forecasts for VFF and the coupled sender at $\lambda=5$ on the main set. Both senders use all 984 units except where indicated in the text.}
\label{tab:rb-feedback}
\footnotesize
\setlength{\tabcolsep}{4pt}
\begin{tabular}{lrr}
\toprule
Measure & VFF & Coupled\\
\midrule
Normalized pooled CRPS change (\%) & +0.31 [+0.23, +0.41] & +7.68 [+4.94, +10.97]\\
CRPS change of the horizon total (\%) & $-0.09$ [$-0.26$, +0.08] & +10.58 [+5.40, +16.20]\\
Median per-unit CRPS change (\%) & +0.39 [+0.31, +0.50] & +3.90 [+2.70, +5.64]\\
10--90\% width ratio, quarters 1--4 & 1.00 / 1.00 / 1.00 / 1.00 & 1.33 / 1.65 / 1.91 / 1.97\\
Relative energy distance (median) & 0.013 [0.011, 0.017] & 0.270 [0.227, 0.318]\\
\bottomrule
\end{tabular}
\end{table}

At $\lambda=5$, feedback increases scale-normalized pooled CRPS by 7.7\% and the CRPS of the horizon total by 10.6\%. By the last quarter, the median ratio of coupled to unmarked interval widths reaches 1.97. With VFF, the pooled increase is 0.31\%, the interval for the change in the horizon-total score includes zero, and the median width ratio is 1.00 in every quarter. VFF also yields a smaller energy distance to the unmarked forecast than the coupled sender on every unit evaluated.

\subsection{Nonce assignment and false positives for fixed owner keys}
\label{app:rb-keys}
Distinct nonces give each release an independent set of band colors and phases in the ideal model, even when the owner keeps the same secret 256-bit key. We assign each release a public 128-bit nonce that is unique under that key by hashing the release identifier. We derive band colors and phases from separate HMAC-SHA256 domains, each bound to the nonce, forecast step, and $\Delta$ (Appendix~\ref{app:proofs}). The verifier generates 4,095 decoy keys independently of the release. Theorem~\ref{prop:size} conditions on the release and averages over key functions. Since distinct inputs produce independent uniform outputs in the ideal model, the false-positive frequency for a fixed key concentrates at or below the nominal level over many independent null evaluations. For HMAC-SHA256, this argument relies on the assumption of pseudorandomness.

To measure variation across fixed keys, we derived 1,024 candidate owner keys from a fresh master key that we never used for watermarking. For each key, we measured the false-positive frequency across all 1,455 unmarked releases from the five sets. We used the same 4,095 decoy keys throughout, with each release retaining its own nonce, band width, and declared digit width. As a reference, $N$ independent trials with nominal probability $p_0=t/4096$ give a standard deviation of $\sqrt{p_0(1-p_0)/N}$ for the observed frequency. We repeated the analysis separately for each of the 26 checkpoints in Appendix~\ref{app:models}, using 199 unmarked releases per checkpoint.

\begin{table}[htbp]
\centering
\caption{False-positive rates for 1,024 fixed owner keys on unmarked releases. Rates are percentages. We report the mean, standard deviation (SD), and 5th and 95th percentiles across keys. For the 26 checkpoints, we report ranges of means and of ratios of observed to binomial SD.}
\label{tab:rb-keys}
\footnotesize
\setlength{\tabcolsep}{3.5pt}
\begin{tabular}{llrrrrr}
\toprule
Releases & Rank & Nominal & Mean & SD across keys & Binomial SD & Keys 5\%--95\%\\
\midrule
Five sets (1,455) & $\le40$ & 0.977 & 0.953 & 0.256 & 0.258 & 0.55--1.43\\
Five sets (1,455) & $\le4$ & 0.098 & 0.093 & 0.082 & 0.082 & 0.00--0.27\\
Main set (984) & $\le40$ & 0.977 & 0.955 & 0.318 & 0.313 & 0.51--1.52\\
26 checkpoints, each (199) & $\le40$ & 0.977 & 0.93--1.01 & \multicolumn{2}{c}{ratio 0.96--1.06} & --\\
26 checkpoints, each (199) & $\le4$ & 0.098 & 0.090--0.111 & \multicolumn{2}{c}{ratio 0.96--1.11} & --\\
\bottomrule
\end{tabular}
\end{table}

Mean false-positive rates are close to the nominal levels, and the variation across keys is close to the binomial reference (Table~\ref{tab:rb-keys}). The null $p$-values $\rho/4096$ are approximately uniform across the 5.3 million key--release pairs from the 26 checkpoints. At $a=0.001$, 0.01, 0.05, 0.1, and 0.5, the observed fractions with $p\le a$ are 0.0010, 0.0097, 0.0494, 0.0990, and 0.4981, respectively.

\subsection{Output-only editing with the same numerical bands}
\label{app:rb-editors}
Editing each value to the nearest green value under the owner key leaves many values vulnerable to rounding or noise. On the main set, 38.7\% of values selected by this \emph{nearest-green editor} lie within one quantum of a band edge, compared with 4.9\% for \vb{}. To isolate the effect of using the model's digit probabilities, we hold the unmarked ensembles, keyed bands and phases, verifier, and nine operations fixed. Both methods edit only the tens and units digits, preserve the declared digit width, and can move each value by at most 99 quanta.

Joint survival improves as we increase the minimum distance between the edited value and the nearest red value. For $m\in\{0,\tfrac1{16},\tfrac18,\tfrac3{16},\tfrac14,\tfrac5{16},\tfrac38,\tfrac12\}$, the editor selects the nearest green value at least $\max(1,\lfloor m\Delta\rfloor)$ quanta from every red value. If no green value meets this margin, it selects a green value as far from red values as the editable range permits. To match the joint survival of \vb{} at $\lambda=5$ on each set, we randomly assign each unit one of two margins. Expected survival, scale-normalized pooled CRPS change, coverage, mean log width ratio, and displacement are linear in the mixing weight. We compute P95 from the mixture distribution of per-unit changes. We select the mixture with the smallest CRPS change among those matching the target survival rate and repeat this selection in each bootstrap draw to obtain paired intervals (Table~\ref{tab:rb-editors}).

\begin{table}[htbp]
\centering
\caption{\vb{} ($\lambda=5$) and output-only editing. CRPS gives the scale-normalized pooled change. Width gives the percentage change in 10--90\% interval width, $100(e^{\bar\ell}-1)$. To obtain $\bar\ell$, we average the log ratio of released to unmarked widths over steps within each unit and then over units. Cov.\ gives the change in coverage in percentage points and Disp.\ the mean displacement per editable value in quanta. The indented rows use the mixture of margins with the smallest CRPS change at \vb{}'s joint survival rate.}
\label{tab:rb-editors}
\footnotesize
\setlength{\tabcolsep}{3.5pt}
\begin{tabular}{llrrrrrr}
\toprule
Set & Insertion & Joint (\%) & CRPS (\%) & P95 (\%) & Width (\%) & Cov.\ (pp) & Disp.\\
\midrule
Main & \vb{} & \rbci{75.9}{[73.1, 78.5]} & \rbci{+0.31}{[+0.23, +0.41]} & 5.91 & $-$0.6 & +0.22 & 14.5\\
 & Nearest-green editor & \rbci{58.0}{[54.5, 61.2]} & \rbci{+0.35}{[+0.29, +0.42]} & 4.46 & $-$14.1 & $-$0.52 & 8.7\\
 & \quad at equal survival & 75.9 & +0.50 & 6.09 & $-$17.0 & $-$0.73 & 12.1\\
\addlinespace[2pt]
Finance/M4 & \vb{} & \rbci{84.9}{[79.2, 89.6]} & \rbci{+0.35}{[+0.15, +0.55]} & 5.54 & +0.4 & +0.78 & 17.2\\
 & Nearest-green editor & \rbci{67.3}{[60.3, 73.4]} & \rbci{+0.39}{[+0.25, +0.53]} & 4.01 & $-$10.4 & $-$0.37 & 9.0\\
 & \quad at equal survival & 84.9 & +0.59 & 5.69 & $-$13.6 & $-$0.30 & 12.7\\
\addlinespace[2pt]
ETT & \vb{} & \rbci{75.0}{[66.7, 82.1]} & \rbci{+0.04}{[$-0.12$, +0.19]} & 6.83 & +1.6 & +0.31 & 14.7\\
 & Nearest-green editor & \rbci{57.1}{[50.0, 64.3]} & \rbci{+0.17}{[+0.07, +0.30]} & 6.39 & $-$11.9 & $-$0.58 & 8.6\\
 & \quad at equal survival & 75.0 & +0.22 & 8.10 & $-$14.4 & $-$0.96 & 12.0\\
\addlinespace[2pt]
LSF4 & \vb{} & \rbci{73.8}{[63.1, 83.3]} & \rbci{+0.32}{[+0.10, +0.56]} & 3.36 & $-$1.2 & $-$0.99 & 14.0\\
 & Nearest-green editor & \rbci{48.8}{[38.1, 59.5]} & \rbci{+0.41}{[+0.24, +0.61]} & 3.01 & $-$9.2 & $-$1.26 & 9.0\\
 & \quad at equal survival & 73.8 & +0.57 & 3.53 & $-$16.1 & $-$1.57 & 12.0\\
\addlinespace[2pt]
Monash/Darts & \vb{} & \rbci{55.8}{[45.0, 66.1]} & \rbci{+0.16}{[$-0.01$, +0.54]} & 4.68 & $-$0.7 & $-$0.54 & 15.2\\
 & Nearest-green editor & \rbci{45.2}{[35.3, 55.4]} & \rbci{+0.20}{[+0.05, +0.52]} & 3.95 & $-$7.3 & $-$0.71 & 8.7\\
 & \quad at equal survival & 55.8 & +0.31 & 5.16 & $-$9.7 & $-$1.01 & 12.1\\
\bottomrule
\end{tabular}
\end{table}

Without a margin, the nearest-green editor has lower joint survival and larger CRPS increases than \vb{} on every set. The survival advantage of \vb{} is 17.9 [15.3, 20.6] percentage points on the main set, 17.6 [12.2, 23.4] on finance/M4, 17.9 [9.5, 26.2] on ETT, 25.0 [15.5, 34.5] on LSF4, and 10.6 [4.3, 16.7] on Monash/Darts.

At matched survival, the editor increases CRPS by an additional 0.18 [0.13, 0.24] percentage points on the main set, 0.24 [0.14, 0.36] on finance/M4, 0.19 [0.02, 0.40] on ETT, 0.25 [0.14, 0.38] on LSF4, and 0.14 [0.05, 0.34] on Monash/Darts. In the same order, the editor narrows the intervals by an additional 16.4 [11.5, 22.7], 14.0 [8.1, 22.1], 16.0 [5.0, 33.1], 14.9 [6.7, 23.4], and 9.0 [2.8, 16.1] percentage points relative to the unmarked widths. Every paired interval for the difference in P95 includes zero. Matching survival at $\lambda=4$ or $\lambda=6$ gives the same ordering, with main-set CRPS differences of 0.21 [0.16, 0.28] and 0.15 [0.09, 0.20] percentage points, respectively.

The editor moves each value less on average (12.0--12.7 quanta compared with 14.0--17.2 for \vb{}), yet the resulting increase in CRPS is larger. It chooses values solely by their location in the keyed bands. \vb{} also uses the forecaster's conditional digit probabilities, keeping interval widths within 1.6\% of the unmarked widths on every set. These results suggest that model-guided sampling helps preserve the forecast distribution compared with the nearest-green editors tested here.

\subsection{Scale normalization and large per-unit changes in CRPS}
\label{app:rb-tails}
Scale normalization changes the main-set estimate of pooled CRPS increase from 0.26\% to 0.31\%. Giving equal weight to each dataset yields 0.34\% (Table~\ref{tab:rb-tails}, with the raw statistic defined in Equation~\ref{eq:utility}). The scale-normalized pooled changes are +0.29\% (ETTh1), +0.30\% (ETTh2), +0.31\% (ETTm1), +0.92\% (ETTm2), +0.11\% (Electricity), +0.29\% (Exchange Rate), +0.28\% (M4 daily), +0.95\% (M4 hourly), +0.07\% (M4 monthly), +0.20\% (M4 quarterly), +0.30\% (M4 weekly), +0.24\% (M4 yearly), +0.39\% (Traffic), and +0.15\% (Weather).

\begin{table}[htbp]
\centering
\caption{CRPS changes at $\lambda=5$. Raw denotes the pooled change in Equation~\ref{eq:utility}. Norm.\ and Macro denote the scale-normalized pooled change and the macro-average across datasets, respectively. We report these three changes as percentages. Max gives the largest absolute change in CRPS across units after dividing each change by the corresponding public scale $s$.}
\label{tab:rb-tails}
\footnotesize
\setlength{\tabcolsep}{3pt}
\resizebox{\linewidth}{!}{%
\begin{tabular}{lrccccrcrr}
\toprule
Set & Raw & Norm. & Macro & Median & P95 & $>2\%$ & $>5\%$ & $>10\%$ & Max\\
\midrule
Main (984) & +0.26 & \rbci{+0.31}{[+0.23, +0.41]} & \rbci{+0.34}{[+0.26, +0.45]} & \rbci{+0.39}{[+0.31, +0.49]} & \rbci{5.9}{[4.4, 7.6]} & 16.2 & \rbci{5.6}{[4.1, 7.1]} & 2.8 & 0.018\\
Finance/M4 (199) & +0.18 & \rbci{+0.35}{[+0.15, +0.55]} & \rbci{+0.52}{[+0.30, +0.74]} & \rbci{+0.46}{[+0.29, +0.67]} & \rbci{5.5}{[3.7, 8.2]} & 18.6 & \rbci{5.5}{[2.2, 9.6]} & 2.0 & 0.007\\
ETT (84) & +0.01 & \rbci{+0.04}{[$-0.12$, +0.19]} & \rbci{+0.09}{[$-0.08$, +0.27]} & \rbci{+0.21}{[$-0.04$, +0.36]} & \rbci{6.8}{[3.0, 11.0]} & 13.1 & \rbci{8.3}{[3.6, 14.3]} & 2.4 & 0.008\\
LSF4 (84) & +0.71 & \rbci{+0.32}{[+0.09, +0.56]} & \rbci{+0.36}{[+0.12, +0.61]} & \rbci{+0.36}{[+0.17, +0.50]} & \rbci{3.4}{[2.6, 4.6]} & 16.7 & \rbci{1.2}{[0.0, 3.6]} & 0.0 & 0.006\\
Monash/Darts (104) & +0.35 & \rbci{+0.16}{[$-0.01$, +0.53]} & \rbci{+0.36}{[+0.07, +0.96]} & \rbci{+0.39}{[+0.17, +0.60]} & \rbci{4.7}{[2.4, 16.3]} & 13.5 & \rbci{4.8}{[0.9, 10.2]} & 3.8 & 0.011\\
\bottomrule
\end{tabular}}
\end{table}

Large relative increases occur mainly in the most accurate unmarked forecasts. When we divide each set into thirds by normalized control CRPS, the most accurate third contains 49 of the 55 main-set units with an increase above 5\% and every such unit in the four confirmation sets (Table~\ref{tab:rb-units}). The 55 main-set units have a median normalized control CRPS of 0.031, compared with 0.141 for the full set, so even a small absolute increase can produce a large relative change. The largest absolute change across all five sets is $0.018s$.

The provider can estimate the relative change in expected CRPS before release by assuming that outcomes follow the unmarked forecast. Let $X$ and $Y$ denote the marked and unmarked ensembles, respectively, with expectations taken over ensemble members. For positive unmarked ensemble dispersion, this estimate is
\begin{equation}
\widehat\Delta=\frac{\sum_h\big(\E|X_h-Y_h|-\tfrac12\E|X_h-X_h'|-\tfrac12\E|Y_h-Y_h'|\big)}{\sum_h\tfrac12\E|Y_h-Y_h'|}.
\end{equation}
On the main set, $\widehat\Delta$ identifies units whose realized CRPS increases exceed 5\% or 10\% with areas under the ROC curve (AUCs) of 0.82 and 0.88, respectively (Table~\ref{tab:rb-units}). To limit these increases, the provider selects the largest $\lambda\in\{5,4,3\}$ for which $\widehat\Delta\le\tau$ and releases the unmarked forecast if no strength qualifies. Evaluating each candidate requires one VFF pass. Detection rates include all 984 releases and count unmarked releases as undetected.

\begin{table}[htbp]
\centering
\caption{Predicting and limiting large increases in CRPS. The upper panel groups units by normalized control CRPS at $\lambda=5$. The top third has the most accurate controls. Shares above 5\% are percentages, ordered from most to least accurate. The $\Delta=10$ column gives the share exceeding 5\% among units at the band-width floor, with the number of units at that floor in parentheses. We report AUCs for thresholds exceeded by at least five units. The lower panel reports the effect of the pre-release rule on all 984 main-set releases, in percent.}
\label{tab:rb-units}
\footnotesize
\setlength{\tabcolsep}{4pt}
\resizebox{\linewidth}{!}{%
\begin{tabular}{lrrcrcc}
\toprule
Set & Units $>5\%$ & In top third & Share $>5\%$ by third & At $\Delta=10$ & AUC, $>5\%$ & AUC, $>10\%$\\
\midrule
Main & 55 & 49 & 14.9 / 1.5 / 0.3 & 29.5 (61) & 0.82 [0.78, 0.87] & 0.88 [0.83, 0.93]\\
Finance/M4 & 11 & 11 & 16.4 / 0.0 / 0.0 & 25.0 (8) & 0.72 [0.59, 0.86] & --\\
ETT & 7 & 7 & 25.0 / 0.0 / 0.0 & 20.0 (10) & 0.71 [0.53, 0.87] & --\\
LSF4 & 1 & 1 & 3.6 / 0.0 / 0.0 & -- (0) & -- & --\\
Monash/Darts & 5 & 5 & 14.3 / 0.0 / 0.0 & 25.0 (4) & 0.95 [0.90, 1.00] & --\\
\bottomrule
\end{tabular}}\\[6pt]
\begin{tabular}{lrrrrrr}
\toprule
Pre-release gate (main set) & Releases marked & Identity & Joint & Norm.\ CRPS & P95 & $>5\%$\\
\midrule
No gate & 100.0 & 99.6 & 75.9 & +0.31 & 5.9 & 5.6\\
$\tau=0.10$ & 92.9 & 92.5 & 68.8 & +0.27 & 3.8 & 3.3\\
$\tau=0.05$ & 85.9 & 85.2 & 61.4 & +0.24 & 2.8 & 2.1\\
\bottomrule
\end{tabular}
\end{table}

\subsection{Value-space methods at matched distortion or survival}
\label{app:rb-matched}
The comparison covers 14 bin widths for WGTD, eight for the method of Ngo et al., eight perturbation budgets for the bounded-noise proxy, and three rewrite rates for HTW on all 984 main-set units (Table~\ref{tab:rb-matched}b and Appendix~\ref{app:comparators-restored}). We use the default \vb{} setting from Section~\ref{sec:mainresults} ($\lambda=5$, band-width cap of 90 quanta) and repeat the comparison for $\lambda=3,4,6,7,8$ to assess sensitivity to steering strength.

All methods use the same nominal false-positive rate of 0.977\%, requiring the owner to rank among the top 40 keys against 4,095 decoys. We evaluated the post-hoc detectors on the unmarked main-set controls using the fixed owner key and 15 fresh keys in turn, for 15,744 evaluations per detector. The pooled digit detector used by HTW and the bounded-noise proxy yielded a false-positive rate of 0.99\%. At $\delta=0.02$, 0.03, and 0.05, the rates were 0.89\%, 0.96\%, and 0.89\% for WGTD and 0.86\%, 0.88\%, and 0.91\% for the detector of Ngo et al., respectively. For \vb{}, the measured rate was 0.95\% (Appendix~\ref{app:rb-keys}).

We compare the highest survival each family can achieve at \vb{}'s distortion and the lowest distortion it can achieve at \vb{}'s joint survival. We measure distortion by either scale-normalized pooled CRPS change or P95. Each family can use a single measured configuration or randomly assign each unit one of two configurations. Since all configurations share the same control scores, expected joint survival and pooled CRPS change are linear in the mixing weight. We take P95 from the mixture distribution of per-unit changes. If every configuration exceeds the target distortion, we credit the family with the survival of its least distorting configuration. We repeat the matching in each of 2,000 bootstrap draws, using the same resampled series clusters across methods to obtain paired intervals.

\begin{table}[htbp]
\centering
\caption{Comparisons with default \vb{} ($\lambda=5$) on 984 main-set units. (a) For each family, the first line gives the highest joint survival at matched distortion or the lowest distortion at matched joint survival, allowing mixtures of two configurations. The second line gives \vb{}'s advantage in survival or the comparator's excess distortion in percentage points, with a paired 95\% bootstrap interval. (b) Results for all configurations. Joint survival, scale-normalized pooled CRPS change, and P95 are percentages.}
\label{tab:rb-matched}
\scriptsize
\setlength{\tabcolsep}{3pt}
\textbf{(a)} Default \vb{} ($\lambda=5$) achieves 75.9\% joint survival at +0.31\% pooled CRPS and 5.91\% P95\\[2pt]
\begin{tabular}{lcccc}
\toprule
Family (configurations) & Joint at fixed CRPS & CRPS at fixed survival & Joint at fixed P95 & P95 at fixed survival\\
\midrule
WGTD (14) & \rbci{44.1}{+31.9 [+24.9, +41.7]} & \rbci{+1.03}{+0.72 [+0.54, +0.88]} & \rbci{51.8}{+24.1 [+18.0, +31.5]} & \rbci{11.7}{+5.8 [+3.4, +8.8]}\\
Ngo et al. (8) & \rbci{52.4}{+23.5 [+13.6, +31.6]} & \rbci{+0.76}{+0.45 [+0.28, +0.64]} & \rbci{55.9}{+20.0 [+14.2, +27.4]} & \rbci{12.2}{+6.3 [+3.6, +8.4]}\\
Bounded noise (8) & \rbci{34.7}{+41.2 [+33.4, +48.3]} & \rbci{+1.47}{+1.15 [+0.95, +1.62]} & \rbci{49.0}{+26.9 [+20.9, +36.7]} & \rbci{16.2}{+10.3 [+7.6, +15.8]}\\
HTW (3) & \rbci{9.2}{+66.7 [+63.4, +69.7]} & \rbci{+9.69}{+9.37 [+7.78, +11.30]} & \rbci{5.2}{+70.7 [+67.7, +73.6]} & \rbci{143.9}{+137.9 [+103.6, +199.6]}\\
\bottomrule
\end{tabular}\\[6pt]
\textbf{(b)} All measured configurations on the main set\\[2pt]
\begin{tabular}{llrrr@{\hspace{14pt}}llrrr}
\toprule
Family & Config. & Joint & CRPS & P95 & Family & Config. & Joint & CRPS & P95\\
\midrule
WGTD & $\delta$\,0.01 & 19.4 & +0.11 & 1.9 & Ngo et al. & $\delta$\,0.01 & 18.7 & +0.08 & 1.6\\
 & $\delta$\,0.0125 & 25.1 & +0.18 & 2.2 &  & $\delta$\,0.015 & 32.5 & +0.16 & 2.8\\
 & $\delta$\,0.015 & 34.0 & +0.25 & 3.3 &  & $\delta$\,0.02 & 46.2 & +0.22 & 4.0\\
 & $\delta$\,0.0175 & 42.1 & +0.29 & 4.4 &  & $\delta$\,0.025 & 54.5 & +0.41 & 6.7\\
 & $\delta$\,0.02 & 48.0 & +0.36 & 5.1 &  & $\delta$\,0.03 & 64.4 & +0.49 & 8.3\\
 & $\delta$\,0.025 & 56.0 & +0.61 & 7.8 &  & $\delta$\,0.04 & 78.5 & +0.82 & 12.5\\
 & $\delta$\,0.03 & 63.6 & +0.75 & 9.4 &  & $\delta$\,0.05 & 87.7 & +1.41 & 16.7\\
 & $\delta$\,0.035 & 74.2 & +0.97 & 10.8 &  & $\delta$\,0.06 & 93.7 & +1.92 & 24.5\\
 & $\delta$\,0.04 & 79.1 & +1.14 & 13.3 & Bounded noise & $\epsilon$\,0.01 & 8.4 & +0.04 & 0.5\\
 & $\delta$\,0.045 & 84.6 & +1.36 & 15.2 &  & $\epsilon$\,0.02 & 17.0 & +0.11 & 1.1\\
 & $\delta$\,0.05 & 89.7 & +1.82 & 22.0 &  & $\epsilon$\,0.03 & 25.5 & +0.19 & 2.1\\
 & $\delta$\,0.06 & 93.7 & +2.37 & 27.6 &  & $\epsilon$\,0.05 & 48.7 & +0.50 & 5.6\\
 & $\delta$\,0.07 & 96.8 & +2.93 & 30.4 &  & $\epsilon$\,0.07 & 63.9 & +0.86 & 9.0\\
 & $\delta$\,0.08 & 97.3 & +4.06 & 44.4 &  & $\epsilon$\,0.10 & 76.8 & +1.51 & 16.4\\
HTW & $r$\,0.1 & 5.2 & $-$0.25 & 8.3 &  & $\epsilon$\,0.15 & 84.5 & +3.23 & 36.5\\
 & $r$\,0.5 & 87.0 & +11.24 & 162.8 &  & $\epsilon$\,0.2 & 86.6 & +4.84 & 52.7\\
 & $r$\,1.0 & 98.2 & +53.75 & 677.0 & & & & &\\
\bottomrule
\end{tabular}
\end{table}

\begin{table}[htbp]
\centering
\caption{Joint survival at matched distortion across (a) steering strengths on the main set and (b) three confirmation sets with two to four configurations per family. The first line for each comparator gives its highest joint survival (\%) at \vb{}'s scale-normalized pooled CRPS change or, in (b), P95. The second line gives \vb{}'s lead in percentage points with a paired 95\% interval. The \vb{} column in (b) gives joint survival and the matching target. Dashes indicate unavailable runs.}
\label{tab:rb-matched-tail}
\scriptsize
\setlength{\tabcolsep}{3pt}
\textbf{(a)} Main set across steering strengths\\[2pt]
\begin{tabular}{lrrcccc}
\toprule
$\lambda$ & \vb{} joint & \vb{} CRPS & WGTD & Ngo et al. & Bounded noise & HTW\\
\midrule
3 & 60.8 & +0.16 & \rbci{25.3}{+35.5 [+26.3, +41.4]} & \rbci{34.0}{+26.7 [+14.2, +38.2]} & \rbci{22.2}{+38.5 [+33.5, +43.4]} & \rbci{8.1}{+52.7 [+48.8, +56.4]}\\
4 & 72.0 & +0.24 & \rbci{35.1}{+36.8 [+26.7, +46.0]} & \rbci{47.2}{+24.8 [+17.5, +39.0]} & \rbci{28.9}{+43.1 [+36.8, +48.9]} & \rbci{8.7}{+63.3 [+59.8, +66.4]}\\
5 & 75.9 & +0.31 & \rbci{44.1}{+31.9 [+24.9, +41.7]} & \rbci{52.4}{+23.5 [+13.6, +31.6]} & \rbci{34.7}{+41.2 [+33.4, +48.3]} & \rbci{9.2}{+66.7 [+63.4, +69.7]}\\
6 & 77.3 & +0.37 & \rbci{48.5}{+28.8 [+23.6, +36.8]} & \rbci{56.4}{+20.9 [+11.0, +28.2]} & \rbci{39.1}{+38.2 [+29.2, +46.5]} & \rbci{9.6}{+67.7 [+64.3, +70.6]}\\
7 & 77.5 & +0.41 & \rbci{50.0}{+27.5 [+22.0, +33.8]} & \rbci{58.8}{+18.7 [+9.8, +26.2]} & \rbci{41.8}{+35.8 [+27.2, +44.2]} & \rbci{9.9}{+67.7 [+64.4, +70.5]}\\
8 & 77.5 & +0.43 & \rbci{51.0}{+26.5 [+20.8, +32.4]} & \rbci{60.4}{+17.2 [+8.8, +25.0]} & \rbci{43.5}{+34.1 [+26.0, +42.8]} & \rbci{10.0}{+67.5 [+64.2, +70.4]}\\
\bottomrule
\end{tabular}\\[6pt]
\textbf{(b)} Confirmation sets at the default $\lambda=5$\\[2pt]
\begin{tabular}{llccccc}
\toprule
Set & Matched on & \vb{} & WGTD & Ngo et al. & Bounded noise & HTW\\
\midrule
Finance/M4 & CRPS & \rbci{84.9}{at +0.35} & \rbci{52.4}{+32.5 [+19.3, +51.8]} & -- & \rbci{38.1}{+46.9 [+32.9, +58.6]} & \rbci{11.0}{+74.0 [+67.2, +79.5]}\\
 & P95 & \rbci{84.9}{at P95 5.54} & \rbci{63.4}{+21.5 [+7.3, +31.2]} & -- & \rbci{52.7}{+32.2 [+22.2, +47.9]} & \rbci{8.5}{+76.4 [+69.9, +81.5]}\\
\addlinespace[2pt]
ETT & CRPS & \rbci{75.0}{at +0.04} & \rbci{20.2}{+54.8 [+8.3, +63.1]} & \rbci{59.5}{+15.5 [+4.8, +41.7]} & \rbci{15.4}{+59.6 [+20.6, +72.6]} & \rbci{42.0}{+33.0 [$-$9.1, +69.1]}\\
 & P95 & \rbci{75.0}{at P95 6.83} & \rbci{63.2}{+11.8 [+2.1, +41.2]} & \rbci{59.5}{+15.5 [+4.8, +36.9]} & \rbci{51.8}{+23.2 [+7.3, +41.9]} & \rbci{17.8}{+57.2 [+47.8, +69.1]}\\
\addlinespace[2pt]
LSF4 & CRPS & \rbci{73.8}{at +0.32} & \rbci{40.0}{+33.8 [+19.2, +58.3]} & \rbci{44.9}{+28.9 [+9.5, +40.8]} & \rbci{25.3}{+48.6 [+31.7, +65.2]} & \rbci{6.3}{+67.5 [+53.5, +75.7]}\\
 & P95 & \rbci{73.8}{at P95 3.36} & \rbci{39.4}{+34.4 [+12.0, +45.1]} & \rbci{47.1}{+26.7 [+7.1, +39.9]} & \rbci{29.6}{+44.2 [+29.3, +58.1]} & \rbci{6.6}{+67.2 [+55.6, +76.8]}\\
\bottomrule
\end{tabular}
\end{table}

On the main set, \vb{} leads the comparator families in joint survival by 23.5--66.7 percentage points at matched pooled CRPS change and by 20.0--70.7 points at matched P95. To match \vb{}'s joint survival, the comparators require 2.4--31 times its CRPS change and 2.0--24 times its P95. All paired intervals exclude zero (Table~\ref{tab:rb-matched}a). At higher distortion, WGTD reaches 89.7\% survival with a 1.82\% increase in scale-normalized pooled CRPS (Table~\ref{tab:rb-matched}b). The ordering at matched CRPS holds at every tested strength, with the smallest advantage of 17.2 percentage points over Ngo et al.\ at $\lambda=8$ (Table~\ref{tab:rb-matched-tail}a). All point estimates on the three confirmation sets favor \vb{}, although the paired interval for HTW on ETT includes zero at matched pooled CRPS change (Table~\ref{tab:rb-matched-tail}b).

\subsection{Steering strength under a per-unit CRPS constraint}
\label{app:rb-constraint}
The largest tested strength that keeps the 95th percentile of per-unit CRPS increases at or below 5\% on the main set is $\lambda=4$ (Table~\ref{tab:rb-constraint}a). This constraint distinguishes among strengths that all meet the pooled CRPS criterion in Appendix~\ref{app:ablation-details} (Table~\ref{tab:lambda-robust}). Applying $\lambda=4$ unchanged to the four confirmation sets yields P95 values of 2.7--4.3\%, all below the threshold (Table~\ref{tab:rb-constraint}b). Selecting the strength separately on each set would give $\lambda=4$ on finance/M4 and ETT and $\lambda=5$ on LSF4 and Monash/Darts. The largest strengths tested were 8 on the main set, 6 on ETT, and 5 elsewhere.

\begin{table}[htbp]
\centering
\caption{(a) Joint survival and the upper tail of CRPS changes across steering strengths on the main set. (b) Detection and forecast quality when we select the largest strength with P95 $\le5\%$ on the main set and transfer it to the confirmation sets. Identity detection is a proportion. All other rates and changes are percentages.}
\label{tab:rb-constraint}
\footnotesize
\setlength{\tabcolsep}{3.5pt}
\begin{tabular}{lrrrrr}
\toprule
\multicolumn{6}{l}{\textbf{(a)} Main set}\\
$\lambda$ & Joint & Norm.\ CRPS & P95 & $>2\%$ & $>5\%$\\
\midrule
3 & 60.8 & +0.16 [+0.11, +0.21] & 2.7 [2.3, 3.2] & 8.1 [6.5, 9.8] & 2.2 [1.3, 3.2]\\
4 & 72.0 & +0.24 [+0.17, +0.31] & 4.2 [3.4, 5.0] & 12.4 [10.2, 14.7] & 3.9 [2.7, 5.1]\\
5 & 75.9 & +0.31 [+0.23, +0.41] & 5.9 [4.4, 7.6] & 16.2 [13.8, 18.5] & 5.6 [4.1, 7.1]\\
6 & 77.3 & +0.37 [+0.28, +0.48] & 6.4 [5.1, 8.6] & 18.8 [16.3, 21.5] & 6.8 [5.3, 8.6]\\
7 & 77.5 & +0.41 [+0.30, +0.53] & 6.6 [5.3, 9.2] & 19.1 [16.5, 21.8] & 7.3 [5.7, 9.0]\\
8 & 77.5 & +0.43 [+0.32, +0.55] & 7.0 [5.6, 9.8] & 19.9 [17.2, 22.8] & 7.3 [5.6, 9.1]\\
\midrule
\multicolumn{6}{l}{\textbf{(b)} Strength selected on the main set}\\
Set & $\lambda$ & Identity & Joint & Norm.\ CRPS & P95\\
\midrule
Main (selection) & 4 & 0.986 & 72.0 & +0.24 & 4.2\\
Finance/M4 & 4 & 1.000 & 83.4 & +0.30 & 4.3\\
ETT & 4 & 0.881 & 65.5 & $-0.01$ & 2.7\\
LSF4 & 4 & 0.976 & 64.3 & +0.23 & 2.7\\
Monash/Darts & 4 & 0.981 & 51.0 & +0.15 & 3.2\\
\bottomrule
\end{tabular}
\end{table}

\subsection{A wider editing range on Traffic}
\label{app:rb-traffic}
Expanding the editable range on Traffic raises joint survival from 45.8\% to 80.6\% and the increase in scale-normalized pooled CRPS from 0.39\% to 1.05\% (Table~\ref{tab:rb-traffic}). The rounding grid on Traffic is often wider than the default 90-quantum band cap (Appendix~\ref{app:distributions}). We raise the cap to 300 quanta and steer the hundreds digit at half strength whenever the band width exceeds 99 quanta, keeping $\lambda=5$ and the same controls, keys, and verifier. On units where the hundreds digit is editable, the displacement bound in Proposition~\ref{prop:vff-distortion} increases from 99 to 999 quanta. Table~\ref{tab:cap-restored} examines this tradeoff on other sets.

\begin{table}[htbp]
\centering
\caption{Default and expanded editing ranges at $\lambda=5$ on Traffic and the full main set. Detection rates are proportions. $Q_{.5}$ denotes detection after rounding at $0.5\sigma$. We report the percentage change in scale-normalized pooled CRPS relative to the unmarked forecasts.}
\label{tab:rb-traffic}
\small
\setlength{\tabcolsep}{4pt}
\begin{tabular}{llrrrr}
\toprule
Units & Band cap / hundreds digit & Identity & $Q_{.5}$ & Joint & Norm.\ CRPS\\
\midrule
Traffic (72) & 90 / not edited & 0.986 & 0.458 & 0.458 & +0.39\\
Traffic (72) & 300 / half strength & 0.972 & 0.806 & 0.806 & +1.05\\
Main set (984) & 90 / not edited & 0.996 & 0.761 & 0.759 & +0.31\\
Main set (984) & 300 / half strength & 0.994 & 0.859 & 0.858 & +0.76\\
\bottomrule
\end{tabular}
\end{table}

\subsection{Scale recovery after affine unit changes}
\label{app:rb-rescale}
To handle positive affine changes $x'=\alpha x+\beta$ ($\alpha>0$) beyond the decimal shifts in Appendix~\ref{app:scale}, the provider can publish two anchors per forecast step. These are the median $m_h$ and the 10--90\% spread $w_h$ across the released rows. The verifier recomputes the corresponding anchors $m'_h,w'_h$ at the retained original steps $\mathcal H'$ and estimates
\[
\hat\alpha=\frac{\sum_{h} w'_h w_h}{\sum_{h} w_h^2},
\qquad
\hat\beta=\operatorname{median}_{h\in\mathcal H'}(m'_h-\hat\alpha m_h).
\]
The sums include retained steps with $w_h>0$. For a constant release, we set $\hat\alpha=1$. The verifier applies the original test to $(x'-\hat\beta)/\hat\alpha$. Under the null, the anchors come from the same unmarked release, so the recovered values remain independent of the key functions and Theorem~\ref{prop:size} applies.

\begin{table}[htbp]
\centering
\caption{Detection rates (rank $\le40$) after positive affine unit changes on the 984 main-set units. We compare the original verifier with a verifier that first recovers the original scale from the published anchors. Rates are proportions.}
\label{tab:rb-rescale}
\small
\setlength{\tabcolsep}{4pt}
\begin{tabular}{lrr}
\toprule
Unit change & Plain verifier & Anchored inversion\\
\midrule
$^\circ$C$\to{}^\circ$F ($1.8x+32$) & 0.000 & 0.996\\
ft$\to$m ($0.3048x$) & 0.009 & 0.996\\
kWh$\to$MJ ($3.6x$) & 0.016 & 0.996\\
$2.54x-7$ & 0.010 & 0.996\\
$z$-score standardization & 0.003 & 0.996\\
Min--max scaling & 0.004 & 0.996\\
\bottomrule
\end{tabular}
\end{table}

For every transformation tested, the anchors restore the 99.6\% detection rate observed before transformation (Table~\ref{tab:rb-rescale}). On unmarked controls, both verifiers yield 18 false positives in 984 tests with the fixed owner key and 77 in 6,888 tests (1.12\%) with seven fresh keys. For comparison, Table~\ref{tab:family-null-restored} reports 83 in 7,872 tests (1.05\%) with eight fresh keys.

\subsection{Verification under unissued nonces}
\label{app:rb-nonce}
Evidence from a marked release does not carry over to a fresh nonce in our tests. A party without the owner key could republish a marked release under a nonce the owner never issued. In the ideal model, the owner's key functions at this nonce are independent of what the copier has observed. We tested each of the 984 marked main-set releases under eight distinct unissued nonces, keeping all values and other public metadata unchanged. For each of the 7,872 nonces, we ranked the owner key against 4,095 decoys (Table~\ref{tab:rb-nonce}). At rank $\le40$, changing the nonce reduces detection from 99.6\% to 0.95\%, close to the nominal single-test false-positive rate of 0.98\%. At rank $\le4$, the observed rate under unissued nonces is 0.01\%, below the nominal 0.10\%.

\begin{table}[htbp]
\centering
\caption{Detection rates (\%) for 984 marked releases under their original nonces and under eight unissued nonces per release (7,872 tests).}
\label{tab:rb-nonce}
\small
\setlength{\tabcolsep}{5pt}
\begin{tabular}{lrr}
\toprule
Nonce & Rank $\le40$ & Rank $\le4$\\
\midrule
Issued & 99.6 & 98.8\\
Unissued & 0.95 & 0.01\\
Nominal null level & 0.98 & 0.10\\
\bottomrule
\end{tabular}
\end{table}

\subsection{Time-series foundation models}
\label{app:rb-tsfm}
The same numerical bands and rank test apply to forecasts generated from value bins or quantiles. We adapt only the sender to each output format, retaining the serializer, quantum, band and phase construction, owner key, decoys, verifier, and nine reuse operations from the main evaluation. Each release has a distinct nonce.

Chronos-T5 \citep{ansari2024chronos} applies mean scaling to the context and uses an encoder--decoder transformer to sample each future value from 4,093 value bins. We draw 64 unmarked paths using the default sampler. As in VFF, we teacher-force each unmarked path through the decoder so that marked values never enter the prediction history. At each step, we restrict the conditional distribution to a block of bins around the unmarked value. We add $\lambda(2g-1)$ to each bin's logit, where $g$ indicates that the bin value lies in a green band under the owner key. We then sample with Chronos's temperature and top-$k$ settings.

TimesFM \citep{das2024timesfm} returns quantiles at each forecast step. We linearly interpolate the reported quantiles from the 10th to the 90th percentile and construct 64 unmarked paths at stratified quantile levels. To sample each published value, we restrict this predictive distribution to a block of quanta around the unmarked value and apply the same tilt to its log weights.

Chronos samples at temperature 1 from bins that can be wider than the serializer quantum, while TimesFM provides a continuous distribution through interpolated quantiles. We therefore choose the editable block, band width, and steering strength separately for each family on the main set (Table~\ref{tab:rb-tsfm-variants}). Our reference is default \vb{} with LLMTIME (75.9\% joint survival and a 0.31\% increase in scale-normalized pooled CRPS). The \emph{matched-cost} setting maximizes joint survival subject to a CRPS increase of at most 0.5\% and P95 at most 10\%. The \emph{matched-robustness} setting minimizes the CRPS increase subject to joint survival of at least 75.9\%. We apply both settings unchanged across model sizes and to the eligible models on Fresh-2026 (Appendix~\ref{app:rb-fresh} and Table~\ref{tab:rb-tsfm}).

\begin{table}[htbp]
\centering
\caption{\vb{} on time-series foundation models, with the default LLMTIME setting for reference. All entries are percentages. Id.\ and Joint use rank $\le40$. Null gives the false-positive rate for eight fresh keys on unmarked forecasts (nominal 0.98\%). CRPS gives the scale-normalized pooled change. Width summarizes changes in 10--90\% interval widths using mean log ratios. We omit TimesFM 3.0 from Fresh-2026 because it was released during the observation period.}
\label{tab:rb-tsfm}
\scriptsize
\setlength{\tabcolsep}{2.6pt}
\begin{tabular}{lrrrrrrrrrrrr}
\toprule
 & \multicolumn{6}{c}{Main set (984 units)} & \multicolumn{6}{c}{Fresh-2026 (1,488 units)}\\
\cmidrule(lr){2-7}\cmidrule(lr){8-13}
Forecaster & Id. & Joint & Null & CRPS & P95 & Width & Id. & Joint & Null & CRPS & P95 & Width\\
\midrule
\multicolumn{13}{l}{\textit{LLMTIME (Qwen2.5-3B), default setting}}\\
\quad Qwen2.5-3B & 99.6 & 75.9 & 1.05 & +0.31 & 5.9 & -0.6 & 99.5 & 70.5 & 0.92 & +0.25 & 3.7 & -2.5\\
\multicolumn{13}{l}{\textit{Chronos-T5, matched cost}}\\
\quad small (46M) & 95.3 & 49.2 & 0.90 & +0.47 & 4.7 & -0.2 & 90.3 & 39.0 & 0.86 & +0.51 & 3.6 & -0.3\\
\quad base (200M) & 93.6 & 48.1 & 0.94 & +0.47 & 5.8 & -0.4 & 90.1 & 38.7 & 0.96 & +0.51 & 3.3 & -0.2\\
\quad large (710M) & 94.5 & 46.7 & 0.84 & +0.49 & 5.5 & -0.2 & 90.3 & 38.9 & 0.78 & +0.53 & 3.4 & -0.2\\
\multicolumn{13}{l}{\textit{Chronos-T5, matched robustness}}\\
\quad small (46M) & 92.4 & 79.4 & 0.98 & +0.95 & 10.3 & -0.3 & 89.6 & 75.4 & 0.96 & +0.87 & 7.4 & -0.4\\
\quad base (200M) & 92.6 & 78.4 & 1.06 & +1.02 & 11.3 & -0.5 & 88.8 & 74.9 & 1.00 & +0.90 & 7.8 & -0.4\\
\quad large (710M) & 93.0 & 78.4 & 1.15 & +1.07 & 11.6 & -0.2 & 89.4 & 74.7 & 0.77 & +1.04 & 8.0 & -0.4\\
\multicolumn{13}{l}{\textit{TimesFM, matched cost}}\\
\quad 2.5 (200M) & 99.9 & 63.0 & 1.04 & +0.42 & 2.9 & -1.0 & 100.0 & 67.6 & 0.92 & +0.50 & 2.8 & -1.0\\
\quad 3.0 & 99.6 & 61.0 & 1.12 & +0.37 & 2.7 & -1.0 & \multicolumn{6}{c}{Released during data collection}\\
\multicolumn{13}{l}{\textit{TimesFM, matched robustness}}\\
\quad 2.5 (200M) & 100.0 & 80.1 & 1.04 & +0.74 & 4.6 & -1.5 & 100.0 & 82.2 & 0.92 & +0.88 & 4.7 & -1.7\\
\quad 3.0 & 99.8 & 77.6 & 1.12 & +0.66 & 4.2 & -1.6 & \multicolumn{6}{c}{Released during data collection}\\
\bottomrule
\end{tabular}
\end{table}

At matched robustness on the main set, Chronos-T5 achieves 92.4--93.0\% identity detection and 78.4--79.4\% joint survival with CRPS increases of 0.95--1.07\%. The corresponding ranges for TimesFM are 99.8--100\%, 77.6--80.1\%, and 0.66--0.74\%. At matched cost, identity detection ranges from 93.6\% to 99.9\% across both families. Joint survival is 46.7--49.2\% for Chronos-T5 and 61.0--63.0\% for TimesFM. Across both model families and evaluation sets, the two selected settings change interval widths by at most 1.7\%, and false-positive rates range from 0.77\% to 1.15\% at a nominal level of 0.98\%.

On Fresh-2026, identity detection for Chronos-T5 drops by about 3--5 percentage points (Table~\ref{tab:rb-tsfm}). The largest loss occurs for surface pressure, where the series level is high relative to its variation. After mean scaling, a bin can span more than the entire forecast spread. The 64 unmarked paths then contain only a few distinct values per step, leaving little choice for watermark insertion. At matched robustness, identity detection is 26.4\% on surface pressure and 96.2\% on the other ten datasets.

\begin{table}[htbp]
\centering
\caption{All configurations evaluated on the main set for Chronos-T5 large and TimesFM. Block gives the editable range in quanta ($100q$ or a multiple of $\Delta$). Chronos aligns the range to bins, with a minimum of four or eight bins where indicated. Ratio is the multiplier in Equation~\ref{eq:bandwidth}. The $\Delta$ range gives the floor and cap in quanta. A star raises the floor to at least the Chronos bin spacing. The labels \emph{cost} and \emph{robust.} identify the settings in Table~\ref{tab:rb-tsfm}.}
\label{tab:rb-tsfm-variants}
\scriptsize
\setlength{\tabcolsep}{3pt}
\begin{tabular}{lllllrrrrr}
\toprule
Config. & Block & Ratio & $\Delta$ range & $\lambda$ & Id. & Joint & CRPS & P95 & Width\\
\midrule
\multicolumn{10}{l}{\textit{Chronos-T5 large}}\\
default & 100 q & 0.4 & [10, 90] & 5 & 89.5 & 65.5 & +0.58 & 17.1 & -0.1\\
s1 & 4$\Delta$ & 0.4 & [10$^*$, --] & 5 & 97.8 & 93.5 & +3.55 & 37.3 & -0.6\\
s2 & 4$\Delta$ & 0.4 & [10$^*$, --] & 3 & 96.1 & 86.6 & +1.86 & 18.9 & -0.3\\
s3 & 4$\Delta$ & 0.4 & [2$^*$, --] & 5 & 97.7 & 93.4 & +3.54 & 36.3 & -0.6\\
s4 & 4$\Delta$ & 0.4 & [2$^*$, --] & 3 & 96.1 & 86.6 & +1.86 & 19.2 & -0.3\\
s5 & 4$\Delta$ & 0.6 & [10$^*$, --] & 5 & 97.7 & 92.3 & +4.88 & 50.1 & -0.7\\
s6 & 4$\Delta$ & 0.6 & [2$^*$, --] & 3 & 94.7 & 84.8 & +2.29 & 24.9 & -0.1\\
s7 (robust.) & 4$\Delta$ & 0.4 & [2$^*$, --] & 2 & 93.0 & 78.4 & +1.07 & 11.6 & -0.2\\
s8 & 2$\Delta$ & 0.4 & [2$^*$, --] & 3 & 95.4 & 78.9 & +1.14 & 12.3 & -0.3\\
s9 & 2$\Delta$ & 0.4 & [2$^*$, --] & 5 & 97.0 & 84.7 & +1.91 & 22.5 & -0.5\\
s10 & 2$\Delta$ & 0.4 & [10$^*$, --] & 3 & 95.4 & 79.0 & +1.14 & 12.3 & -0.2\\
s11 & 100 q & 0.4 & [2$^*$, 90] & 3 & 88.2 & 62.1 & +0.43 & 11.4 & -0.2\\
s12 & 100 q & 0.4 & [10, 90] & 3 & 88.2 & 62.1 & +0.43 & 11.0 & -0.2\\
s13 & 100 q/4 bins & 0.4 & [10$^*$, 90] & 5 & 97.8 & 73.0 & +1.52 & 21.0 & +0.0\\
s14 & 100 q/4 bins & 0.4 & [10$^*$, 90] & 3 & 96.0 & 68.6 & +1.04 & 13.1 & -0.1\\
s15 & 100 q/8 bins & 0.4 & [10$^*$, 90] & 3 & 96.6 & 73.5 & +1.21 & 14.7 & -0.1\\
s16 & 2$\Delta$ & 0.2 & [10$^*$, --] & 3 & 96.5 & 52.1 & +0.81 & 9.7 & -0.3\\
s17 (cost) & 2$\Delta$ & 0.2 & [10$^*$, --] & 2 & 94.5 & 46.7 & +0.49 & 5.5 & -0.2\\
s18 & 2$\Delta$ & 0.4 & [10$^*$, --] & 2 & 91.0 & 70.8 & +0.67 & 7.7 & -0.2\\
s19 & 2$\Delta$ & 0.2 & [2$^*$, 45] & 2 & 95.9 & 42.9 & +0.53 & 6.0 & -0.2\\
\multicolumn{10}{l}{\textit{TimesFM 2.5}}\\
t1 & 4$\Delta$ & 0.4 & [2, --] & 3 & 100.0 & 99.0 & +2.65 & 14.7 & -5.9\\
t2 & 4$\Delta$ & 0.4 & [2, --] & 5 & 100.0 & 99.2 & +2.75 & 15.3 & -6.2\\
t3 & 4$\Delta$ & 0.4 & [10, --] & 3 & 99.9 & 98.8 & +2.66 & 15.0 & -6.1\\
t4 & 4$\Delta$ & 0.4 & [10, --] & 5 & 99.9 & 99.0 & +2.76 & 15.6 & -6.4\\
t5 & 4$\Delta$ & 0.4 & [2, 90] & 2 & 100.0 & 97.9 & +2.08 & 12.6 & -5.0\\
t6 & 4$\Delta$ & 0.4 & [2, 90] & 1 & 99.8 & 92.6 & +1.08 & 6.7 & -3.0\\
t7 (robust.) & 4$\Delta$ & 0.2 & [2, 45] & 2 & 100.0 & 80.1 & +0.74 & 4.6 & -1.5\\
t8 (cost) & 4$\Delta$ & 0.2 & [2, 45] & 1 & 99.9 & 63.0 & +0.42 & 2.9 & -1.0\\
t9 & 100 q & 0.4 & [10, 90] & 3 & 99.9 & 83.6 & +0.77 & 12.0 & -3.3\\
t10 & 100 q & 0.4 & [10, 90] & 5 & 99.9 & 84.3 & +0.80 & 12.3 & -3.5\\
t11 & 2$\Delta$ & 0.4 & [10, 90] & 2 & 99.9 & 91.3 & +0.77 & 5.8 & -1.8\\
t12 & 2$\Delta$ & 0.4 & [10, 90] & 3 & 99.9 & 93.0 & +0.92 & 6.7 & -2.2\\
\multicolumn{10}{l}{\textit{TimesFM 3.0}}\\
t1 & 4$\Delta$ & 0.4 & [2, --] & 3 & 99.7 & 98.8 & +2.57 & 14.8 & -6.2\\
t2 & 4$\Delta$ & 0.4 & [2, --] & 5 & 99.7 & 98.8 & +2.68 & 15.3 & -6.4\\
t3 & 4$\Delta$ & 0.4 & [10, --] & 3 & 99.7 & 98.8 & +2.58 & 15.2 & -6.4\\
t4 & 4$\Delta$ & 0.4 & [10, --] & 5 & 99.7 & 98.8 & +2.69 & 16.0 & -6.7\\
t5 & 4$\Delta$ & 0.4 & [2, 90] & 2 & 99.7 & 97.1 & +1.85 & 11.5 & -5.0\\
t6 & 4$\Delta$ & 0.4 & [2, 90] & 1 & 99.2 & 91.1 & +0.93 & 6.3 & -3.0\\
t7 (robust.) & 4$\Delta$ & 0.2 & [2, 45] & 2 & 99.8 & 77.6 & +0.66 & 4.2 & -1.6\\
t8 (cost) & 4$\Delta$ & 0.2 & [2, 45] & 1 & 99.6 & 61.0 & +0.37 & 2.7 & -1.0\\
t9 & 100 q & 0.4 & [10, 90] & 3 & 99.4 & 80.4 & +0.69 & 10.1 & -3.7\\
t10 & 100 q & 0.4 & [10, 90] & 5 & 99.4 & 80.8 & +0.72 & 10.4 & -3.9\\
t11 & 2$\Delta$ & 0.4 & [10, 90] & 2 & 99.4 & 89.2 & +0.71 & 5.0 & -1.8\\
t12 & 2$\Delta$ & 0.4 & [10, 90] & 3 & 99.6 & 90.9 & +0.84 & 6.2 & -2.1\\
\bottomrule
\end{tabular}
\end{table}

\clearpage
\subsection{Fresh-2026 evaluation on observations recorded after model release}
\label{app:rb-fresh}
A held-out test period can still overlap with pretraining data. Financial benchmarks often reserve a separate period of market data to evaluate factors selected through repeated backtests \citep{deng2026search,deng2026autoalphabench}. A pretrained model may have encountered those observations even if they were hidden during selection. If memorization concentrates the forecast around a few values, the sender may have fewer bands to choose from (Theorem~\ref{prop:tilt}). Related approaches to reducing overlap include masking dates and stock identifiers in historical data, as in KTD-Fin \citep{zhu2026ktdfin}, and recomputing answers from current sources at evaluation time, as in LiveSearch \citep{wang2026livesearch}.

In Fresh-2026, both the context and forecast targets postdate every model evaluated on the set. All observations fall between July 1 and November 10, 2026 (UTC), after the release of Qwen2.5-3B-Instruct, Chronos-T5, and TimesFM 2.5. We exclude TimesFM 3.0 because its August 24, 2026 release falls within the observation period.

Fresh-2026 contains 1,488 units from 343 series across 11 datasets and six domains (Table~\ref{tab:rb-fresh}). We selected the series using fixed rules before running any model. As in the main evaluation, each window contains $2H$ context observations and $H$ future observations, with $H\in\{24,64,128\}$. Using a fixed seed, we drew 48 units per dataset and horizon from windows spaced $3H$ steps apart. The daily financial series span about 90 business days, so we use only $H=24$ for these series. We apply the default LLMTIME configuration of \vb{} without further tuning.

\begin{table}[htbp]
\centering
\caption{Fresh-2026 results for default \vb{} with Qwen2.5-3B-Instruct ($\lambda=5$). Identity detection and joint survival at rank $\le40$ and scale-normalized pooled CRPS changes are percentages. Data come from the Open-Meteo historical weather and air-quality APIs \citep{openmeteo}, USGS instantaneous values \citep{usgsnwis}, NOAA CO-OPS \citep{noaacoops}, the Carbon Intensity API \citep{carbonintensity}, and FRED \citep{freddata}.}
\label{tab:rb-fresh}
\scriptsize
\setlength{\tabcolsep}{2.5pt}
\begin{tabular}{@{}l>{\raggedright\arraybackslash}p{.27\linewidth}lrlrrrr@{}}
\toprule
Dataset & Content & Source & Series & $H$ & Units & Id. & Joint & CRPS\\
\midrule
om\_temperature & Air temperature, 32 cities & Open-Meteo & 32 & 24, 64, 128 & 144 & 99.3 & 72.2 & +0.30\\
om\_humidity & Relative humidity, 32 cities & Open-Meteo & 32 & 24, 64, 128 & 144 & 100.0 & 73.6 & +0.34\\
om\_pressure & Surface pressure, 32 cities & Open-Meteo & 31 & 24, 64, 128 & 144 & 98.6 & 72.9 & +0.45\\
om\_wind & Wind speed, 32 cities & Open-Meteo & 32 & 24, 64, 128 & 144 & 100.0 & 72.9 & +0.39\\
aq\_pm25 & PM$_{2.5}$, 32 cities & Open-Meteo & 32 & 24, 64, 128 & 144 & 100.0 & 59.7 & +0.18\\
aq\_ozone & Ozone, 32 cities & Open-Meteo & 31 & 24, 64, 128 & 144 & 100.0 & 72.9 & +0.35\\
usgs\_discharge & River discharge, 32 states & USGS NWIS & 31 & 24, 64, 128 & 144 & 99.3 & 86.1 & -0.03\\
noaa\_water\_level & Sea level, 32 tide stations & NOAA CO-OPS & 32 & 24, 64, 128 & 144 & 99.3 & 54.2 & +0.35\\
noaa\_air\_temperature & Air temperature, 32 coastal stations & NOAA CO-OPS & 32 & 24, 64, 128 & 144 & 100.0 & 74.3 & +0.38\\
uk\_grid & Carbon intensity and generation mix, Great Britain & Carbon Intensity API & 10 & 24, 64, 128 & 144 & 98.6 & 66.0 & +0.29\\
fred\_daily & Daily exchange rates, yields, spreads, commodities, indices & FRED & 48 & 24 & 48 & 100.0 & 70.8 & +0.05\\
\midrule
All & & & 343 & & 1,488 & 99.5 & 70.5 & +0.25\\
\bottomrule
\end{tabular}
\end{table}

With the default configuration, identity detection is 99.5\% [99.1, 99.9] on Fresh-2026 and at least 98.6\% on every constituent dataset. Joint survival is 70.5\% [67.9, 73.2], compared with 75.9\% on the main set, where identity detection is 99.6\%. The false-positive rate is 0.92\% across 11,904 evaluations with fresh keys (nominal 0.98\%). Scale-normalized pooled CRPS increases by 0.25\% [0.18, 0.32], with a per-unit P95 of 3.7\%. The corresponding main-set values are 0.31\% and 5.9\%.
\endgroup

\end{document}